\documentclass[11pt]{article}

\PassOptionsToPackage{table}{xcolor}
\usepackage[final]{acl}

\usepackage{times}
\usepackage{latexsym}

\usepackage[T1]{fontenc}

\usepackage[utf8]{inputenc}

\usepackage{microtype}

\usepackage{inconsolata}

\usepackage{graphicx}

\usepackage{amsmath,amsfonts,bm}

\def\eqref#1{equation~\ref{#1}}

\def\1{\bm{1}}

\def\va{{\bm{a}}}

\def\vn{{\bm{n}}}

\def\vp{{\bm{p}}}
\def\vq{{\bm{q}}}

\def\vt{{\bm{t}}}

\def\vx{{\bm{x}}}
\def\vy{{\bm{y}}}

\DeclareMathAlphabet{\mathsfit}{\encodingdefault}{\sfdefault}{m}{sl}
\SetMathAlphabet{\mathsfit}{bold}{\encodingdefault}{\sfdefault}{bx}{n}

\usepackage{hyperref}
\usepackage{url}
\usepackage{xurl} 
\usepackage{amsmath,amssymb,amsfonts}
\usepackage{algorithmic}
\usepackage{graphicx}
\usepackage[table]{xcolor}

\usepackage{multirow}
\usepackage{threeparttable}
\usepackage{subcaption}
\usepackage{booktabs}
\usepackage{adjustbox}
\usepackage{enumitem}
\usepackage{bbding}
\usepackage{makecell}
\usepackage{bbm}
\usepackage[above,below]{placeins}

\usepackage{enumitem}
\setlist{nosep}

\usepackage{array}
\renewcommand*{\arraystretch}{1.1}
\ExplSyntaxOn
\NewDocumentCommand{\authorlist}{m}
 {
  \seq_set_split:Nnn \l_tmpa_seq { , } { #1 }
  \seq_map_indexed_function:NN \l_tmpa_seq \__author_wrap:nn
 }

\cs_new_protected:Nn \__author_wrap:nn
 {
  \mbox{#2}%
  \bool_if:nTF { \int_compare_p:nNn {#1} < { \seq_count:N \l_tmpa_seq } }
    {, \space}
    {}
 }
\ExplSyntaxOff

\newcommand{\transp}{\mathsf{\scriptscriptstyle{T}}}

\newcommand{\rotatehead}[1]{\rotatebox{90}{\shortstack[l]{#1}}}
\newcommand{\peav}{PE\textsubscript{AV}}
\newcommand{\vclaps}{VoiceCLAP~S}
\newcommand{\ittseval}{InstructTTSEval}
\newcommand{\cimargin}[1]{{\scriptsize $\pm$#1}}

\definecolor{TableGray}{RGB}{170, 170, 170}

\definecolor{TableCellColor1}{HTML}{FFB6A6}
\definecolor{TableCellColor2}{HTML}{FFEBD3}
\definecolor{TableCellColor3}{HTML}{9BCEC1}
\definecolor{TableCellColor4}{HTML}{67A2C5}
\definecolor{TableCellColor5}{HTML}{B1E5E6}
\definecolor{TableCellColor6}{HTML}{FF84BA}
\definecolor{PositiveColor}{HTML}{DAF9DE}  
\definecolor{NegativeColor}{HTML}{FFD8DF}  
\definecolor{MPLGold}{HTML}{FFD700}
\definecolor{ImproveGreen}{HTML}{27B351}

\newcommand{\cca}{\cellcolor{TableCellColor1!40}}
\newcommand{\ccb}{\cellcolor{TableCellColor2!60}}
\newcommand{\ccc}{\cellcolor{TableCellColor3!40}}

\newcommand{\ccdl}{\cellcolor{TableCellColor4!30}}
\newcommand{\cce}{\cellcolor{TableCellColor5!50}}
\newcommand{\ccf}{\cellcolor{TableCellColor6!40}}
\newcommand{\ccpos}{\cellcolor{PositiveColor}}
\newcommand{\ccneg}{\cellcolor{NegativeColor}}
\newcommand{\ccrnka}{\cellcolor{MPLGold!100}}
\newcommand{\ccrnkb}{\cellcolor{MPLGold!90}}
\newcommand{\ccrnkc}{\cellcolor{MPLGold!80}}
\newcommand{\ccrnkd}{\cellcolor{MPLGold!70}}
\newcommand{\ccrnke}{\cellcolor{MPLGold!60}}
\newcommand{\ccrnkf}{\cellcolor{MPLGold!50}}
\newcommand{\ccrnkg}{\cellcolor{MPLGold!40}}
\newcommand{\ccrnkh}{\cellcolor{MPLGold!30}}
\newcommand{\ccrnki}{\cellcolor{MPLGold!20}}
\newcommand{\ccrnkj}{\cellcolor{MPLGold!10}}

\newcommand{\hlr}[1]{\textbf{\textcolor{red}{#1}}}
\newcommand{\hlg}[1]{\textbf{\textcolor{ImproveGreen}{#1}}}

\newcommand{\relimprove}[1]{{\small \textcolor{ImproveGreen}{(}$\textcolor{ImproveGreen}{\blacktriangle}$\textcolor{ImproveGreen}{#1}\textcolor{ImproveGreen}{)}}}

\newcommand{\hld}[1]{\colorbox{TableCellColor4!30}{#1}}

\newcommand{\datatask}[2]{\shortstack[l]{{\scriptsize \textcolor{gray}{#1}} \\[-1pt] #2}}

\makeatletter
\newcommand{\appfloatbarrier}{\par
  \begingroup\let\@elt\relax
    \xdef\@apppendingfloats{\@botlist\@deferlist\@dbldeferlist}%
  \endgroup
  \ifx\@apppendingfloats\@empty\else
    \clearpage
    \global\@colroom\@colht \global\vsize\@colht
  \fi}
\makeatother

\title{SLS: Structured Local Supervision for \\ Fine-Grained Speech-Text Alignment}

\author{
    Heng-Jui Chang\textsuperscript{1},
    Kai-Wei Chang\textsuperscript{1},
    Alexander H. Liu\textsuperscript{1},
    Saurabhchand Bhati\textsuperscript{2}, \\
    { \bf Mrudula Athi\textsuperscript{2},
    Anton Ratnarajah\textsuperscript{2},
    Amit Chhetri\textsuperscript{2},
    James Glass\textsuperscript{1} } \\
    \textsuperscript{1}MIT CSAIL, \textsuperscript{2}Amazon \\
    \texttt{hengjui@mit.edu}
}

\begin{document}
\maketitle
\begin{abstract}
Fine-grained speech-text alignment, such as understanding subtle shifts in speaking rate or vocal delivery, requires audio-text models to assign high similarity to accurate descriptions, while distinguishing them from inaccurate ones.
We introduce Structured Local Supervision~(SLS), a framework that adapts pretrained audio-text models using structured captions with SigLIP and supervised contrastive learning.
Accurate captions encourage invariance to paraphrasing and partial descriptions, while inaccurate captions define targeted attribute contrasts and guide in-batch audio-negative mining.
Across three backbone families, SLS improves speech retrieval, classification, and fine-grained ranking over the pretrained checkpoints.
Compared with standard SigLIP fine-tuning, structured captions account for most of the ranking gains but reduce speech retrieval accuracy.
Adding bidirectional local supervision further improves classification across all three backbones.
In a listening study, the adapted encoders correlate more closely with human ratings of text-to-speech instruction adherence than their pretrained counterparts, without training on these ratings.\footnote{\url{https://hf.co/collections/MIT-SLS/sls}}
\end{abstract}

\section{Introduction}
\label{sec:intro}

Large-scale contrastive pretraining aligns audio and natural-language descriptions in a shared embedding space for applications like retrieval and zero-shot classification~\citep{wu2023laionclap,elizalde2023msclap}.
Conventional methods increase the similarity of paired audio and text while decreasing the similarity of unpaired data within the randomly sampled batch~(negative pairs)~\citep{oord2018representation,zhai2023siglip}.
However, speech retrieval and instruction-conditioned text-to-speech~(TTS) evaluation require audio-text representations to capture subtle audible differences.
For example, consider a recording described as ``A woman speaks quickly.''
The paraphrase ``A woman talks at a fast pace'' remains accurate, and so does the partial description ``A woman speaks,'' which omits speaking rate.
In contrast, ``A woman speaks slowly'' contradicts the recording.
The difficulty lies in the semantic relations among descriptions.
Wording and detail can vary without changing accuracy, whereas changing one attribute makes a description wrong.
Conventional contrastive learning lacks direct supervision from multiple positives and informative negatives to teach models these distinctions~\citep{kamath2024hardpositive,ghosh2024compa}.
Therefore, this paper focuses on the representation learning challenge of assigning high similarity to accurate descriptions at different levels of detail while distinguishing subtle changes that contradict the audio.

\begin{figure*}[t]
    \centering
    \includegraphics[width=0.9\linewidth]{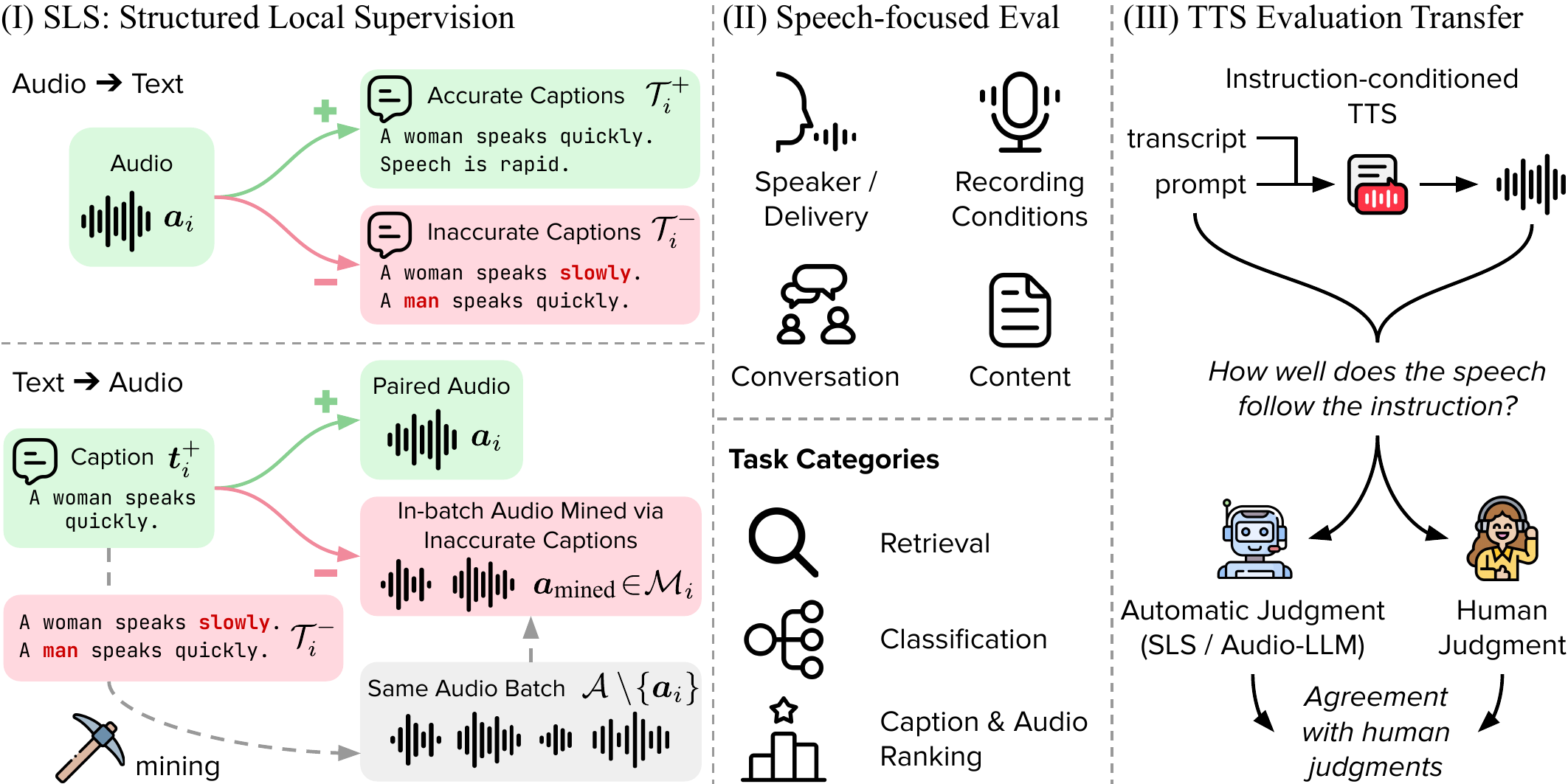}
    \caption{
        Overview of SLS.
        (I) SLS learns from accurate and inaccurate captions and uses inaccurate captions to select in-batch audio negatives.
        The $+$ and $-$ arrows mark positive and negative pairs for SigLIP and SupCon.
        (II) Speech-focused evaluation covers retrieval, classification, and ranking.
        (III) Automatic judgments are compared with listener ratings of how well reference and synthesized speech follow the instructions.
    }
    \label{fig:overview}
\end{figure*}

We propose Structured Local Supervision~(SLS), a general audio-text model adaptation method for fine-grained speech-text alignment~(Figure~\ref{fig:overview}).
We construct accurate and inaccurate captions from large paired audio-caption datasets to support audio-to-text local supervision.
\emph{Accurate captions} teach the model to assign high similarity to faithful paraphrases and incomplete but valid descriptions.
\emph{Inaccurate captions} contradict specific speech attributes and serve as queries for selecting in-batch audio negatives for text-to-audio local supervision.
Moreover, SLS integrates SigLIP correspondence training with supervised contrastive learning~(SupCon)~\citep{zhai2023siglip,khosla2020supcon}, where SigLIP offers broad audio-text alignment, while SupCon emphasizes the structured relations between accurate and inaccurate pairs.

We evaluate SLS on speech retrieval, classification, and ranking, where ranking tests whether accurate captions or matching recordings outrank closely related inaccurate alternatives.
We adapt three backbone families, VoiceCLAP~\citep{laionbox2026}, M2D-CLAP~\citep{niizumi2025m2dclap}, and \peav{}~\citep{vyas2026peav}, and compare SLS with standard SigLIP fine-tuning and with SigLIP trained on the same structured captions~(structured-caption SigLIP).
Judging whether synthesized speech follows a stylistic instruction typically requires human listening studies or audio large language models~(audio LLMs)~\citep{huang2025instructttseval}.
We therefore compare SLS similarity between synthesized speech and instructions with listener ratings, without training on human adherence ratings.
Our contributions are:
\begin{enumerate}[leftmargin=18pt]
    \item 
        SLS reuses the same inaccurate captions as text negatives and as queries for selecting in-batch audio negatives, so bidirectional local supervision of existing audio-text models needs no separate query design~(Section~\ref{sec:sls}).
    \item 
        Matched component studies show that structured captions account for most ranking gains over standard SigLIP, at the cost of retrieval, while bidirectional local supervision further improves classification~(Section~\ref{sec:exp}).
    \item 
        A listening study shows that SLS-adapted encoders correlate more closely with human ratings of TTS instruction adherence than their pretrained counterparts~(Section~\ref{sec:tts-eval}).
\end{enumerate}

\section{Related Work}
\label{sec:related}

\paragraph{Audio-text representations.}
\label{sec:related-contrastive}
Contrastive audio-text models support retrieval and zero-shot classification~\citep{wu2023laionclap,elizalde2023msclap,niizumi2025m2dclap}.
ParaCLAP and ParaSpeechCLAP extend to paralinguistic attributes~\citep{jing2024paraclap,diwan2026paraspeechclap}.
Auden-Voice studies retrieval and voice understanding through multitask supervision~\citep{huo2026auden}.
CLSP combines global and fine-grained positive captions for speech-text alignment~\citep{yang2026clsp}.

\paragraph{Fine-grained alignment.}
\label{sec:related-fine-grained}
SPAM combines style-defined positives, bidirectional SupCon, and prompt-adherence evaluation~\citep{cho2026spam}.
RA-CLAP learns self-distilled soft relations for emotional speaking-style retrieval, while EmotionRankCLAP uses valence-arousal orderings~\citep{sun2025raclap,chandra2025emotionrankclap}.
Counterfactual audio learning uses caption edits~\citep{vosoughi2024counterfactual}, and CompA and ARO/NegCLIP use composition-aware negatives to strengthen discrimination beyond retrieval~\citep{ghosh2024compa,yuksekgonul2023when}.
AuroLA combines multi-granular captions with tag-defined positives and hard-negative weighting~\citep{xu2026aurola}.
Unlike the style-defined positives in SPAM, SLS accepts natural-language paraphrases and partial descriptions as positives, and uses the same inaccurate captions both as text negatives and as queries for selecting audio negatives.

\paragraph{Instruction-conditioned TTS evaluation.}
\label{sec:related-tts-eval}
Instruction-following benchmarks and perceptual studies evaluate TTS~\citep{huang2025instructttseval,chen2026mintbench,lin2026you}.
Learned audio-text scores include SPAM's style-adherence metric, ParaSpeechCLAP's candidate scoring, and models trained on human relevance judgments~\citep{cho2026spam,diwan2026paraspeechclap,takano2025humanclap}.
We extend \ittseval{}'s reference audio judge validation with listener ratings of synthesized and reference speech, testing SLS's transfer to automatic instruction-adherence scoring.

\section{Structured Local Supervision}
\label{sec:sls}

SLS adapts audio-text models through structured audio-caption relations~(Section~\ref{sec:sls-hard-samples}) and bidirectional local supervision~(Section~\ref{sec:sls-training-objectives}).
Here, ``structured'' refers to explicit accurate and inaccurate audio-caption relations, and ``local'' refers to the targeted caption-defined contrasts.

\subsection{Structured Captions and Audio Mining}
\label{sec:sls-hard-samples}

Consider a global batch of $B$ audio embeddings $\mathcal{A} = \{ \va_i \}_{i=1}^B \subset \mathbb{R}^D$ with anchor $\va_i$ having up to $N_T^+$ accurate captions $\mathcal{T}_i^+ \subset \mathbb{R}^D$ and up to $N_T^-$ inaccurate captions $\mathcal{T}_i^- \subset \mathbb{R}^D$.
Accurate captions teach the model to accept faithful paraphrases and partial but correct descriptions.
Inaccurate captions offer targeted attribute contrasts by changing an attribute while preserving the surrounding content.
Moreover, $\mathcal{T}_i^+$ and $\mathcal{T}_i^-$ include instruction-style captions and single-attribute templates.
Together, the constructed captions offer local \emph{audio-to-text} discrimination supervision.
Appendix~\ref{sec:app-fine-tune-training-data} describes caption construction.

To support the \emph{text-to-audio} supervision, we use inaccurate captions to mine existing in-batch recordings as training negatives.
Related negative-sampling strategies have been studied for audio-text retrieval~\citep{xie2023negative}, but SLS reuses the constructed inaccurate captions as queries.
Thus, the same captions define text negatives and select audio negatives, without a separate query design.
The miner selects top $N_A^-$ recordings with the highest similarity to the anchor's inaccurate captions:
\begin{equation}
    \begin{split}
        \mathcal{M}_i &= \biggl\{
        \va_j : j \in
        \underset{j\in\mathcal{E}_i}
        {\operatorname{arg\,top\text{-}}N_A^-}
        \\
        &\qquad
        \frac{1}{|\mathcal{T}_i^-|}
        \sum_{\vt_i^-\in\mathcal{T}_i^-}
        \mathrm{sg}(\vt_i^-)^{\transp}
        \mathrm{sg}(\va_j)
        \biggr\},
    \end{split}
    \label{eq:mined-audio-candidates}
\end{equation}
where $\mathcal{E}_i$ is the set of indices that excludes the anchor and recordings sharing known positive captions.
The stop-gradient operator $\mathrm{sg}$ makes explicit that $\mathrm{top}\text{-}N_A^-$ selection only determines candidate indices, while gradients flow through the scores in the training objective.
The average inner product in Eq.~\ref{eq:mined-audio-candidates} equals the inner product between a candidate recording and the mean inaccurate-caption embedding.
Thus, the miner selects high-scoring candidates without checking each attribute.

\subsection{Training Objective}
\label{sec:sls-training-objectives}

\paragraph{Correspondence supervision.}
SigLIP correspondence learning teaches the model to align paired audio and captions across the batch via sigmoid loss, while local supervision distinguishes accurate matches from targeted alternatives.
SigLIP pairs audio with accurate captions as positives and uses each recording's inaccurate captions and captions from other samples as negatives~(Appendix~\ref{sec:app-siglip}).
We use the calibrated similarity $s_{\va,\vt}=\alpha\va^{\transp}\vt+b$, with trainable scale $\alpha$ and bias $b$.

\paragraph{Audio-to-text supervision.}
An audio anchor's accurate captions should receive higher scores than inaccurate ones.
For valid audio queries $\mathcal{I}_A = \left\{ i: \left| \mathcal{T}_i^+ \right| > 0,\ \left| \mathcal{T}_i^- \right| > 0 \right\}$, the SupCon loss is
\begin{equation}
    \begin{split}
        \mathcal{L}_{\text{SupCon}}^{A \rightarrow T}
        & =
        -\frac{1}{\left| \mathcal{I}_A \right|} \sum_{i \in \mathcal{I}_A}
        \frac{1}{\left| \mathcal{T}_i^+ \right|} \sum_{\vt_i^+\in\mathcal{T}_i^+}
        \\
        &\qquad
        \log\frac{\exp s_{\va_i, \vt_i^+}}
        {\sum_{\vt_i \in \mathcal{T}_i^+ \cup \mathcal{T}_i^-} \exp s_{\va_i, \vt_i}}.
    \end{split}
    \label{eq:supcon-a2t}
\end{equation}

\vspace{-4pt}
\paragraph{Text-to-audio supervision.}
Since an accurate caption's paired recording should receive a higher score than mined negatives, for valid caption queries $\mathcal{I}_T = \left\{ i: \left| \mathcal{T}_i^+ \right| > 0,\ \left| \mathcal{M}_i \right| > 0 \right\}$, the loss is
\begin{equation}
    \begin{split}
        & \mathcal{L}_{\text{SupCon}}^{T \rightarrow A}
        =
        -\frac{1}{\sum_{i\in \mathcal{I}_T} \left| \mathcal{T}_i^+ \right|}
        \sum_{i\in \mathcal{I}_T} \sum_{\vt_i^+ \in \mathcal{T}_i^+} \\
        &\quad \log\frac{\exp s_{\va_i,\vt_i^+}}
        {\exp s_{\va_i, \vt_i^+} + \sum_{\va_{\text{mined}} \in \mathcal{M}_i}
        \exp s_{\va_{\text{mined}},\vt_i^+}}.
    \end{split}
    \label{eq:supcon-t2a}
\end{equation}
Because the query-level averaging assigns equal weight to recordings in the audio-to-text direction and to captions in the text-to-audio direction, recordings with more accurate captions contribute more to Eq.~\ref{eq:supcon-t2a}.
Additionally, mining audio negatives from the same batch for text-to-audio supervision avoids increasing batch size and allows negative selection to adapt as the representations change~(Appendix~\ref{sec:app-ablation-mining}).

Eq.~\ref{eq:supcon-t2a} uses the paired recording as the sole positive.
All accurate captions for the recording share the same mined negatives without a caption-specific compatibility check.
For example, a recording of a woman speaking slowly contradicts ``A woman speaks quickly'' but still matches ``A woman speaks''~(Appendix~\ref{sec:app-ablation-mining}).

\paragraph{Combined objective.}
\vspace{-4pt}
\begin{align}
    \mathcal{L}_{\text{SupCon}}
    &=\frac{1}{2}\left(
    \mathcal{L}_{\text{SupCon}}^{A\rightarrow T}
    +\mathcal{L}_{\text{SupCon}}^{T\rightarrow A}\right),
    \label{eq:supcon}
    \\
    \mathcal{L}_{\text{SLS}}
    &=\mathcal{L}_{\text{SigLIP}}+\lambda\mathcal{L}_{\text{SupCon}},
    \label{eq:loss-sls}
    \vspace{-6pt}
\end{align}
where $\lambda=1$ by default.
After training, the audio-text scoring interface supports retrieval, classification, and ranking through embedding similarities.
This interface scores TTS instruction adherence by comparing synthesized speech with instructions.

\section{Experiments}
\label{sec:exp}

This section evaluates SLS across three backbone families, then examines the training components and qualitative behavior.

\subsection{Speech-Centered Evaluation}
\label{sec:exp-speech-eval}

\paragraph{Retrieval and classification.}
We measure audio-text retrieval with Recall@5 on ParaSpeechCaps~\citep{diwan2025paraspeechcaps}.
Classification selects the highest-scoring text prompt label and reports macro F1 for \emph{Speaking Style}~(gender, age, accent, pitch, speaking rate, fluency, and emotion), \emph{Recording Conditions}~(distance and reverberation), \emph{Conversation}~(overlap, turn count, dialog act, and backchannel detection), and \emph{Content}~(keywords and intents).
Following \citet{vyas2026peav}, we use Dual Softmax reweighting~\citep{cheng2021improving} with scale 4 and a uniform target prior for retrieval and classification, while ranking uses raw similarity.

\paragraph{Ranking.}
\label{sec:speech-eval-ranking}
\emph{Caption ranking} evaluates whether a model ranks accurate captions above inaccurate ones with single-attribute contradictions for a recording query.
This task resembles SPAM's positive-over-negative adherence metric~\citep{cho2026spam}.
\emph{Audio ranking} evaluates whether a model ranks recordings with matching speaking-style tags above recordings with contrasting tags for a caption query.
Each ranking query has five positive and five negative candidates.
For query $\vq$ and nonempty positive and negative evaluation sets $\mathcal{P}(\vq)$ and $\mathcal{N}(\vq)$, we define pairwise accuracy~(PairAcc) to measure how often positives outrank negatives:
\vspace{-1pt}
\begin{equation}
    \begin{aligned}
        \mathrm{PairAcc}(\vq)
        &= \frac{
            \sum_{\vp \in \mathcal{P}(\vq)}
            \sum_{\vn \in \mathcal{N}(\vq)}
            h(\vq, \vp, \vn)
        }{
            |\mathcal{P}(\vq)|\,|\mathcal{N}(\vq)|
        }, \\
        h(\vq, \vp, \vn)
        &= \begin{cases}
            1   & \mathrm{sim}(\vq, \vp) > \mathrm{sim}(\vq, \vn), \\
            0.5 & \mathrm{sim}(\vq, \vp) = \mathrm{sim}(\vq, \vn), \\
            0   & \text{otherwise}.
        \end{cases}
    \end{aligned}
    \label{eq:pairwise-ranking-accuracy}
\end{equation}
where $\mathrm{sim}$ denotes embedding similarity.
The expectation is 0.5 under random ordering.
With five positives, five negatives, and no ties, misordering a single pair still gives 96\% PairAcc.
Hence, we also report strict separation~(StrictSep), the percentage of queries for which every positive scores strictly higher than every negative.
A tie counts as a failure~(Appendix~\ref{sec:app-full-results-ranking}).

Extending this ranking task, Table~\ref{tab:full-negative-ranking} in Appendix~\ref{sec:app-full-results-negative-ranking} scores only the original accurate caption or paired recording against the same five negatives, removing the other four positive candidates from each existing ranking.
We measure performance with Mean Rank and Top-1 accuracy~(Acc@1).

\begin{table*}[t!]
    \centering
    \small
    \begin{adjustbox}{max width=\linewidth}
    \begin{threeparttable}
        \begin{tabular}{
            l
            rr
            rr>{\columncolor{TableCellColor1!40}}r
            rrrr>{\columncolor{TableCellColor2!60}}r
            rr>{\columncolor{TableCellColor3!40}}r
            }
            \toprule
            & 
            \multicolumn{2}{c}{\shortstack[c]{~\\ Model \\ Parameters}} &
            \multicolumn{3}{c}{\cca \shortstack[c]{Retrieval \\ (Recall@5)}} & 
            \multicolumn{5}{c}{\ccb \shortstack[c]{Classification \\ (Macro F1)}} & 
            \multicolumn{3}{c}{\ccc \shortstack[c]{Ranking \\[-2pt] (PairAcc)}} 
            \\
            Model & 
            {Audio} & 
            {Text} & 
            \cca \rotatehead{\small Audio$\rightarrow$Text} & 
            \cca \rotatehead{\small Text$\rightarrow$Audio} & 
            \cca \rotatehead{\small Average} & 
            \ccb \rotatehead{\small \shortstack[l]{Speaking\\[-1pt] Style}} & 
            \ccb \rotatehead{\small \shortstack[l]{Recording \\[-1pt] Conditions}} & 
            \ccb \rotatehead{\small Conversation} & 
            \ccb \rotatehead{\small Content} & 
            \ccb \rotatehead{\small Average} & 
            \ccc \rotatehead{\small Caption} & 
            \ccc \rotatehead{\small Audio} & 
            \ccc \rotatehead{\small Average}
            \\
            \midrule
            \textit{Random Guess} & 
                -- & -- &
                0.9 & 0.9 & 0.9 & 
                23.1 & 33.3 & 37.5 & 3.3 & 24.3 & 
                50.0 & 50.0 & 50.0
                \\
            \midrule
            \textit{Audio-text Models} & & &
                & & & &
                & & & &
                & &
                \\
            
            ~\vclaps & 
                0.09B & 0.02B &
                6.4 & 4.9 & 5.7 & 
                35.8 & 20.8 & 34.7 & 3.4 & 23.7 & 
                70.8 & 60.1 & 65.5
                \\[-1pt]
            ~~~+ \textbf{SLS} & 
                0.09B & 0.02B &
                55.5 & 58.4 & \relimprove{51.3} 57.0 & 
                49.6 & 64.3 & 56.2 & 79.2 & \relimprove{38.6} 62.3 & 
                96.8 & 79.4 & \relimprove{22.6} 88.1
                \\[1pt]

            ~M2D-CLAP\textsuperscript{25'} & 
                0.09B & 0.1B &
                3.6 & 3.3 & 3.5 & 
                33.1 & 45.9 & 35.4 & 3.1 & 29.4 & 
                56.4 & 55.8 & 56.1
                \\[-1pt]
            ~~~+ \textbf{SLS} &
                0.09B & 0.1B &
                61.3 & 62.9 & \relimprove{58.6} 62.1 & 
                45.2 & 67.4 & 61.3 & 86.3 & \relimprove{35.6} 65.0 & 
                96.5 & 80.5 & \relimprove{32.4} 88.5
                \\[1pt]
            
            ~\peav{}~S & 
                0.09B & 0.3B &
                15.5 & 16.0 & 15.8 & 
                46.8 & 51.5 & 44.5 & 46.5 & 47.3 & 
                65.1 & 64.8 & 65.0
                \\[-1pt]
            ~~~+ \textbf{SLS} &
                0.09B & 0.3B &
                73.6 & 74.0 & \relimprove{58.0} 73.8 & 
                \textbf{52.7} & \textbf{86.2} & 65.1 & 91.9 & \relimprove{26.7} 74.0 & 
                97.3 & \textbf{81.5} & \relimprove{24.4} \textbf{89.4}
                \\[1pt]
                
            ~\peav{}~B & 
                0.2B & 0.3B &
                16.9 & 15.8 & 16.4 & 
                46.3 & 48.1 & 38.8 & 49.3 & 45.6 & 
                67.0 & 62.0 & 64.5
                \\[-1pt]
            ~~~+ \textbf{SLS} &
                0.2B & 0.3B &
                77.5 & 77.8 & \relimprove{61.3} 77.7 & 
                52.3 & 82.9 & 64.5 & 94.6 & \relimprove{28.0} 73.6 & 
                97.3 & 79.1 & \relimprove{23.7} 88.2
                \\[1pt]
                
            ~\peav{}~L & 
                1.1B & 0.3B &
                15.6 & 17.1 & 16.4 & 
                48.2 & 58.9 & 41.8 & 50.3 & 49.8 & 
                61.5 & 65.2 & 63.4
                \\[-1pt]
            ~~~+ \textbf{SLS} &
                1.1B & 0.3B &
                78.0 & \textbf{78.4} & \relimprove{61.8} 78.2 & 
                50.8 & 85.5 & \textbf{68.2} & 96.2 & \relimprove{25.4} \textbf{75.2} & 
                97.7 & 77.7 & \relimprove{24.3} 87.7
                \\[1pt]

            ~ParaSpeechCLAP & 
                0.3B & 0.3B &
                \textbf{81.1} & \textbf{78.4} & \textbf{79.8} & 
                35.3 & 33.0 & 32.9 & 2.1 & 25.8 & 
                63.4 & \textbf{81.5} & 72.5
                \\
            ~CLSP &
                0.6B & 0.1B &
                68.9 & 67.5 & 68.2 & 
                43.1 & 33.4 & 41.3 & 5.8 & 30.9 & 
                64.7 & \textbf{81.5} & 73.2
                \\
            ~VoiceCLAP L & 
                0.6B & 7B &
                15.1 & 12.7 & 13.9 & 
                45.6 & 41.1 & 51.6 & 79.7 & 54.5 & 
                70.4 & 65.0 & 67.7
                \\
            ~AuroLA 7B & 
                0.6B & 7B &
                12.9 & 11.3 & 12.1 & 
                42.7 & 38.9 & 54.3 & 95.4 & 57.8 & 
                69.1 & 67.7 & 68.4 \\
            \midrule
            \multicolumn{2}{l}{\textit{Audio LLMs}} 
                & & & &
                & & & &
                & & & &
                \\
            ~AF-Next & 
                0.6B & 7B &
                -- & -- & -- &
                30.0 & 25.8 & 45.9 & 86.3 & 47.0 & 
                69.5 & 52.4 & 60.9
                \\
            ~Kimi-Audio &
                0.6B & 7B &
                -- & -- & -- &
                34.5 & 35.7 & 39.0 & 96.0 & 51.3 & 
                79.6 & 60.3 & 69.9
                \\
            ~Qwen3-Omni & 
                0.6B & 30B &
                -- & -- & -- &
                38.3 & 27.1 & 62.6 & 97.1 & 56.3 & 
                85.1 & 61.7 & 73.4
                \\
            ~Gemini 3.7 Flash & 
                -- & -- &
                -- & -- & -- &
                42.4 & 53.4 & 66.6 & \textbf{98.2} & 65.1 & 
                \textbf{99.8} & 77.9 & 88.9
                \\
            \bottomrule
        \end{tabular}
    \end{threeparttable}
    \end{adjustbox}
    \vspace{-6pt}
    \caption{
        Comparison of speech-focused retrieval, classification, and ranking.
        We convert classification problems to multiple-choice QA for audio LLMs.
        For caption ranking, we feed each audio LLM a query audio and ten captions, labeled A to J, while audio ranking follows the same format.
        All scores are on a 0 to 100 scale.
        $\textcolor{ImproveGreen}{\blacktriangle}$ indicates absolute changes from each pretrained backbone.
    }
    \label{tab:main-results}
    \vspace{-4pt}
\end{table*}

\subsection{Training and Comparators}
\label{sec:exp-setup}

\paragraph{Training.}
We combine multiple English speech, sound, and music datasets with LLM-generated accurate and inaccurate captions.
We fine-tune VoiceCLAP~S, M2D-CLAP, and \peav{}~S/B/L, with video-related components removed in \peav{} models.
The evaluation sets are disjoint from training data, with the partitions described in Appendix~\ref{sec:app-fine-tune-training-data}.

\paragraph{Comparators.}
We compare SLS with audio-text models, including VoiceCLAP~\citep{laionbox2026}, ParaSpeechCLAP~\citep{diwan2026paraspeechclap}, CLSP~\citep{yang2026clsp}, and AuroLA~7B~\citep{xu2026aurola}.
Audio-LLM comparators include Audio Flamingo Next~(AF-Next)~\citep{ghosh2026afnext}, Kimi-Audio~\citep{ding2025kimia}, Qwen3-Omni~\citep{xu2025qwen3omni}, and Gemini~3.7 Flash.
We omit SPAM from empirical comparisons because the code and pretrained weights were unavailable at the time of evaluation~\citep{cho2026spam}.
SLS fine-tuning uses the training partitions of several evaluation datasets, with recordings disjoint from the evaluation sets.
In contrast, external models are evaluated as released.
Thus, Table~\ref{tab:main-results} reports the performance of each system, while Tables~\ref{tab:main-ablation} and~\ref{tab:tts-human-alignment-spearman} offer matched comparisons of SLS components.

\subsection{Main Results}
\label{sec:exp-main-results}

\paragraph{Retrieval.}
As shown in Table~\ref{tab:main-results}, SLS improves ParaSpeechCaps retrieval for all five pretrained models.
ParaSpeechCLAP has the highest average Recall@5, but its caption-ranking PairAcc is lower than that of every SLS model.
These gains are relative to the pretrained checkpoints, while Section~\ref{sec:exp-ablation} shows that SLS has lower retrieval than standard SigLIP fine-tuning on the same data.

\paragraph{Classification.}
All five SLS-adapted models improve the average macro F1 in each of the four speech classification families over pretrained models, exceeding CLSP and ParaSpeechCLAP in every family.
Adapted \peav{} models achieve the highest overall classification scores among the listed comparators.
Table~\ref{tab:full-classification} reports task-level results.

\begin{table*}[t!]
    \centering
    \begin{adjustbox}{max width=\linewidth}
    \small
    \begin{threeparttable}
        \begin{tabular}{
            l@{~~}
            l
            ccc|
            ccc|
            ccc}
            \toprule
            & &
            \multicolumn{3}{c|}{VoiceCLAP S} & 
            \multicolumn{3}{c|}{M2D-CLAP} & 
            \multicolumn{3}{c}{\peav{}~S}
            \\
            & 
            Method & 
            \cca Rtr & 
            \ccb Cls &
            \ccc Rnk &
            \cca Rtr & 
            \ccb Cls &
            \ccc Rnk &
            \cca Rtr & 
            \ccb Cls &
            \ccc Rnk
            \\
            \midrule
            (1) & Pretrained Checkpoint &
                5.7 & 23.7 & 65.5 & 
                3.5 & 29.4 & 56.1 &
                15.8 & 47.3 & 65.0
                \\

            (2) & + Standard SigLIP Fine-tuning &
                \textbf{70.3} & 57.1 & 73.0 &
                \textbf{75.1} & 63.2 & 73.3 &
                \textbf{85.0} & 71.4 & 73.9
                \\
            
            (3) & ~~~+ Accurate Captions &
                61.5 & 59.5 & 79.3 &
                66.4 & 63.6 & 78.1 &
                78.6 & 72.2 & 80.9
                \\
            
            (4) & ~~~~~~+ Inaccurate Captions &
                57.4 & 61.0 & 87.9 &
                57.7 & 60.5 & 87.8 &
                75.7 & 71.8 & 88.7
                \\
            \midrule

            (5) & ~~~~~~~~~(4) + Audio$\rightarrow$Text SupCon &
                17.8 & 59.4 & 79.4 &
                11.8 & 63.3 & 78.8 &
                25.2 & 71.5 & 82.1
                \\
            
            (6) & ~~~~~~~~~(4) + Text$\rightarrow$Audio SupCon &
                58.4 & 58.9 & 85.9 &
                59.2 & 63.4 & 88.3 &
                73.3 & 70.7 & 88.1
                \\
            
            (7) & ~~~~~~~~~(4) + Bidirectional SupCon (\textbf{SLS}) &
                57.0 & \textbf{62.3} & \textbf{88.1} &
                62.1 & \textbf{65.0} & \textbf{88.5} &
                73.8 & \textbf{74.0} & \textbf{89.4}
                \\
            \bottomrule
        \end{tabular}
    \end{threeparttable}
    \end{adjustbox}
    \vspace{-6pt}
    \caption{
        Component study across three pretrained backbones.
        Retrieval~(Rtr) averages Recall@5 over both audio-text directions.
        Classification~(Cls) averages macro F1 over the four speech families.
        Ranking~(Rnk) averages PairAcc over both audio-text directions.
        Rows up to (4) add caption supervision cumulatively.
        Rows (5) to (7) add different SupCon setups to row (4), so rows (4) and (7) share the same captions.
    }
    \label{tab:main-ablation}
    \vspace{-4pt}
\end{table*}

\begin{table}[t!]
    \centering
    \begin{adjustbox}{max width=\linewidth}
    \small
    \begin{threeparttable}
        \begin{tabular}{
            l
            rrrr
            }
            \toprule
            Audio-negative Selection & 
            \cca {Rtr} & 
            \ccb {Cls} & 
            \ccc {\shortstack[r]{~\\ Caption \\[-2pt] Rnk}} &
            \ccc {\shortstack[r]{Audio \\ Rnk}}
            \\
            \midrule
            Uniform Random &
                42.1 & 60.7 & 97.5 & 76.8
            \\
            Lowest Similarity &
                14.1 & 58.2 & \textbf{98.5} & 63.2
            \\
            Median Similarity &
                17.2 & 59.7 & 98.3 & 66.6
            \\
            Highest Similarity~(\textbf{SLS}) &
                \textbf{57.0} & \textbf{62.3} & 96.8 & \textbf{79.4}
            \\
            \bottomrule
        \end{tabular}
    \end{threeparttable}
    \end{adjustbox}
    \vspace{-6pt}
    \caption{
        Effect of in-batch audio-negative selection on VoiceCLAP S under the full SLS objective.
        Similarity-based strategies use mean similarity to the anchor recording's inaccurate captions, while random selection samples uniformly without replacement.
        Median similarity selects a contiguous group centered in the similarity-sorted candidate list.
    }
    \label{tab:mining-ablation}
    \vspace{-4pt}
\end{table}

\paragraph{Ranking.}
SLS improves caption and audio ranking over all five corresponding pretrained models.
All five adaptations exceed CLSP and ParaSpeechCLAP in caption ranking PairAcc.
Additionally, Appendix~\ref{sec:app-full-results-random} shows that the retrieval, classification, and ten-candidate ranking gains persist across three fine-tuning seeds for VoiceCLAP~S, M2D-CLAP, and \peav{}~S.
When ranking only the original caption or paired recording against the five negatives, all five SLS adaptations lower Mean Rank and increase Acc@1 in both ParaSpeechCaps directions relative to the pretrained models~(Table~\ref{tab:full-negative-ranking}).
Because Gemini models generate both the training captions and the ranking candidates, we regenerate the ParaSpeechCaps caption-ranking candidates with GPT-6 Luna.
SLS caption PairAcc decreases by less than two points but remains far above the pretrained models~(Appendix~\ref{sec:app-full-results-ranking}).

Following the paired protocol of \citet{ghosh2024compa}, Table~\ref{tab:full-contrast} matches two recordings from the same speaker with captions describing contrasting speaking styles.
Compared with the pretrained models, all SLS adaptations more often match both pairs correctly for speaking rate, emotion, and animated versus calm/sleepy speech.

Beyond English speech, Coco-Nut evaluates Japanese speech using English consensus captions derived from Japanese listener descriptions.
As shown in Table~\ref{tab:full-ranking}, SLS improves PairAcc for four of five models and StrictSep for all five, extending the evidence for local speech discrimination to a different spoken language and caption source.

\subsection{Component and Mining Studies}
\label{sec:exp-ablation}

This section asks how much the structured captions contribute and what bidirectional local supervision adds on top of the same captions.

\paragraph{Caption relations and adaptation.}
Table~\ref{tab:main-ablation} separates standard SigLIP fine-tuning~(row~2) from the structured captions~(rows~3 and~4) and the SupCon losses~(rows~5 to~7).
With SigLIP fixed, adding accurate and then inaccurate captions raises mean PairAcc on all three backbones, and row~4 is within one point of full SLS.
However, the structured captions reduce retrieval.
Compared with standard SigLIP, full SLS lowers average Recall@5 by 11.2 to 13.3 points, and most of this drop already appears in row~4.
To analyze this drop, we remove the APS, DSD, and RP instruction captions from ParaSpeechCaps training for VoiceCLAP~S.
Recall@5 of full SLS then recovers to 67.4\%~(Appendix~\ref{sec:app-full-results-retrieval}), suggesting that the difference between instruction-style training captions and descriptive retrieval captions might explain part of this drop.

\paragraph{Bidirectional local supervision.}
Rows~4 and~7 share the same structured captions, so their difference estimates the effect of bidirectional local supervision, which combines bidirectional SupCon and audio-negative mining.
Bidirectional local supervision improves classification on all three backbones, while mean PairAcc changes little.
Across three matched seeds, the classification gains are significant for every backbone.
The StrictSep gains are significant in four of the six backbone-direction comparisons, while mean PairAcc improves significantly only for M2D-CLAP~(Appendix~\ref{sec:app-full-results-random}).
Rows~5 and~6 apply a single direction and retain the $1/2$ coefficient from Eq.~\ref{eq:supcon}.
Retrieval drops sharply with audio-to-text SupCon alone~(row~5), whereas adding the text-to-audio direction keeps retrieval close to row~4~(row~7).

\paragraph{In-batch audio-negative mining.}
With VoiceCLAP~S and the full objective fixed, Table~\ref{tab:mining-ablation} compares audio-negative selection strategies.
Compared with uniform random selection, selecting the recordings most similar to the inaccurate captions improves retrieval, classification, and audio ranking, while caption PairAcc decreases by 0.7 points.
Next, querying the miner with accurate instead of inaccurate captions changes every score by at most 0.5 points and slightly raises audio ranking~(Table~\ref{tab:loss-ablation-hard-neg-audio}, rows~7 and~8).
In a human audit of mined recordings, nearly all candidates are incompatible with the anchor's full caption, but none is confirmed as a same-speaker contrast that changes a single attribute~(Appendix~\ref{sec:app-ablation-mining}).
Therefore, the miner supplies difficult nearby recordings rather than controlled attribute contrasts.

\subsection{Qualitative Examples and Score Analysis}
\label{sec:exp-qualitative}

\begin{table}[t!]
    \centering
    \begin{adjustbox}{max width=\linewidth}
    \small
    \begin{tabular}{
        p{5.7cm}cc@{}
    }
        \toprule
        & \multicolumn{2}{c@{}}{Rank} \\
        Candidate & \peav{}~S & \textbf{SLS} \\
        \midrule
        \ccpos Ground Truth & 3 & 5 \\
        \ccpos Paraphrase & 5 & 1 \\
        \ccpos Reordering & 8 & 4 \\
        \ccpos Label-style & 6 & 3 \\
        \ccpos Partial Positive & 10 & 2 \\
        \ccneg Inaccurate (medium $\rightarrow$ high-pitch) & \hlr{7} & 6 \\
        \ccneg Inaccurate (noisy $\rightarrow$ clean) & \hlr{1} & 7 \\
        \ccneg Inaccurate (measured $\rightarrow$ rapid) & \hlr{2} & 8 \\
        \ccneg Inaccurate (silky $\rightarrow$ rough) & \hlr{4} & 9 \\
        \ccneg Inaccurate (female $\rightarrow$ male) & \hlr{9} & 10 \\
        \bottomrule
    \end{tabular}
    \end{adjustbox}
    \vspace{-6pt}
    \caption{
        Successful ParaSpeechCaps caption ranking example~(Table~\ref{tab:ranking-demo}).
        \hlr{Bold red} ranks indicate inaccurate captions that outrank at least one accurate caption.
    }
    \label{tab:demo-simp-success}
    \vspace{-6pt}
\end{table}

\begin{table}[t!]
    \centering
    \begin{adjustbox}{max width=\linewidth}
    \small
    \begin{tabular}{
        p{5.7cm}cc@{}
    }
        \toprule
        & \multicolumn{2}{c@{}}{Rank} \\
        Candidate & \peav{}~S & \textbf{SLS} \\
        \midrule
        \ccpos Ground Truth & 7 & 7 \\
        \ccpos Paraphrase & 6 & 3 \\
        \ccpos Reordering & 9 & 5 \\
        \ccpos Label-style & 3 & 4 \\
        \ccpos Partial Positive & 1 & 2 \\
        \ccneg Inaccurate (British $\rightarrow$ American) & \hlr{5} & \hlr{1} \\
        \ccneg Inaccurate (high $\rightarrow$ low-pitch) & \hlr{2} & \hlr{6} \\
        \ccneg Inaccurate (very noisy $\rightarrow$ clear) & \hlr{8} & 8 \\
        \ccneg Inaccurate (measured $\rightarrow$ rapid) & \hlr{4} & 9 \\
        \ccneg Inaccurate (female $\rightarrow$ male) & 10 & 10 \\
        \bottomrule
    \end{tabular}
    \end{adjustbox}
    \vspace{-6pt}
    \caption{
        Failed ParaSpeechCaps caption ranking example~(Table~\ref{tab:failure-demo}).
        \hlr{Bold red} ranks indicate inaccurate captions that outrank at least one accurate caption.
    }
    \label{tab:demo-simp-failed}
    \vspace{-6pt}
\end{table}

\paragraph{Qualitative caption ranking.}
Tables~\ref{tab:demo-simp-success} and~\ref{tab:demo-simp-failed} illustrate caption ranking before and after SLS adaptation of \peav{}~S.
In Table~\ref{tab:demo-simp-success}, SLS places all five accurate descriptions above every inaccurate one, whereas the pretrained model ranks the valid partial description last.
In Table~\ref{tab:demo-simp-failed}, SLS still ranks the American accent contradiction first, showing that some attribute contrasts remain difficult.
Figure~\ref{fig:caption-pairacc} summarizes caption-ranking accuracy by accurate-caption type and changed attribute.

\begin{figure}[t!]
    \centering
    \begin{subfigure}[b]{0.9\linewidth}
        \centering
        \includegraphics[trim={0.6cm 0.77cm 0.2cm 0.2cm},clip,width=\linewidth]{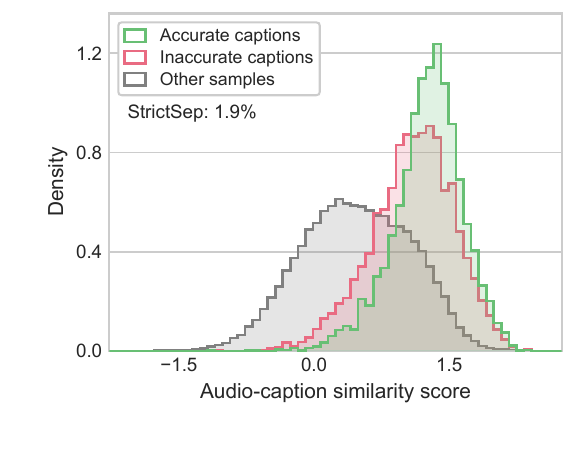}
        \caption{\peav{}~S}
        \label{fig:pos-neg-sim-hist-comp-peav}
        \vspace{5pt}
     \end{subfigure}
     \begin{subfigure}[b]{0.9\linewidth}
        \centering
        \includegraphics[trim={0.6cm 0.77cm 0.2cm 0.2cm},clip,width=\linewidth]{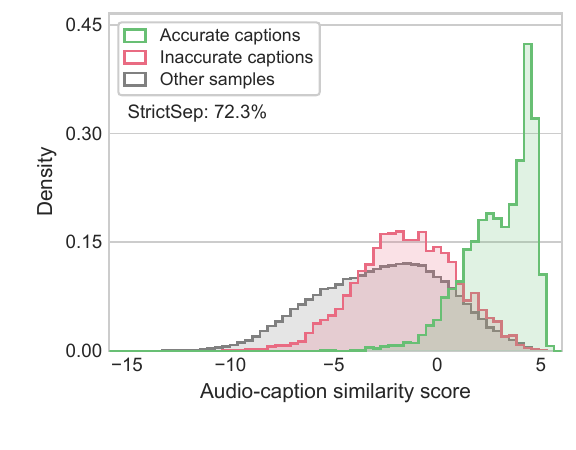}
        \caption{SLS-\peav{}~S}
        \label{fig:pos-neg-sim-hist-comp-sls}
     \end{subfigure}
    \vspace{-6pt}
    \caption{
        Density distributions of audio-text dot-product scores~($\va^\transp \vt$) on ParaSpeechCaps for (a) \peav{}~S and (b) SLS-adapted \peav{}~S.
        Accurate captions include original reference descriptions, reordered and paraphrased variants, label-style captions, and partial but correct descriptions.
        ``Other samples'' pools captions associated with unrelated recordings.
    }
    \label{fig:pos-neg-sim-hist-comp}
    \vspace{-4pt}
\end{figure}

\paragraph{Similarity score distribution.}
Figure~\ref{fig:pos-neg-sim-hist-comp} shows that SLS reduces the overlap between accurate and inaccurate caption scores, with StrictSep increasing from 1.9\% to 72.3\%.
Moreover, inaccurate captions generally score higher than captions from other recordings, suggesting that targeted attribute contrasts offer harder alternatives.

\section{TTS Instruction-Adherence Evaluation}
\label{sec:tts-eval}

\begin{table*}[t]
    \centering
    \begin{adjustbox}{max width=\linewidth}
    \small
    \begin{threeparttable}
    \begin{tabular}{
            l
            rrrr
        }
        \toprule
        Automatic Judgment & 
        APS & DSD & RP & Macro Avg
        \\
        \midrule
        \multicolumn{2}{l}{\textit{Audio-text Models}} \\

        ~M2D-CLAP & 
            0.163\cimargin{0.195} & 
            0.025\cimargin{0.191} & 
            0.118\cimargin{0.212} & 
            0.102\cimargin{0.136}
            \\[-1pt]
        ~~~+ SigLIP with Structured Captions & 
            0.482\cimargin{0.156} & 
            \textbf{0.346}\cimargin{0.128} & 
            0.285\cimargin{0.190} & 
            \relimprove{0.269$^{**}$} 0.371\cimargin{0.101}
            \\[-1pt]
        ~~~+ \textbf{SLS} & 
            0.371\cimargin{0.146} & 
            0.328\cimargin{0.129} & 
            0.340\cimargin{0.148} & 
            \relimprove{0.245$^{**}$} 0.347\cimargin{0.086}
            \\[1pt]
        
        ~VoiceCLAP S & 
            \textbf{0.578}\cimargin{0.120} & 
            0.086\cimargin{0.187} & 
            \textbf{0.397}\cimargin{0.128} & 
            0.354\cimargin{0.105}
            \\[-1pt]
        ~~~+ SigLIP with Structured Captions & 
            0.551\cimargin{0.110} & 
            0.320\cimargin{0.149} & 
            0.230\cimargin{0.193} & 
            \relimprove{0.013} 0.367\cimargin{0.105}
            \\[-1pt]
        ~~~+ \textbf{SLS} & 
            0.565\cimargin{0.118} & 
            0.336\cimargin{0.127} & 
            0.309\cimargin{0.192} & 
            \relimprove{0.049} \textbf{0.403}\cimargin{0.092}
            \\[1pt]

        ~\peav{}~S & 
            0.551\cimargin{0.132} & 
            0.022\cimargin{0.149} & 
            $-$0.017\cimargin{0.167} & 
            0.185\cimargin{0.100}
            \\[-1pt]
        ~~~+ SigLIP with Structured Captions & 
            0.477\cimargin{0.145} & 
            0.193\cimargin{0.162} & 
            0.355\cimargin{0.119} & 
            \relimprove{0.157} 0.342\cimargin{0.102}
            \\[-1pt]
        ~~~+ \textbf{SLS} & 
            0.560\cimargin{0.100} & 
            0.271\cimargin{0.129} & 
            0.375\cimargin{0.157} & 
            \relimprove{0.217$^{**}$} 0.402\cimargin{0.082}
            \\[1pt]
        
        ~ParaSpeechCLAP & 
            0.390\cimargin{0.134} & 
            0.192\cimargin{0.173} & 
            0.246\cimargin{0.186} & 
            0.276\cimargin{0.100}
            \\
        
        ~CLSP &
            0.552\cimargin{0.139} & 
            0.199\cimargin{0.209} & 
            0.257\cimargin{0.162} & 
            0.336\cimargin{0.117}
            \\

        \midrule
        \multicolumn{2}{l}{\textit{Audio LLMs}} \\
        ~AF-Next &
            0.136\cimargin{0.107} & 
            0.124\cimargin{0.111} & 
            0.152\cimargin{0.129} & 
            0.137\cimargin{0.063}
            \\
        ~Kimi-Audio & 
            0.136\cimargin{0.135} & 
            0.171\cimargin{0.167} & 
            0.313\cimargin{0.195} & 
            0.207\cimargin{0.108}
            \\
        ~Qwen3-Omni &
            0.287\cimargin{0.176} & 
            0.033\cimargin{0.046} & 
            0.157\cimargin{0.224} & 
            0.159\cimargin{0.102}
            \\
        ~Gemini 3.7 Flash &
            0.467\cimargin{0.145} & 
            0.379\cimargin{0.170} & 
            0.360\cimargin{0.151} & 
            0.402\cimargin{0.100}
            \\
        ~Gemini 3.1 Pro Preview & 
            \textbf{0.502}\cimargin{0.122} & 
            \textbf{0.383}\cimargin{0.173} & 
            \textbf{0.416}\cimargin{0.151} & 
            \textbf{0.434}\cimargin{0.094}
            \\
        \bottomrule
    \end{tabular}
    \end{threeparttable}
    \end{adjustbox}
    \vspace{-6pt}
    \caption{
        Spearman correlations between automatic adherence scores and mean listener ratings for each instruction type.
        Macro Avg averages APS, DSD, and RP correlations equally.
        Displayed $\pm$ margins give the maximum distance from the estimate to either bound of the 95\% utterance-clustered bootstrap interval.
        $\textcolor{ImproveGreen}{\blacktriangle}$ denotes macro gains over the corresponding pretrained model, and $^{**}$ denotes Holm-adjusted $p<0.01$ for this comparison only.
        \textbf{Bold} indicates the highest correlation in each column and evaluator type.
        Appendix~\ref{sec:app-tts-human-setup} tests SLS against structured-caption SigLIP.
    }
    \label{tab:tts-human-alignment-spearman}
    \vspace{-4pt}
\end{table*}

\subsection{Setup}
\label{sec:tts-eval-setup}

We evaluate how well automatic scores agree with listeners on whether speech follows a given instruction~\citep{lin2026you}.
Building on \ittseval{}'s validation of automatic judges using reference audio, we collect listener ratings for both synthesized and reference speech~\citep{huang2025instructttseval}.
We consider three instruction types: Acoustic-Parameter Specification~(APS) lists 12 explicit acoustic attributes, Descriptive-Style Directive~(DSD) describes the desired speaking style in natural language, and Role-Play~(RP) specifies a role or scenario.

We select 20 source utterances from the English subset of \ittseval{}.
For each source utterance and instruction type, we evaluate the reference recording and five synthesis conditions: Gemini 3.1 Flash TTS Preview with and without instructions, Hume Octave v1, Qwen3-TTS VoiceDesign 1.7B~\citep{hu2026qwen3tts}, and MOSS-VoiceGenerator~\citep{huang2026mossvg}.
The 20 utterances, six audio conditions, and three instruction types yield 360 evaluation examples.
We collect 1,800 ratings from 150 listeners.
For APS, listeners mark which of 12 attributes match the recording, and the fraction of matching attributes gives a score between 0 and 1.
For DSD and RP, listeners rate how well the speech follows the instruction on a scale from 1 to 5.
Appendix~\ref{sec:app-tts-eval} describes the synthesis and listening procedures, and Table~\ref{tab:tts-human-scores} reports the listener ratings.

Audio-text model evaluators compute the raw similarity between audio and full instruction embeddings.
Audio-LLM judges use the same scoring scales as human listeners.
We correlate automatic scores with listener means using Spearman correlation over 120 utterance-condition combinations per instruction type.
Macro correlation averages the three instruction type correlations equally.
Uncertainty estimates resample the 20 source utterances, which all examples share.
SLS adaptation uses no listener ratings or evaluation examples.
However, its training captions include APS, DSD, and RP formats~(Appendix~\ref{sec:app-fine-tune-training-data}).

\subsection{Results}

\paragraph{Transfer from pretrained models.}
As shown in Table~\ref{tab:tts-human-alignment-spearman}, SLS improves macro Spearman correlation over all three pretrained encoders.
The gains over the pretrained encoders are significant for M2D-CLAP and \peav{}~S.
Compared with structured-caption SigLIP, SLS yields higher macro correlations for VoiceCLAP~S and \peav{}~S.
M2D-CLAP shows a decrease, mainly on APS.
None of the three differences from structured-caption SigLIP is significant after Holm correction~(Appendix~\ref{sec:app-tts-human-setup}).

\paragraph{Comparison with other automatic judges.}
All three SLS evaluators exceed CLSP and ParaSpeechCLAP in observed DSD, RP, and macro correlations.
SLS-adapted VoiceCLAP~S and \peav{}~S have the highest observed macro correlations among audio-text evaluators, close to Gemini 3.7 Flash, while Gemini 3.1 Pro Preview has the highest overall.
All three SLS evaluators also have higher observed macro correlations than the open-weight audio LLMs with 7B to 30B parameters.
While audio LLMs offer qualitative feedback, dual-encoder audio-text models offer reusable embeddings for scoring many synthesized utterances.
Pearson correlations in Table~\ref{tab:tts-human-alignment-pearson} show the same broad pattern.

\section{Conclusions}
\label{sec:conclusion}

SLS trains audio-text models with constructed captions, uses inaccurate captions to select audio negatives, and applies SupCon in both directions.
Across three model families, SLS improves speech retrieval, classification, and ranking over the pretrained checkpoints.
Compared with standard SigLIP fine-tuning, the structured captions account for most of the ranking gains at a cost in speech retrieval, while bidirectional local supervision further improves classification.
This classification gain does not consistently carry over to listener ratings, although the adapted encoders correlate better with TTS adherence ratings than pretrained encoders.
Future work can use the adapted encoders as rewards for training instruction-following speech generation models.



\section*{Limitations}

Because Eq.~\ref{eq:supcon-t2a} treats the paired recording as the only positive for every accurate caption, scores for partial prompts may partly reflect identification of the source recording rather than adherence alone.
The LLM-generated captions may contain errors or textual cues that models can exploit, and the human audit in Appendix~\ref{sec:app-ablation-mining} covers only a small sample of training captions and mined recordings.

The English listening study covers only 20 source utterances, and Coco-Nut evaluates Japanese speech with English descriptions, so broader multilingual evaluation and non-English text alignment remain unexplored.
General audio retrieval is also not consistently preserved after speech-focused adaptation~(Appendix~\ref{sec:app-full-results-retrieval}).
Our compute budget limits exploration of larger training scales and pretraining from scratch.
Finally, SLS uses recording-level similarity scores, while frame-level understanding and temporal localization remain unexplored.

\section*{Ethics Statement}

The evaluation uses speech datasets and human listener judgments.
All participants provided informed consent before taking part in the study.
Appendix~\ref{sec:app-eval-tasks} describes annotation provenance, and Appendix~\ref{sec:app-tts-eval} describes the listening protocol.
SLS may improve speech retrieval and the evaluation of expressive speech synthesis.
However, descriptions of perceived speaker characteristics, particularly personality, emotion, age, gender, and accent, may encode annotator biases and should not be treated as verified facts about speakers.
Broader deployment requires evaluating performance across languages and speaker groups.
These representations could also facilitate unwanted speaker profiling, while improvements in expressive synthesis may be misused to produce deceptive audio.
Finally, using SLS scores as optimization targets requires care, as systems may exploit evaluator weaknesses.
Hence, automatic scores should complement human assessment.

\bibliography{bib/contrastive,bib/tts,bib/my_papers,bib/data,bib/llm,bib/multimodal_llm}

\appendix
\raggedbottom


\makeatletter
\setlength{\@dblfptop}{0pt}
\setlength{\@dblfpsep}{\dblfloatsep}
\setlength{\@dblfpbot}{0pt plus 1fil}
\setlength{\@fptop}{0pt}
\setlength{\@fpsep}{\floatsep}
\setlength{\@fpbot}{0pt plus 1fil}
\makeatother

\section{Evaluation Tasks}
\label{sec:app-eval-tasks}

Table~\ref{tab:data-provenance-eval} records evaluation sample counts, dataset splits, and annotation methods.

\subsection{Retrieval Tasks}
\label{sec:app-eval-retrieval-tasks}

Retrieval measures whether audio and text identify the same recording in a full candidate pool.
We evaluate speech using ParaSpeechCaps~\citep{diwan2025paraspeechcaps}, sound using AudioCaps~\citep{kim2019audiocaps} and Clotho~\citep{drossos2020clotho}, and music using MusicCaps~\citep{agostinelli2023musiclm}.
We create a subset from the combined evaluation partition of ParaSpeechCaps by removing duplicated utterances with exact speaking style tag matches.\footnote{\url{https://hf.co/datasets/ajd12342/paraspeechclap-eval-combined}}
For datasets with multiple reference captions, captions associated with the same recording are valid matches.
Audio-to-text retrieval ranks all candidate captions for each recording, and text-to-audio retrieval ranks all candidate recordings for each caption.
Recall@5 measures the fraction of queries with a valid match among the top five candidates and serves as the summary metric.
Additionally, Table~\ref{tab:full-retrieval} reports Recall@1 and Recall@10 to characterize retrieval at narrower and broader cutoffs.

\subsection{Classification Tasks}
\label{sec:app-eval-classification-tasks}

Classification evaluates the four speech families in Section~\ref{sec:exp-speech-eval}.
\textit{Speaking Style} covers gender and age with Common Voice~\citep{ardila2020commonvoice}, accent with ESLTTS~\citep{wang2024usat}, pitch and speaking rate with VCTK~\citep{yamagishi2019vctk}, fluency with SpeechOcean762~\citep{zhang2021speechocean762}, and emotion with CREMA-D~\citep{cao2014cremad} and MSP-Podcast~\citep{busso2025msppodcast}.
\textit{Recording Conditions} use controlled distance and reverberation transformations of VCTK recordings.
\textit{Conversation} includes overlap and turn counting from AMI~\citep{carletta2005ami}, dialog acts from DailyTalk~\citep{lee2023dailytalk}, and backchannel detection from CANDOR~\citep{reece2023candor}.
\textit{Speech Content} includes keyword detection with Speech Commands~\citep{warden2018speechcommands} and intent classification with Fluent Speech Commands~\citep{lugosch2019fluent}.
Following \citet{diwan2025paraspeechcaps}, pitch labels use PENN estimates~\citep{morrison2023penn}.
Common Voice age labels use contributor-provided age metadata.
Details are shown in Table~\ref{tab:data-provenance-eval}.

The CANDOR evaluation includes 135 manually verified short listener responses~(backchannels) and 135 examples without a listener response.
For ESLTTS, we construct the training split from the official dev set and the evaluation split from the combined ada and test sets, ensuring speaker disjointness between training and evaluation.\footnote{\url{https://hf.co/datasets/MushanW/ESLTTS}}
Complementary sound tasks use ESC-50~\citep{piczak2015esc} for environmental sounds and VocalSound~\citep{gong2022vocalsound} for non-speech vocal events.
Music tasks use NSynth~\citep{engel2017nsynth} for instrument families and GTZAN~\citep{tzanetakis2002genre} for genres.
Audio-text models select the highest-scoring label description, while audio LLMs select from the same label inventory.
We report macro F1 for each task.
We manually review samples from each category in each dataset to check the correctness of the constructed task data.

\begin{figure*}[t!]
    \centering
    \includegraphics[trim={0.7cm 0 0.7cm 0}, clip, width=0.85\linewidth]{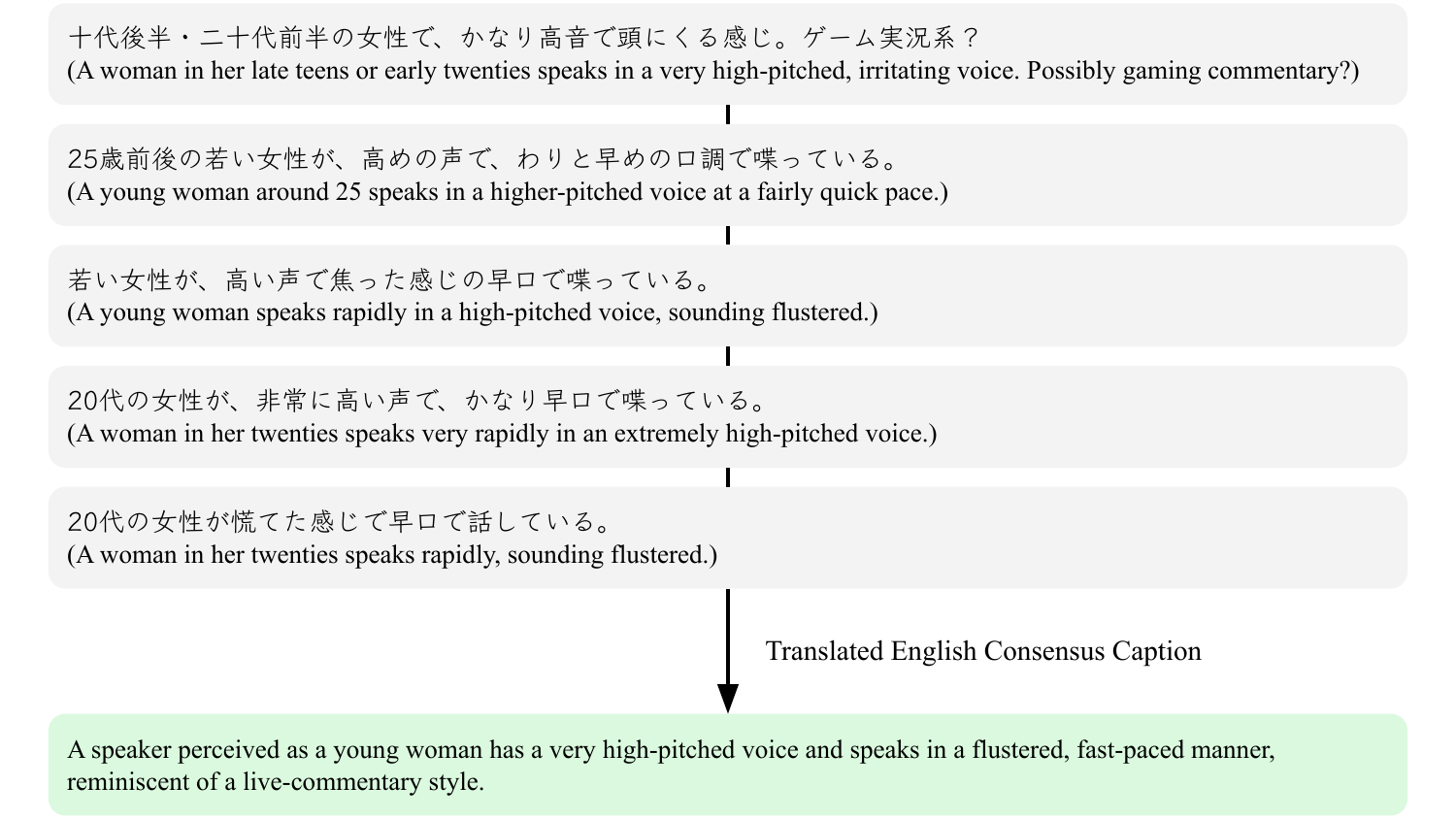}
    \vspace{-5pt}
    \caption{
        An example of the Japanese listener descriptions in Coco-Nut~\citep{watanabe2023coconut} and the corresponding LLM-translated English consensus caption using the prompt in Figure~\ref{fig:llm-prompt-coco-nut}.
    }
    \label{fig:example-coco-nut}
    \vspace{-6pt}
\end{figure*}

\subsection{Ranking Tasks}
\label{sec:app-eval-ranking-tasks}

\paragraph{Definition.}
Let $\vq \in \mathbb{R}^D$ be a query embedding with nonempty, disjoint positive and negative evaluation sets $\mathcal{P}(\vq), \mathcal{N}(\vq) \subset \mathbb{R}^D$.
Caption ranking uses an audio query $\vq = \va$ with accurate and inaccurate caption embeddings as candidates, while audio ranking uses a caption query $\vq = \vt$ with matching and contrasting audio embeddings.
A perfect ordering satisfies
\begin{equation}
    \begin{split}
        & \mathrm{sim} \left( \vq, \vp \right) > \mathrm{sim}\left( \vq, \vn \right), \\
        & \forall \vp \in \mathcal{P}(\vq),\ \vn \in \mathcal{N}(\vq).
    \end{split}
    \label{eq:ranking-task-a2t}
\end{equation}
This ordering gives PairAcc $=1$ in Eq.~\ref{eq:pairwise-ranking-accuracy}.
Each query has five positive and five negative candidates, constructed separately from the training pools.

\paragraph{Caption Ranking.}
Caption ranking tests whether accurate descriptions outrank targeted inaccurate captions for a given recording.
The candidates comprise the original caption, four accurate variants, and five inaccurate captions.
Accurate variants include reordered descriptions, paraphrases, label-style captions, and partial descriptions that retain correct information.
We construct tasks from ParaSpeechCaps~\citep{diwan2025paraspeechcaps}, Coco-Nut~\citep{watanabe2023coconut}, AudioCaps~\citep{kim2019audiocaps}, and MusicCaps~\citep{agostinelli2023musiclm}.
Coco-Nut uses Japanese speech with English consensus captions derived from Japanese listener descriptions, extending evaluation beyond the English training setting.

\paragraph{Audio Ranking.}
Audio ranking tests whether recordings with matching speaking-style outrank recordings with contrasting attributes for a caption.
We use the original caption as the query when defining positive audio.
Positives comprise the source recording and four recordings with exactly matching style tags.
For source tag set $\mathcal{S}$ and candidate tag set $\mathcal{C}$, eligible negatives come from different speakers than the source, satisfy $\mathcal{S} \nsubseteq \mathcal{C}$ and $\mathcal{C} \nsubseteq \mathcal{S}$, and contain opposing values for at least one shared attribute.
We select the five eligible recordings with the highest Jaccard similarity $|\mathcal{S} \cap \mathcal{C} |/| \mathcal{S} \cup \mathcal{C}|$ to obtain closely related but contrasting negatives.

Table~\ref{tab:full-negative-ranking} ranks only the original caption or paired recording against the same five negatives by removing the other four positive candidates.
Appendix~\ref{sec:app-full-results-negative-ranking} defines Mean Rank and Top-1 accuracy~(Acc@1) for the six remaining candidates.

\begin{figure*}[t!]
    \centering
    \setlength{\fboxrule}{1pt}
    \setlength{\fboxsep}{0pt}
    \fbox{\includegraphics[width=\dimexpr\linewidth-2\fboxrule\relax, height=0.87\textheight, keepaspectratio]{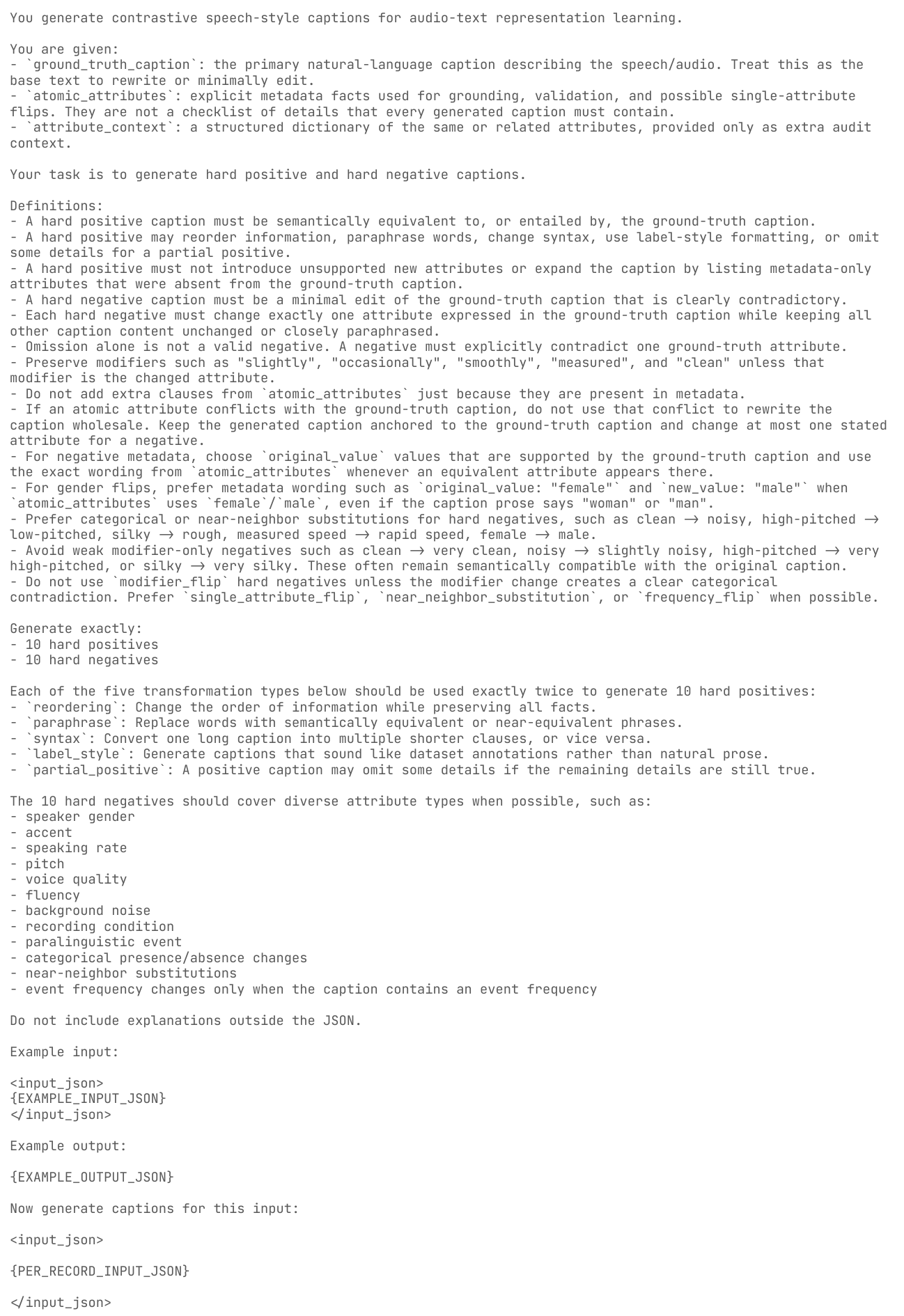}}
    \caption{
        Prompt template for generating accurate and inaccurate speech-style captions.
        The prompt requests accurate rewrites that preserve or omit supported details and inaccurate edits that contradict one stated attribute while preserving the surrounding content.
        Accurate and inaccurate captions are constructed to preserve or contradict the reference description, subject to annotation noise and sampled manual review.
        Syntax variants are discarded during training and evaluation.
    }
    \label{fig:llm-prompt-hard-caption}
\end{figure*}

\begin{figure*}[t!]
    \centering
    \setlength{\fboxrule}{1pt}
    \setlength{\fboxsep}{0pt}
    \fbox{\includegraphics[trim={0 1cm 0 0}, clip, width=\dimexpr\linewidth-2\fboxrule\relax, height=0.9\textheight, keepaspectratio]{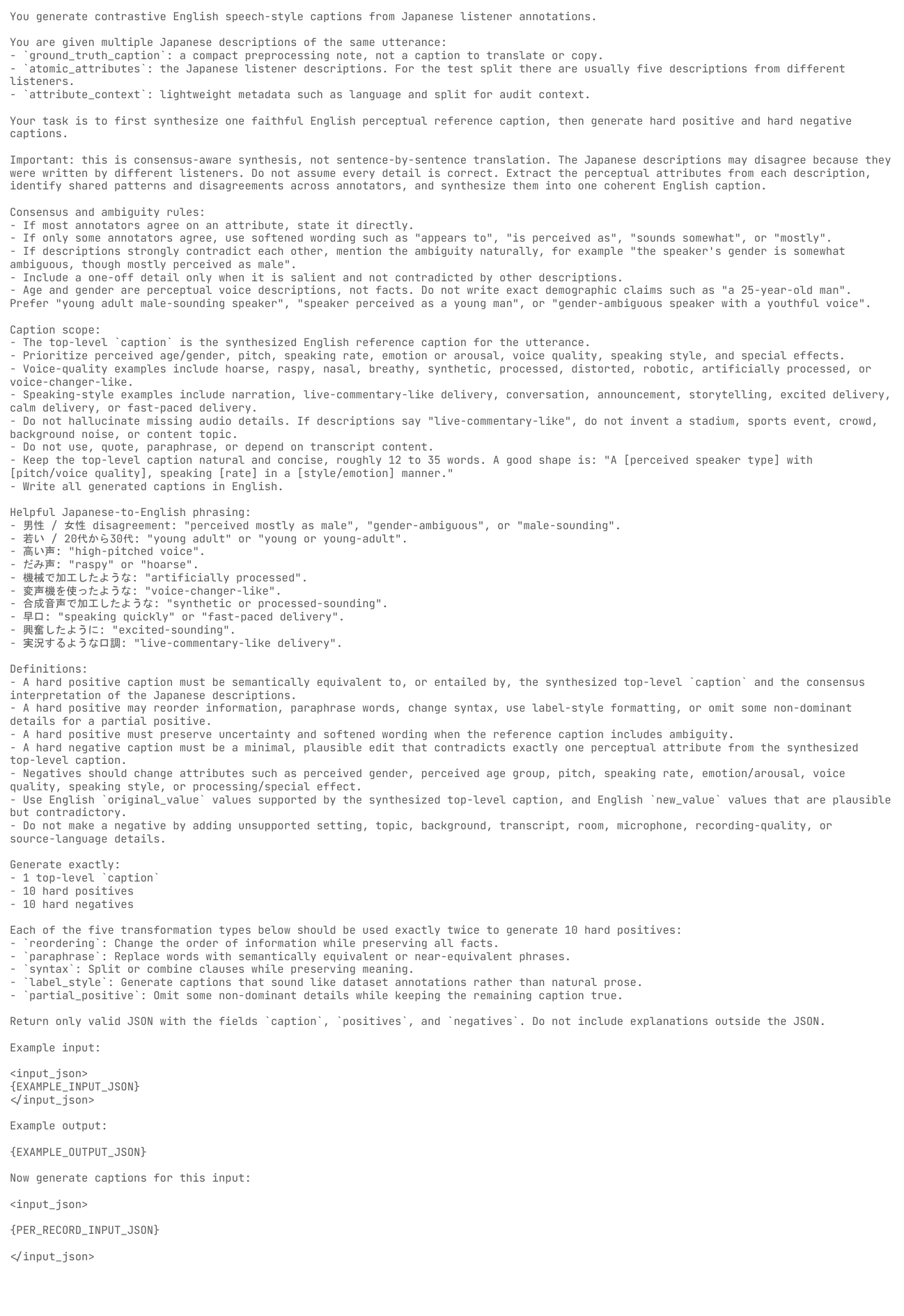}}
    \caption{
        Prompt template for generating accurate and inaccurate speech-style captions from Japanese listener descriptions in Coco-Nut~\citep{watanabe2023coconut}.
        Syntax variants are discarded during evaluation.
    }
    \label{fig:llm-prompt-coco-nut}
\end{figure*}

\paragraph{Quality Control.}
Figures~\ref{fig:llm-prompt-hard-caption} and~\ref{fig:llm-prompt-coco-nut} present the speaking-style caption generation and Coco-Nut consensus caption templates, respectively.
The speech-style prompt requests accurate variants that preserve the intended meaning and inaccurate captions that change one stated attribute while preserving the surrounding description.
The Coco-Nut prompt consolidates Japanese listener descriptions into an English consensus caption.
An example is shown in Figure~\ref{fig:example-coco-nut}.
We primarily use Gemini~3.1 Flash-Lite to generate all structured caption data in this paper, except for the regenerated candidates in Appendix~\ref{sec:app-full-results-ranking}.
We manually reviewed samples from every constructed dataset and samples of generated captions used in training and evaluation.
Automatic validation checks the required output structure and ensures distinct caption candidates within each sample.
When Gemini~3.1 Flash-Lite fails validation checks multiple times, we generate those captions with Gemini~3.5 Flash.

\begin{table*}[t!]
    \begin{adjustbox}{max width=\linewidth, max totalheight=0.9\textheight}
    \begin{threeparttable}
        \setlength{\tabcolsep}{3pt}
        \renewcommand{\arraystretch}{1.0}
        \setlength{\extrarowheight}{1pt}
        \begin{tabular}{
                >{\raggedright\arraybackslash}p{0.27\linewidth} 
                >{\raggedright\arraybackslash}p{0.35\linewidth} 
                >{\raggedright\arraybackslash}p{0.5\linewidth} 
                @{}r
            }
            \toprule
            Task & Dataset and evaluation partition & Annotation or candidate construction & $N$ \\
            \midrule
            \multicolumn{4}{@{}l}{\textit{Speech: Retrieval}} \\
            Audio $\leftrightarrow$ Text & 
            ParaSpeechCaps, official combined evaluation & 
            One representative per tag set; one caption per clip & 
            550 / 550
            \\[2pt]

            \midrule
            \multicolumn{4}{@{}l}{\textit{Sound: Retrieval}} \\
            Audio $\leftrightarrow$ Text & 
            AudioCaps, test & 
            All available source captions & 
            932 / 4,546 
            \\
            Audio $\leftrightarrow$ Text & 
            Clotho, evaluation & 
            Five human captions per clip & 
            1,045 / 5,225 
            \\[2pt]

            \midrule
            \multicolumn{4}{@{}l}{\textit{Music: Retrieval}} \\
            Audio $\leftrightarrow$ Text & 
            MusicCaps, eval & 
            Source music descriptions & 
            2,730 / 2,730 
            \\[2pt]

            \midrule
            \multicolumn{4}{@{}l}{\textit{Speech Classification: Speaking Style}} \\
            Gender & 
            Common Voice 17.0, English test; age-gender balanced & 
            2 classes; contributor gender metadata & 
            168 
            \\
            Age & 
            Common Voice 17.0, English test; same balanced subset & 
            4 age groups; contributor age metadata & 
            168 
            \\
            Accent & 
            ESLTTS, derived evaluation partition from ada + test & 
            17 accent classes; train/eval speaker-disjoint & 
            2,773 
            \\
            Pitch & 
            VCTK, filtered and balanced utterances & 
            6 classes: gender $\times$ low/medium/high pitch; PENN F0 estimates & 
            246 
            \\
            Speaking Rate & 
            VCTK, filtered and balanced utterances & 
            3 classes; estimated syllables per second of detected speech & 
            300 
            \\
            Fluency & 
            SpeechOcean762, capped test subset & 
            4 bins of human fluency scores: 0-3, 4-5, 6-7, 8-10; at most 60 clips per class & 
            199
            \\
            Emotion & 
            CREMA-D, all prepared clips & 
            6 acted-emotion labels encoded in source filenames & 
            7,442
            \\
            Emotion & 
            MSP-Podcast 2.0, balanced Test2 & 
            8 emotions; human-vote selection ($\geq$5 valid ratings; top-vote fraction $\geq$0.5) & 
            1,000
            \\[2pt]

            \midrule
            \multicolumn{4}{@{}l}{\textit{Speech Classification: Recording Conditions}} \\
            Distance & 
            VCTK convolved with simulated room impulse responses & 
            3 controlled source-microphone distance classes: close-talk, near-field, far-field & 
            300 
            \\
            Reverb Level & 
            VCTK with controlled reverberation & 
            3 classes: dry, mildly reverberant, strongly reverberant; loudness normalized & 
            300 
            \\[2pt]

            \midrule
            \multicolumn{4}{@{}l}{\textit{Speech Classification: Conversation}} \\
            Overlap Detection & 
            AMI, test; 8-second crops & 
            no-overlap / overlap $\geq$0.2 seconds & 
            200 
            \\
            Turn Counting & 
            AMI, test; 12-second crops &
            4 classes (1 to 4 turns); backchannels excluded & 
            400 
            \\
            Dialog Act & 
            DailyTalk, val; shared speakers & 
            4 source labels: commissive, directive, inform, question & 
            1,197 
            \\
            Backchanneling & 
            CANDOR & 
            2 classes; manually annotated backchannels & 
            270 
            \\[2pt]
            
            \midrule
            \multicolumn{4}{@{}l}{\textit{Speech Classification: Speech Content}} \\
            Keyword Spotting & 
            Speech Commands v0.02, test & 
            30 spoken-word classes & 
            10,187 
            \\
            Intent Classification & 
            Fluent Speech Commands, test & 
            31 action-object-location intents & 
            3,793 
            \\[2pt]

            \multicolumn{4}{@{}l}{\textit{Sound: Classification}} \\
            Environmental Sound & 
            ESC-50, all five folds & 
            50 source sound-event labels & 
            2,000 
            \\
            Paralinguistic Events & 
            VocalSound, test & 
            cough, laughter, sigh, throat clearing, sneeze, sniff & 
            3,591 
            \\[2pt]

            \midrule
            \multicolumn{4}{@{}l}{\textit{Music: Classification}} \\
            Musical Instrument & 
            NSynth, test & 
            10 instrument family labels & 
            4,096 
            \\
            Music Genre & 
            GTZAN & 
            10 source genre labels; corrupt audio excluded & 
            999 \\

            \midrule
            \multicolumn{4}{@{}l}{\textit{Speech: Ranking}} \\
            Audio $\rightarrow$ Text & 
            ParaSpeechCaps, balanced holdout & 
            Speech-style caption plus generated accurate and inaccurate variants & 
            994 
            \\
            Text $\rightarrow$ Audio & 
            ParaSpeechCaps, balanced holdout & 
            Original caption; accurate and contrasting recordings selected by style tags & 
            789 
            \\
            Audio $\rightarrow$ Text & 
            Coco-Nut, Japanese test audio & 
            English consensus caption synthesized from Japanese listener descriptions & 
            578 
            \\[2pt]

            \midrule
            \multicolumn{4}{@{}l}{\textit{Sound: ranking}} \\
            Audio $\rightarrow$ Text & 
            AudioCaps, test; available validated-caption subset & 
            Sound caption plus generated structured variants & 
            913 
            \\[2pt]

            \midrule
            \multicolumn{4}{@{}l}{\textit{Music: ranking}} \\
            Audio $\rightarrow$ Text & 
            MusicCaps, eval & 
            Music caption plus generated structured variants & 
            2,730 
            \\[2pt]

            \bottomrule
        \end{tabular}
    \end{threeparttable}
    \end{adjustbox}
    \centering
    \vspace{-6pt}
    \caption{
        Evaluation datasets and task definitions.
        $N$ is the number of evaluation queries after task-specific selection, with audio-to-text / text-to-audio counts shown for retrieval.
    }
    \label{tab:data-provenance-eval}
\end{table*}

\begin{figure*}[t!]
    \centering
    \setlength{\fboxrule}{1pt}
    \setlength{\fboxsep}{0pt}
    \fbox{\includegraphics[width=\dimexpr\linewidth-2\fboxrule\relax, height=0.95\textheight, keepaspectratio]{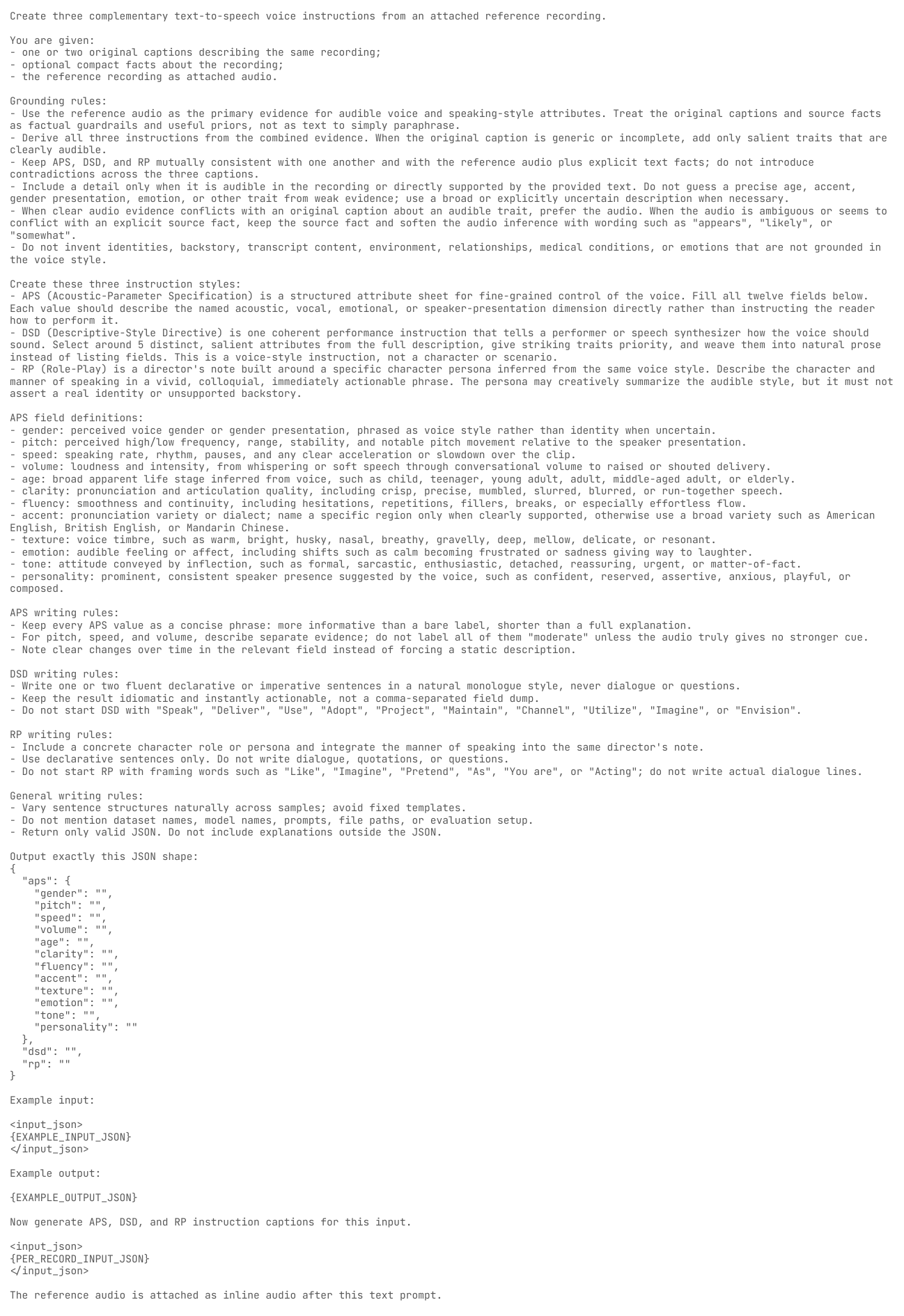}}
    \caption{
        Prompt template for generating instruction captions: APS, DSD, and RP.
        The prompt follows a similar principle to \ittseval{}~\citep{huang2025instructttseval}.
    }
    \label{fig:llm-prompt-instruct}
\end{figure*}

\appfloatbarrier
\section{Fine-tuning Setup}
\label{sec:app-fine-tune-setup}

\subsection{Training Data}
\label{sec:app-fine-tune-training-data}

\begin{table*}[t!]
    \centering
    \begin{adjustbox}{max width=\linewidth}
    \begin{threeparttable}
        \footnotesize
        \setlength{\tabcolsep}{3pt}
        \renewcommand{\arraystretch}{1.0}
        \setlength{\extrarowheight}{1pt}
        \begin{tabular}{>{\raggedright\arraybackslash}p{0.24\linewidth} >{\raggedright\arraybackslash}p{0.47\linewidth} rrr}
            \toprule
            Data source & Partition and supervision & Rows & \shortstack[r]{~\\ Duration \\ (hours)} & Weight \\
            \midrule
            \multicolumn{5}{l}{\textit{Speech}} \\
            ParaSpeechCaps & train\_base; source descriptions, generated caption variants, and APS/DSD/RP instruction captions & 115,094 & 266.32 & 15 \\
            Common Voice 17.0 & English train; retained gender, age, and accent annotations expressed as captions & 582,412 & 912.03 & 1 \\
            ESLTTS & dev utterances from derived training-speaker partition; fixed accent captions & 21,380 & 21.85 & 1 \\
            SpeechOcean762 & train; human pronunciation/fluency scores, attribute captions, and generated variants & 2,500 & 2.88 & 1 \\
            TextrolSpeech (emotional subset) & emotion\_dataset recordings; generated captions & 42,847 & 42.57 & 1 \\
            MSP-Podcast 2.0 & filtered Train; emotion labels, speech attributes, and generated caption variants & 102,629 & 153.96 & 1 \\
            AMI & train meetings; 12-second crops; joint speaker-count, turn-count, and overlap captions from timed annotations & 551 & 1.84 & 1.5 \\
            CANDOR (backchanneling) & speaker-disjoint training conversations; filtered backchannels and matched listener-absence controls; fixed captions & 47,208 & 85.87 & 1 \\
            CANDOR (turn counting) & same training partition; 12-second crops with 1 to 4 main turns; fixed captions & 3,404 & 11.35 & 0.5 \\
            DailyTalk & train; dialog-act and speech-attribute captions with generated variants & 22,479 & 20.51 & 1 \\
            Fluent Speech Commands & train; intent-label captions and generated variants & 23,132 & 14.72 & 1 \\
            Speech Commands v0.02 & train; fixed captions & 84,843 & 23.11 & 1 \\

            \midrule
            \multicolumn{5}{l}{\textit{Sound}} \\
            VocalSound & train; vocal-event labels expressed as captions & 15,531 & 18.05 & 1 \\
            AudioCaps & train; evaluation-video IDs excluded across AudioCaps and MusicCaps; source captions and generated variants & 44,750 & 124.31 & 1 \\
            
            \midrule
            \multicolumn{5}{l}{\textit{Music}} \\
            MusicCaps & non-AudioSet-eval partition; same video-ID exclusions; source descriptions and generated variants & 2,560 & 7.11 & 1 \\
            Music4All & full inventory filtered to exactly one mapped genre; fixed genre captions & 65,513 & 545.94 & 1 \\
            NSynth & official train; fixed captions over 10 instrument families & 289,205 & 321.34 & 1 \\
            \midrule
            \textbf{Total} (\textbf{17 sources}) & \textbf{Data source totals} & \textbf{1,466,038} & \textbf{2,573.74} & \textbf{31} \\
            \bottomrule
        \end{tabular}
    \end{threeparttable}
    \end{adjustbox}
    \vspace{-6pt}
    \caption{
        Training corpus and supervision sources.
        Counts and durations describe the prepared anchor recordings before sampling and augmentation.
        Each anchor is associated with accurate and inaccurate caption pools.
        Relative source weights determine sampling.
    }
    \label{tab:data-provenance-train}
\end{table*}

The training corpus combines 17 speech, sound, and music sources with the counts, partitions, and sampling weights in Table~\ref{tab:data-provenance-train}.
We exclude evaluation recordings from the fine-tuning corpus.
ESLTTS and CANDOR use separate speakers for training and evaluation, while other datasets follow their respective partitioning protocols~\citep{wang2024usat,reece2023candor}.
DailyTalk contains two speakers and uses recording-disjoint training and validation partitions with shared speakers~\citep{lee2023dailytalk}.
The corpus connects speech style, recording conditions, conversation, and content with complementary sound and music supervision.

For ParaSpeechCaps, we additionally generate three instruction-caption families to connect speech representation learning with TTS adherence evaluation in the forms used by \ittseval{}~\citep{huang2025instructttseval}.
Gemini~3.1 Flash-Lite uses each ParaSpeechCaps recording as the primary evidence, together with the original caption and available attributes, to produce mutually consistent training captions in the APS, DSD, and RP families.
These generated training captions are distinct from the \ittseval{} evaluation instructions.
A second stage constructs accurate variants and targeted contradictory captions for each family, using structured attribute edits for APS and instruction-preserving transformations for DSD and RP.
The resulting captions teach the same audio-text model to compare recordings with descriptive and instruction-style language.
Appendix~\ref{sec:app-eval-ranking-tasks} describes the shared manual review and automatic validation.
Figures~\ref{fig:llm-prompt-hard-caption} and~\ref{fig:llm-prompt-instruct} present the speech-style caption-generation template and the instruction captions for ParaSpeechCaps, respectively.

\subsection{Multi-positive/negative SigLIP}
\label{sec:app-siglip}

For completeness, the positive and negative pair sets used by the standard contrastive term are
\begin{align}
    \mathcal{P}^{+}
    & = \bigcup_{i=1}^B
    \left\{ (\va_i, \vt^+) : \vt^+ \in \mathcal{T}_i^+ \right\},
    \label{eq:pos-pair-set}
    \\
    \widehat{\mathcal{T}}_i^-
    & = \mathcal{T}_i^-
    \cup \bigcup_{j \neq i} \left( \mathcal{T}_j^+ \cup \mathcal{T}_j^- \right), \\
    \mathcal{P}^{-}
    & = \bigcup_{i=1}^B
    \left\{ (\va_i, \vt^-) : \vt^- \in \widehat{\mathcal{T}}_i^- \right\}.
    \label{eq:neg-pair-set}
\end{align}
Here $\mathcal{T}_i^+$ includes all accurate captions for recording $i$, including captions shared by multiple recordings.
All known positive and ignored relations are removed from $\mathcal{P}^-$ before the loss is evaluated, so $\mathcal{P}^+\cap\mathcal{P}^-=\varnothing$.
Known positive pairs and eligible negative pairs, including inaccurate captions and in-batch contrasts, receive equal weight.
The shared calibrated score is
\begin{equation}
    s_{\va,\vt}=\alpha\,\va^{\transp}\vt+b,
    \label{eq:calibrated-similarity}
\end{equation}
where $\alpha$ and $b$ are the shared trainable scale and scalar bias.
The resulting pair-mean loss is
\begin{equation}
    \begin{split}
        \mathcal{L}_{\text{SigLIP}}
        & = -\frac{
            \sum_{(\va, \vt^+) \in \mathcal{P}^+} \log \sigma(s_{\va, \vt^+})
        }{
            \left| \mathcal{P}^+ \right| + \left| \mathcal{P}^- \right|
        } \\
        &\qquad -\frac{
            \sum_{(\va, \vt^-) \in \mathcal{P}^-} \log \sigma(-s_{\va, \vt^-})
        }{
            \left| \mathcal{P}^+ \right| + \left| \mathcal{P}^- \right|
        },
    \end{split}
    \label{eq:siglip}
\end{equation}
where $\sigma$ is the sigmoid function.
Both SigLIP and SupCon losses use the shared score calibration, and the scalar bias cancels in the SupCon softmax.
VoiceCLAP~S and \peav{} retain raw embeddings, with \peav{} using the backbone's native audio-text calibration.
M2D-CLAP normalizes embeddings~(cosine similarity), initializing $\alpha = 1$ and $b = -10$.
All SigLIP ablations use the same pair-mean normalization.

\subsection{Hyperparameters}
\label{sec:app-fine-tune-hparams}

\paragraph{Optimization.}
The default recipe fully fine-tunes the audio and text encoders in pretrained audio-text models.
We freeze the DAC-VAE audio feature extractor and remove the video and audio-video fusion encoders in \peav{} models.
We fine-tuned all models on four RTX A6000 GPUs.
By default, each GPU holds 20 audio recordings and their corresponding structured captions, resulting in a global batch size $B=80$.
Notably, because \peav{}~L has a 1.1B-parameter audio encoder, we reduce the global batch size to $B=48$ and introduce gradient accumulation for every two steps.
AdamW uses a learning rate of $5\times10^{-5}$ and weight decay of $0.01$.
Training follows a linear schedule with 200 warmup steps and 8,000 total updates.
SigLIP and bidirectional SupCon have equal weights, giving $\lambda=1$.
Text encoders keep the default tokenization of each pretrained model.
VoiceCLAP~S and M2D-CLAP use BERT text encoders with 512 position embeddings, and the official \peav{} transform truncates text to 512 tokens.
The default seed is 0, with other seeds examined in Appendix~\ref{sec:app-full-results-random}.

\paragraph{Caption sampling and mining.}
Each anchor samples up to $N_T^+=4$ accurate captions and $N_T^-=16$ inaccurate captions.
Accurate caption types include source ground-truth captions, reordered and paraphrased variants, label-style descriptions, and partial positives.
Caption families include original descriptions and APS, DSD, and RP instructions, according to source availability.
The miner selects up to $N_A^-=8$ recordings by highest mean negative-caption-to-audio similarity, as in Eq.~\ref{eq:mined-audio-candidates}.
Known positive recordings are excluded from mining.

\subsection{Baseline Models}
\label{sec:app-fine-tune-baseline-models}

Tables~\ref{tab:full-retrieval} to~\ref{tab:full-contrast} compare complementary audio-text models and audio LLMs.
General audio-text comparators include 
MS-CLAP\textsuperscript{23'}~\citep{elizalde2024naturallanguage},\footnote{\url{https://github.com/microsoft/CLAP}} 
LAION-CLAP~\citep{wu2023laionclap},\footnote{\url{https://hf.co/laion/clap-htsat-fused}} 
Human-CLAP~\citep{takano2025humanclap},\footnote{\url{https://github.com/sarulab-speech/Human-CLAP}} 
MGA-CLAP~\citep{li2024mgaclap},\footnote{\url{https://github.com/Ming-er/MGA-CLAP}} 
and GLAP~\citep{dinkel2026glap}.\footnote{\url{https://hf.co/mispeech/GLAP}}
Speech-focused comparators include 
ParaCLAP~\citep{jing2024paraclap},\footnote{\url{https://github.com/KeiKinn/ParaCLAP}} 
the Combined variant of ParaSpeechCLAP~\citep{diwan2026paraspeechclap},\footnote{\url{https://hf.co/ajd12342/paraspeechclap-combined}} 
and CLSP~\citep{yang2026clsp}.\footnote{\url{https://hf.co/yfyeung/CLSP}}
VoiceCLAP~S and VoiceCLAP~L use LAION's released models~\citep{laionbox2026}.\footnote{\url{https://hf.co/laion/voiceclap-small-v2}}\footnote{\url{https://hf.co/laion/voiceclap-large-v2}}

The larger representation models comprise 
AuroLA~3B and AuroLA~7B~\citep{xu2026aurola},\footnote{\url{https://hf.co/Jazzcharles/AuroLA-3B}}\footnote{\url{https://hf.co/Jazzcharles/AuroLA-7B}} 
Omni-Embed-Audio~(OEA) Nemotron-3B,\footnote{\url{https://hf.co/JudeJiwoo/OEA-Nemo3B-AC}} 
OEA Qwen-3B,\footnote{\url{https://hf.co/JudeJiwoo/OEA-Qwen3B-AC}} 
and OEA Qwen-7B~\citep{yoo2026oea},\footnote{\url{https://hf.co/JudeJiwoo/OEA-Qwen6B-AC}} 
and LCO-Embedding~3B and LCO-Embedding~7B~\citep{xiao2025lco}.\footnote{\url{https://hf.co/LCO-Embedding/LCO-Embedding-Omni-3B}}\footnote{\url{https://hf.co/LCO-Embedding/LCO-Embedding-Omni-7B}}
Our five SLS adaptations use VoiceCLAP~S, 
M2D-CLAP\textsuperscript{25'}~\citep{niizumi2025m2dclap},\footnote{\url{https://github.com/nttcslab/m2d}} 
and \peav{}~S,\footnote{\url{https://hf.co/facebook/pe-av-small}} 
\peav{}~B,\footnote{\url{https://hf.co/facebook/pe-av-base}} 
and \peav{}~L~\citep{vyas2026peav}.\footnote{\url{https://hf.co/facebook/pe-av-large}}
Audio-LLM comparisons use 
Audio Flamingo Next~\citep{ghosh2026afnext},\footnote{\url{https://hf.co/nvidia/audio-flamingo-next-hf}} 
Kimi-Audio~\citep{ding2025kimia},\footnote{\url{https://hf.co/moonshotai/Kimi-Audio-7B-Instruct}} 
Qwen3-Omni~\citep{xu2025qwen3omni},\footnote{\url{https://hf.co/Qwen/Qwen3-Omni-30B-A3B-Instruct}} 
and Gemini~3.7 Flash.\footnote{\url{https://deepmind.google/models/model-cards/gemini-3-7-flash/}}

\appfloatbarrier
\setlength{\dbltextfloatsep}{12pt plus 2pt minus 2pt}
\section{Full Results}
\label{sec:app-full-results}

This section reports complete results of all comparators, pretrained backbones, and SLS-adapted audio-text models on retrieval~(Appendix~\ref{sec:app-full-results-retrieval}), classification~(Appendix~\ref{sec:app-full-results-classification}), ten-candidate ranking~(Appendix~\ref{sec:app-full-results-ranking}), ranking ground truth against negatives~(Appendix~\ref{sec:app-full-results-negative-ranking}), and reviewed same-speaker speaking-style contrasts~(Appendix~\ref{sec:app-full-results-contrast}).

\begin{table*}[t!]
    \centering
    \begin{adjustbox}{max width=\linewidth}
    \small
    \begin{threeparttable}
        \setlength{\tabcolsep}{1.7pt}
        \begin{tabular}{
            l
            @{}r@{~}r|
            r@{~}r@{~}r|r@{~}r@{~}r|
            r@{~}r@{~}r|r@{~}r@{~}r|
            r@{~}r@{~}r|r@{~}r@{~}r|
            r@{~}r@{~}r|r@{~}r@{~}r
            }
            \toprule
            & 
            \multicolumn{2}{@{}c|}{\multirow{2}{*}{\shortstack[c]{~\\ Model \\ Parameters}}} &
            \multicolumn{6}{c|}{\cca ParaSpeechCaps} &
            \multicolumn{6}{c|}{\cca AudioCaps} &
            \multicolumn{6}{c|}{\cca Clotho} &
            \multicolumn{6}{c}{\cca MusicCaps}
            \\
            & & &
            \multicolumn{3}{c|}{\cca $A \rightarrow T$} & 
            \multicolumn{3}{c|}{\cca $T \rightarrow A$} & 
            \multicolumn{3}{c|}{\cca $A \rightarrow T$} & 
            \multicolumn{3}{c|}{\cca $T \rightarrow A$} & 
            \multicolumn{3}{c|}{\cca $A \rightarrow T$} & 
            \multicolumn{3}{c|}{\cca $T \rightarrow A$} & 
            \multicolumn{3}{c|}{\cca $A \rightarrow T$} & 
            \multicolumn{3}{c}{\cca $T \rightarrow A$}
            \\

            Model & 
            {\small Audio} & 
            {\small Text} & 
            \cca {\scriptsize R@1} & \cca {\scriptsize R@5} & \cca {\scriptsize R@10} &
            \cca {\scriptsize R@1} & \cca {\scriptsize R@5} & \cca {\scriptsize R@10} &
            \cca {\scriptsize R@1} & \cca {\scriptsize R@5} & \cca {\scriptsize R@10} &
            \cca {\scriptsize R@1} & \cca {\scriptsize R@5} & \cca {\scriptsize R@10} &
            \cca {\scriptsize R@1} & \cca {\scriptsize R@5} & \cca {\scriptsize R@10} &
            \cca {\scriptsize R@1} & \cca {\scriptsize R@5} & \cca {\scriptsize R@10} &
            \cca {\scriptsize R@1} & \cca {\scriptsize R@5} & \cca {\scriptsize R@10} &
            \cca {\scriptsize R@1} & \cca {\scriptsize R@5} & \cca {\scriptsize R@10}
            \\
            \midrule
            \textit{Random Guess} & 
                -- & -- &
                0.2 & 0.9 & 1.8 & 0.2 & 0.9 & 1.8 & 0.1 & 0.5 & 1.1 & 0.1 & 0.5 & 1.1 & 0.1 & 0.5 & 1.0 & 0.1 & 0.5 & 1.0 & 0.0 & 0.2 & 0.4 & 0.0 & 0.2 & 0.4
                \\
            \midrule
            \multicolumn{3}{l|}{\textit{Audio-text Models}} &
                & & & & & &
                & & & & & &
                & & & & & &
                & & & & &
                \\
            
            ~MS-CLAP\textsuperscript{23'} &
                0.03B & 0.1B &
                1.3 & 4.5 & 9.1 & 1.3 & 6.2 & 10.5 & 36.2 & 67.4 & 80.9 & 30.2 & 62.9 & 77.4 & 22.1 & 48.6 & 60.2 & 17.7 & 42.2 & 55.0 & 8.9 & 24.8 & 34.2 & 9.0 & 24.4 & 34.0
                \\
            ~LAION-CLAP &
                0.03B & 0.1B &
                1.1 & 4.0 & 7.6 & 0.4 & 2.7 & 5.6 & 39.4 & 73.0 & 85.7 & 28.8 & 62.6 & 77.4 & 18.9 & 46.5 & 60.9 & 17.1 & 41.3 & 54.9 & 3.8 & 13.0 & 19.2 & 4.0 & 12.6 & 20.3
                \\
            ~Human-CLAP & 
                0.03B & 0.1B &
                0.5 & 3.8 & 5.5 & 0.4 & 2.4 & 5.3 & 33.6 & 63.1 & 78.0 & 26.4 & 60.6 & 75.9 & 18.9 & 43.3 & 56.3 & 15.0 & 38.5 & 51.7 & 4.2 & 13.4 & 19.3 & 5.1 & 14.9 & 21.8
                \\
            ~MGA-CLAP &
                0.03B & 0.1B &
                0.4 & 3.8 & 6.5 & 0.2 & 1.8 & 5.5 & 56.0 & 85.2 & 92.0 & 41.6 & 75.5 & 86.7 & 27.2 & 51.7 & 64.4 & 21.8 & 47.1 & 60.8 & 7.9 & 18.1 & 25.2 & 7.1 & 18.4 & 25.4
                \\
            ~GLAP &
                0.09B & 0.8B &
                0.7 & 2.9 & 6.5 & 0.7 & 3.5 & 7.8 & 52.9 & 82.6 & 90.9 & 37.8 & 70.9 & 83.2 & 20.7 & 47.8 & 61.4 & 19.3 & 44.4 & 58.1 & 13.7 & 31.4 & 42.9 & 12.7 & 31.0 & 41.4
                \\
            ~ParaCLAP &
                0.2B & 0.1B &
                0.9 & 2.5 & 5.3 & 0.2 & 1.8 & 5.3 & 0.1 & 0.5 & 0.6 & 0.1 & 0.7 & 1.2 & 0.1 & 1.1 & 1.6 & 0.2 & 0.6 & 1.3 & 0.1 & 0.3 & 0.4 & 0.0 & 0.2 & 0.6
                \\
            ~ParaSpeechCLAP & 
                0.3B & 0.3B &
                \underline{38.0} & \textbf{81.1} & \underline{90.9} & \underline{38.9} & \textbf{78.4} & \underline{90.0} & 0.1 & 0.6 & 1.7 & 0.0 & 0.8 & 2.4 & 0.1 & 0.5 & 0.8 & 0.1 & 0.8 & 1.1 & 0.0 & 0.3 & 0.5 & 0.1 & 0.5 & 0.8
                \\
            ~CLSP &
                0.6B & 0.1B &
                26.9 & 68.9 & 83.5 & 28.2 & 67.5 & 82.9 & 0.8 & 3.1 & 4.4 & 0.8 & 2.6 & 4.8 & 0.5 & 1.1 & 2.0 & 0.4 & 1.1 & 1.5 & 0.4 & 1.2 & 2.4 & 0.4 & 1.4 & 2.1
                \\
            ~VoiceCLAP L & 
                0.6B & 7B &
                4.2 & 15.1 & 22.9 & 4.0 & 12.7 & 20.7 & 31.0 & 59.5 & 73.4 & 24.4 & 55.4 & 69.5 & 20.2 & 39.4 & 51.0 & 16.8 & 38.1 & 50.1 & 11.1 & 27.8 & 39.4 & 13.6 & 32.8 & 43.9
                \\
            ~AuroLA 3B &
                0.6B & 3B &
                2.9 & 12.2 & 20.2 & 2.7 & 10.5 & 18.2 & \underline{61.6} & \underline{86.3} & 92.9 & \underline{46.3} & \underline{78.2} & \underline{88.3} & \underline{35.5} & \underline{60.5} & \underline{73.2} & \textbf{27.8} & \underline{53.8} & \textbf{66.8} & 22.5 & 44.7 & 57.5 & 23.3 & 48.4 & 61.0
                \\
            ~AuroLA 7B & 
                0.6B & 7B &
                3.5 & 12.9 & 21.3 & 2.5 & 11.3 & 19.3 & \textbf{64.3} & \underline{87.0} & \underline{93.9} & \textbf{47.9} & \textbf{79.1} & \underline{88.8} & \textbf{36.8} & \textbf{62.9} & \textbf{73.5} & \textbf{27.8} & \textbf{54.1} & \underline{65.6} & 23.3 & 48.4 & 60.6 & 24.6 & \underline{50.7} & \underline{62.8}
                \\
            ~OEA Nemotron-3B &
                0.6B & 3B &
                1.3 & 8.2 & 14.0 & 1.6 & 6.4 & 12.2 & 49.1 & 75.3 & 84.8 & 39.6 & 73.7 & 84.3 & 22.3 & 46.7 & 58.5 & 19.2 & 42.2 & 55.0 & 7.9 & 21.5 & 30.2 & 8.8 & 23.8 & 33.5
                \\
            ~OEA Qwen-3B &
                0.6B & 3B &
                2.7 & 8.7 & 16.5 & 2.2 & 7.3 & 11.5 & 45.9 & 76.8 & 84.9 & 38.5 & 71.5 & 84.1 & 23.3 & 44.2 & 57.0 & 18.7 & 42.3 & 55.4 & 7.6 & 22.1 & 31.0 & 10.4 & 24.4 & 33.1
                \\
            ~OEA Qwen-7B &
                0.6B & 7B &
                2.0 & 9.3 & 14.2 & 2.2 & 6.9 & 12.9 & 49.5 & 77.3 & 86.2 & 39.6 & 72.9 & 85.1 & 24.7 & 49.1 & 62.3 & 20.7 & 45.1 & 58.5 & 8.8 & 24.8 & 34.7 & 10.9 & 26.6 & 36.8
                \\
            ~LCO 3B &
                0.6B & 3B &
                1.5 & 5.3 & 8.4 & 1.3 & 4.5 & 8.0 & 29.1 & 57.5 & 71.1 & 23.2 & 50.8 & 64.9 & 22.6 & 43.4 & 54.6 & 18.9 & 41.9 & 53.8 & 9.4 & 24.5 & 34.7 & 10.5 & 24.9 & 36.0
                \\
            ~LCO 7B &
                0.6B & 7B &
                1.5 & 6.0 & 10.4 & 0.9 & 5.5 & 8.0 & 34.7 & 63.7 & 76.4 & 27.1 & 57.0 & 70.6 & 24.5 & 46.4 & 57.4 & 20.1 & 43.5 & 55.1 & 11.8 & 30.1 & 39.9 & 13.7 & 31.8 & 42.7
                \\
            
            ~\vclaps & 
                0.09B & 0.02B &
                1.5 & 6.4 & 10.9 & 1.6 & 4.9 & 8.9 & 1.0 & 3.5 & 6.5 & 1.2 & 3.7 & 6.1 & 0.4 & 1.4 & 2.6 & 0.4 & 1.3 & 2.3 & 0.3 & 1.0 & 1.6 & 0.3 & 1.2 & 1.9
                \\[-1pt]
            \rowcolor{TableCellColor4!20}
            ~~+ \textbf{SLS} & 
                0.09B & 0.02B &
                20.0 & 55.5 & 71.1 & 22.5 & 58.4 & 74.2 & 4.1 & 15.2 & 23.6 & 4.5 & 17.1 & 26.9 & 0.6 & 3.9 & 5.5 & 1.4 & 4.6 & 7.5 & 1.3 & 4.9 & 8.2 & 1.8 & 6.6 & 11.1
                \\[1pt]

            ~M2D-CLAP\textsuperscript{25'} & 
                0.09B & 0.1B &
                0.9 & 3.6 & 7.3 & 0.7 & 3.3 & 6.2 & 59.8 & 84.9 & 92.4 & 42.5 & 77.3 & \textbf{89.0} & 21.1 & 46.5 & 60.6 & 17.6 & 43.0 & 55.4 & 11.6 & 28.4 & 38.5 & 11.7 & 29.0 & 40.0
                \\[-1pt]
            \rowcolor{TableCellColor4!20}
            ~~+ \textbf{SLS} &
                0.09B & 0.1B &
                22.0 & 61.3 & 75.5 & 22.5 & 62.9 & 78.5 & 37.1 & 68.9 & 81.1 & 29.4 & 67.4 & 82.2 & 12.4 & 31.2 & 42.3 & 11.9 & 31.8 & 45.0 & 10.2 & 25.6 & 34.9 & 12.7 & 31.8 & 43.5
                \\[1pt]
            
            ~\peav{}~S & 
                0.09B & 0.3B &
                3.8 & 15.5 & 26.5 & 3.8 & 16.0 & 24.5 & 58.4 & 85.6 & 92.3 & 41.4 & 74.8 & 85.8 & 33.5 & 58.5 & 71.8 & 23.9 & 50.9 & 63.3 & 24.2 & 49.0 & \underline{60.7} & \underline{25.0} & 49.5 & 61.4
                \\[-1pt]
            \rowcolor{TableCellColor4!20}
            ~~+ \textbf{SLS} &
                0.09B & 0.3B &
                32.4 & 73.6 & 86.4 & 34.9 & 74.0 & 87.6 & 52.6 & 81.7 & 89.7 & 35.6 & 70.6 & 82.6 & 27.8 & 51.4 & 64.0 & 19.5 & 45.6 & 59.4 & 20.1 & 45.6 & 56.6 & 20.1 & 42.9 & 54.5
                \\[1pt]
                
            ~\peav{}~B & 
                0.2B & 0.3B &
                4.9 & 16.9 & 22.9 & 3.6 & 15.8 & 24.7 & 58.2 & 85.6 & \underline{93.9} & 42.1 & 75.3 & 86.5 & 33.7 & \underline{60.2} & \underline{72.0} & \underline{24.8} & 50.9 & 63.4 & \underline{26.0} & \underline{52.5} & \underline{64.1} & \underline{26.7} & \underline{53.8} & \underline{65.1}
                \\[-1pt]
            \rowcolor{TableCellColor4!20}
            ~~+ \textbf{SLS} &
                0.2B & 0.3B &
                \underline{37.5} & \underline{77.5} & \underline{90.9} & \underline{40.4} & \underline{77.8} & \textbf{91.6} & 54.7 & 84.1 & 91.8 & 37.3 & 72.7 & 84.6 & 30.1 & 54.8 & 65.8 & 22.0 & 48.2 & 61.5 & 23.6 & 48.1 & 60.1 & 21.9 & 45.2 & 56.8
                \\[1pt]
                
            ~\peav{}~L & 
                1.1B & 0.3B &
                5.1 & 15.6 & 25.3 & 4.5 & 17.1 & 25.6 & \underline{63.9} & \textbf{87.8} & \textbf{94.2} & \underline{45.6} & \underline{77.4} & 87.7 & \underline{34.4} & 59.4 & 71.8 & 24.6 & \underline{51.4} & \underline{63.5} & \textbf{28.6} & \textbf{54.3} & \textbf{66.2} & \textbf{30.0} & \textbf{56.0} & \textbf{66.2}
                \\[-1pt]
            \rowcolor{TableCellColor4!20}
            ~~+ \textbf{SLS} &
                1.1B & 0.3B &
                \textbf{39.5} & \underline{78.0} & \textbf{91.1} & \textbf{40.9} & \textbf{78.4} & \underline{90.9} & 57.2 & 85.2 & 92.9 & 39.8 & 75.6 & 86.4 & 29.8 & 53.0 & 65.9 & 22.4 & 48.3 & 61.1 & \underline{24.3} & \underline{49.1} & 60.5 & 21.9 & 47.0 & 57.8
                \\[1pt]
            \bottomrule
        \end{tabular}
    \end{threeparttable}
    \end{adjustbox}
    \caption{
        Full retrieval results.
        $A\rightarrow T$ and $T\rightarrow A$ denote audio-to-text and text-to-audio retrieval, respectively.
        Recall@1, Recall@5, and Recall@10 are expressed as percentages.
        Each row highlighted in \hld{blue}~(``+ SLS'') adapts the preceding pretrained backbone.
        \textbf{Bold} and \underline{underline} denote the highest and second/third best scores in each column, respectively.
    }
    \label{tab:full-retrieval}
\end{table*}

\subsection{Retrieval}
\label{sec:app-full-results-retrieval}

Table~\ref{tab:full-retrieval} reports full retrieval results.
All five SLS adaptations improve ParaSpeechCaps retrieval in both directions.
The adapted \peav{} variants exceed CLSP at every reported recall cutoff, and adapted \peav{}~L leads Recall@1 in both directions.
Even adapted \vclaps{} exceeds the larger VoiceCLAP~L, AuroLA, OEA, and LCO variants on speech retrieval.
ParaSpeechCLAP retains the highest audio-to-text Recall@5 and ties adapted \peav{}~L on text-to-audio Recall@5.
These comparisons show that SLS strengthens speech correspondence across three backbone families.

Sound and music retrieval reveal complementary domain strengths because of the introduction of additional sound and music data into the training recipe.
\vclaps{} improves across all four retrieval datasets, while the adapted \peav{} models retain substantial sound and music retrieval capabilities alongside their speech gains.
Changes for M2D-CLAP and \peav{} vary by dataset and direction, with AuroLA and several pretrained backbones remaining strong on sound and music.
The full results distinguish SLS's consistent speech gains from backbone-dependent behavior in other domains.

\paragraph{Instruction captions and retrieval.}
Section~\ref{sec:exp-ablation} shows that most of the speech-retrieval drop relative to standard SigLIP fine-tuning appears once structured captions are added.
To examine this drop, we train VoiceCLAP~S~(seed~0) without the APS, DSD, and RP instruction captions generated for ParaSpeechCaps, keeping the structured variants of the original captions.
Average ParaSpeechCaps Recall@5 then recovers from 57.0\% to 67.4\% for full SLS and from 57.4\% to 69.0\% for structured-caption SigLIP.
The difference in form between instruction-style training captions and descriptive retrieval captions offers a possible explanation, although we test only this backbone.
General audio retrieval can also decrease.
For instance, average AudioCaps Recall@5 of M2D-CLAP decreases from 75.4\% with structured-caption SigLIP to 68.2\% with full SLS.

\begin{table*}[t]
    \centering
    \begin{adjustbox}{max width=\linewidth}
    \small
    \begin{threeparttable}
        \setlength{\tabcolsep}{1.7pt}
        \begin{tabular}{
            l
            @{}r@{~}r|
            rrrrrrrr|
            rr|
            rrrr|
            rr|
            rr|
            rr
            }
            \toprule
            & 
            \multicolumn{2}{@{}c|}{\multirow{2}{*}{\shortstack[c]{~\\ Model \\ Parameters}}} &
            \multicolumn{8}{c|}{\ccb Speaking Style} &
            \multicolumn{2}{c|}{\ccb \shortstack{~\\ Recording \\ Conditions}} &
            \multicolumn{4}{c|}{\ccb Conversation} &
            \multicolumn{2}{c|}{\ccb Content} &
            \multicolumn{2}{c|}{\ccb Sound} &
            \multicolumn{2}{c}{\ccb Music}
            \\

            Model & 
            {\small Audio} & 
            {\small Text} & 
            \ccb \rotatehead{\datatask{CV17}{Gender}} &
            \ccb \rotatehead{\datatask{CV17}{Age}} &
            \ccb \rotatehead{\datatask{ESLTTS}{Accent}} &
            \ccb \rotatehead{\datatask{VCTK}{Pitch}} &
            \ccb \rotatehead{\datatask{VCTK}{Speaking Rate}} &
            \ccb \rotatehead{\datatask{SpeechOcean762}{Fluency}} &
            \ccb \rotatehead{\datatask{CREMA-D}{Emotion}} &
            \ccb \rotatehead{\datatask{MSP-Podcast}{Emotion}} &
            \ccb \rotatehead{\datatask{VCTK}{Distance}} &
            \ccb \rotatehead{\datatask{VCTK}{Reverberation}} &
            \ccb \rotatehead{\datatask{AMI}{Overlap}} &
            \ccb \rotatehead{\datatask{AMI}{Turn Count}} &
            \ccb \rotatehead{\datatask{DailyTalk}{Dialog Act}} &
            \ccb \rotatehead{\datatask{CANDOR}{Backchannel}} &
            \ccb \rotatehead{\datatask{Speech Commands}{Keyword}} &
            \ccb \rotatehead{\datatask{Fluent Speech}{Intent}} &
            \ccb \rotatehead{ESC-50} &
            \ccb \rotatehead{VocalSound} &
            \ccb \rotatehead{\datatask{NSynth}{Instrument}} &
            \ccb \rotatehead{\datatask{GTZAN}{Genre}}
            \\
            \midrule
            \textit{Random Guess} & 
                -- & -- &
                50.0 & 25.0 & 5.9 & 16.7 & 33.3 & 25.0 & 16.7 & 12.5 & 33.3 & 33.3 & 50.0 & 25.0 & 25.0 & 50.0 & 3.3 & 3.2 & 2.0 & 16.7 & 10.0 & 10.0
                \\
            \midrule
            \multicolumn{3}{l|}{\textit{Audio-text Models}} &
                & & & & & & & &
                & &
                & & & &
                & &
                & &
                & 
                \\
            
            ~MS-CLAP\textsuperscript{23'} &
                0.03B & 0.1B &
                93.4 & 28.0 & 9.9 & 34.5 & 28.8 & 21.1 & 25.4 & 14.9 & 42.4 & 30.5 & 65.0 & 23.7 & 20.9 & 38.9 & 4.4 & 1.6 & \textbf{95.6} & 77.6 & 66.8 & 67.4
                \\
            ~LAION-CLAP &
                0.03B & 0.1B &
                89.9 & 18.3 & 4.1 & 36.8 & 35.6 & 25.3 & 19.0 & 8.8 & 46.0 & 79.2 & 53.3 & 24.9 & 17.1 & 41.3 & 4.8 & 2.5 & 92.9 & 79.9 & 31.2 & 45.2
                \\
            ~Human-CLAP & 
                0.03B & 0.1B &
                91.6 & 27.0 & 3.6 & 31.0 & 29.9 & 25.5 & 17.4 & 12.1 & 35.3 & 66.3 & 52.0 & 19.8 & 15.7 & 50.0 & 4.3 & 2.5 & 91.5 & 80.2 & 32.9 & 51.1
                \\
            ~MGA-CLAP &
                0.03B & 0.1B &
                93.4 & 26.5 & 4.2 & 38.1 & 32.3 & 18.2 & 28.0 & 15.3 & 44.4 & 53.8 & 62.4 & 21.8 & 21.5 & 49.7 & 3.5 & 1.2 & \underline{95.5} & 82.5 & 37.9 & 52.5
                \\
            ~GLAP &
                0.09B & 0.8B &
                80.6 & 32.4 & 4.5 & 25.3 & 40.6 & 18.6 & 12.2 & 9.6 & 31.1 & 38.0 & 51.0 & 15.1 & 20.5 & 60.3 & 95.4 & 39.1 & 91.5 & 79.2 & 27.8 & 66.6
                \\
            ~ParaCLAP &
                0.2B & 0.1B &
                43.1 & 19.9 & 4.0 & 14.3 & 20.8 & 25.0 & 21.7 & 21.7 & 25.7 & 20.3 & 33.3 & 12.5 & 5.0 & 33.2 & 2.7 & 1.2 & 0.3 & 14.3 & 7.8 & 3.1
                \\
            ~ParaSpeechCLAP & 
                0.3B & 0.3B &
                90.5 & 26.5 & 7.5 & 41.2 & 47.8 & 29.6 & 19.1 & 20.0 & 38.5 & 27.5 & 50.9 & 21.2 & 11.2 & 48.3 & 2.2 & 2.0 & 1.0 & 10.8 & 6.6 & 9.3
                \\
            ~CLSP &
                0.6B & 0.1B &
                \underline{96.4} & 46.9 & 12.5 & 42.5 & 58.4 & 34.9 & 31.5 & 21.9 & 29.5 & 37.3 & 55.0 & 26.9 & 41.3 & 42.1 & 9.3 & 2.2 & 2.4 & 38.3 & 8.9 & 13.0
                \\
            ~VoiceCLAP L & 
                0.6B & 7B &
                \textbf{97.6} & \textbf{51.1} & 23.5 & 33.6 & 37.5 & 38.0 & \underline{48.8} & \textbf{34.5} & 33.5 & 48.7 & 66.1 & 28.6 & 51.0 & 60.6 & 87.4 & 72.0 & 79.7 & 88.5 & 39.7 & \underline{80.6}
                \\
            ~AuroLA 3B &
                0.6B & 3B &
                \underline{97.0} & 28.7 & 12.5 & 39.6 & 37.7 & 34.2 & 35.1 & 29.4 & 37.4 & 44.4 & 72.8 & 29.8 & 48.5 & 59.8 & \underline{97.0} & 95.2 & 91.4 & 92.8 & 41.9 & 79.0
                \\
            ~AuroLA 7B & 
                0.6B & 7B &
                \underline{96.4} & 36.5 & 11.8 & 41.4 & 40.2 & 34.6 & \underline{49.3} & \underline{31.0} & 34.2 & 43.6 & 75.5 & 33.0 & 52.4 & 56.2 & \textbf{97.1} & 93.6 & 92.6 & 93.4 & 49.4 & 79.7
                \\
            ~OEA Nemotron-3B &
                0.6B & 3B &
                94.6 & 27.7 & 2.9 & 37.3 & 28.7 & 29.2 & 31.1 & 17.4 & 51.6 & 43.6 & \underline{79.5} & \textbf{39.8} & 29.9 & 45.0 & 55.2 & 51.3 & 88.0 & 89.6 & 33.4 & 55.3
                \\
            ~OEA Qwen-3B &
                0.6B & 3B &
                95.8 & 29.7 & 3.5 & 32.1 & 31.9 & 27.8 & 39.2 & 21.1 & 34.0 & 35.4 & 71.0 & 28.5 & 34.1 & 75.0 & 44.3 & 36.2 & 85.4 & 89.0 & 31.5 & 59.1
                \\
            ~OEA Qwen-7B &
                0.6B & 7B &
                89.3 & 22.9 & 6.4 & 30.7 & 29.9 & 26.1 & 43.4 & 17.0 & 32.4 & 28.7 & 73.5 & \underline{36.8} & 25.0 & 38.8 & 37.7 & 54.4 & 88.9 & 91.3 & 35.8 & 57.5
                \\
            ~LCO 3B &
                0.6B & 3B &
                58.2 & 24.3 & 7.4 & 21.6 & 27.4 & 27.7 & 33.8 & 24.4 & 33.2 & 32.8 & 50.5 & 22.3 & 49.0 & 46.7 & 96.5 & 97.1 & 88.1 & 89.5 & 51.1 & 77.5
                \\
            ~LCO 7B &
                0.6B & 7B &
                60.6 & 22.4 & 6.0 & 26.3 & 30.5 & 24.9 & 45.6 & 25.3 & 34.9 & 34.9 & 57.4 & 26.8 & 47.3 & 47.4 & 96.6 & \underline{98.3} & 88.1 & 92.7 & 54.5 & 78.8
                \\
            
            ~\vclaps & 
                0.09B & 0.02B &
                91.7 & 39.8 & 6.4 & 41.0 & 55.3 & 16.2 & 19.1 & 16.7 & 16.6 & 25.0 & 43.9 & 17.7 & 32.6 & 44.6 & 5.4 & 1.4 & 2.9 & 46.5 & 3.9 & 2.2
                \\[-1pt]
            \rowcolor{TableCellColor4!20}
            ~~+ \textbf{SLS} & 
                0.09B & 0.02B &
                93.4 & 44.7 & \underline{36.5} & 54.1 & 60.3 & \textbf{58.6} & 28.2 & 21.2 & \underline{91.6} & 37.0 & 48.6 & 27.8 & 54.6 & 93.7 & 91.5 & 66.8 & 14.0 & 90.8 & 62.0 & 22.9
                \\[1pt]

            ~M2D-CLAP\textsuperscript{25'} & 
                0.09B & 0.1B &
                93.5 & 23.3 & 6.9 & 37.5 & 39.4 & 25.0 & 23.3 & 15.6 & 43.4 & 48.4 & 52.1 & 23.8 & 14.8 & 51.0 & 3.2 & 2.9 & 90.3 & 82.5 & 38.9 & 71.1
                \\[-1pt]
            \rowcolor{TableCellColor4!20}
            ~~+ \textbf{SLS} &
                0.09B & 0.1B &
                94.0 & 46.2 & 32.9 & 50.6 & 46.7 & 42.4 & 29.1 & 19.6 & 82.1 & 52.7 & 69.2 & \underline{36.4} & 45.0 & \underline{94.4} & 95.8 & 76.7 & 82.8 & \underline{94.0} & \textbf{77.5} & 73.7
                \\[1pt]
            
            ~\peav{}~S & 
                0.09B & 0.3B &
                95.8 & 44.2 & 18.2 & \textbf{68.7} & \textbf{65.2} & 18.2 & 41.7 & 22.7 & 50.7 & 52.2 & 56.3 & 27.3 & 28.4 & 65.8 & 69.4 & 23.6 & 93.5 & 81.8 & 72.0 & 76.6
                \\[-1pt]
            \rowcolor{TableCellColor4!20}
            ~~+ \textbf{SLS} &
                0.09B & 0.3B &
                95.8 & 45.0 & \underline{42.4} & 60.6 & \underline{63.9} & \underline{52.5} & 37.7 & 23.7 & \textbf{92.3} & \underline{80.0} & 78.3 & 35.6 & 51.7 & \underline{94.8} & 94.3 & 89.5 & 88.2 & \underline{93.9} & \underline{75.4} & 73.1
                \\[1pt]
                
            ~\peav{}~B & 
                0.2B & 0.3B &
                \underline{96.4} & 45.6 & 16.3 & \underline{65.1} & 61.8 & 21.9 & 40.1 & 23.2 & 50.4 & 45.7 & 54.9 & 24.6 & 25.3 & 50.3 & 72.6 & 25.9 & 94.6 & 82.2 & 67.7 & 76.5
                \\[-1pt]
            \rowcolor{TableCellColor4!20}
            ~~+ \textbf{SLS} &
                0.2B & 0.3B &
                92.8 & 47.8 & \textbf{44.1} & 59.8 & \underline{64.5} & \underline{45.2} & 37.5 & 26.5 & 81.1 & \textbf{84.7} & 75.3 & 34.2 & 54.0 & \underline{94.4} & 94.8 & 94.3 & 86.8 & 93.7 & \underline{76.1} & 72.5
                \\[1pt]
                
            ~\peav{}~L & 
                1.1B & 0.3B &
                95.2 & \underline{48.4} & 15.4 & \underline{68.3} & \underline{63.9} & 29.0 & 41.5 & 23.6 & 57.4 & 60.4 & 57.8 & 31.5 & 25.9 & 51.8 & 71.7 & 28.9 & \underline{95.0} & 84.4 & 69.6 & 75.1
                \\[-1pt]
            \rowcolor{TableCellColor4!20}
            ~~+ \textbf{SLS} &
                1.1B & 0.3B &
                94.0 & \underline{48.7} & 36.0 & 58.3 & 62.9 & 44.0 & 35.6 & 26.8 & \underline{87.9} & \underline{83.0} & \underline{79.8} & 34.4 & \underline{62.0} & \textbf{96.7} & 96.2 & 96.2 & 89.6 & \textbf{94.3} & 74.0 & 78.5
                \\[1pt]

            \midrule
            \multicolumn{3}{l|}{\textit{Audio LLMs}} &
                & & & & & & & &
                & &
                & & & &
                & &
                & &
                & 
                \\
            ~AF-Next & 
                0.6B & 7B &
                57.5 & 27.3 & 2.1 & 25.1 & 16.7 & 27.5 & \textbf{55.9} & 27.6 & 24.2 & 27.4 & 65.0 & 19.9 & 49.9 & 48.9 & 94.7 & 78.0 & 84.7 & 89.9 & 72.8 & \underline{80.0}
                \\
            ~Kimi-Audio &
                0.6B & 7B &
                88.5 & 35.0 & 7.4 & 25.2 & 38.2 & 21.2 & 35.3 & 25.3 & 37.7 & 33.6 & 39.4 & 20.4 & 46.2 & 49.9 & 94.1 & \underline{97.9} & 73.8 & 92.1 & 21.1 & 57.8
                \\
            ~Qwen3-Omni & 
                0.6B & 30B &
                95.8 & 41.5 & 12.9 & 35.1 & 33.0 & 28.8 & 25.8 & \underline{33.4} & 19.3 & 34.9 & 75.5 & 31.1 & \underline{59.9} & 84.0 & 96.7 & 97.5 & 83.4 & 91.8 & 30.1 & \textbf{89.1}
                \\
            ~Gemini 3.7 Flash & 
                -- & -- &
                89.2 & 44.5 & 36.4 & 42.5 & 44.9 & 29.2 & 25.4 & 27.1 & 47.0 & 59.7 & \textbf{85.9} & 34.7 & \textbf{63.1} & 82.8 & \underline{96.9} & \textbf{99.5} & 61.0 & 86.2 & 16.9 & 75.9
                \\
            \bottomrule
        \end{tabular}
    \end{threeparttable}
    \end{adjustbox}
    \caption{
        Full classification results.
        Values are task-level macro F1 scores on a 0 to 100 scale.
        Each row highlighted in \hld{blue}~(``+ SLS'') adapts the preceding pretrained backbone.
        \textbf{Bold} and \underline{underline} denote the highest and second/third best scores in each column, respectively.
    }
    \label{tab:full-classification}
\end{table*}

\subsection{Classification}
\label{sec:app-full-results-classification}

Table~\ref{tab:full-classification} reports full classification results, including speech, sound, and music domain tasks.
The results highlight task-level strengths across the four speech families.
Adapted \peav{}~B leads accent and reverberation classification, adapted \peav{}~S leads distance classification, and adapted \vclaps{} leads fluency classification.
All five SLS adaptations exceed the listed unadapted models and audio LLMs on backchannel detection.
Moreover, the SLS-adapted \vclaps{} exceeds VoiceCLAP~L on accent, pitch, rate, fluency, distance, and backchannels.
At the family level, Table~\ref{tab:main-results} shows that all five adaptations exceed CLSP and ParaSpeechCLAP in each of the four classification-family averages.
Complementary sound and music tasks retain distinct backbone strengths.
Adapted M2D-CLAP leads instrument classification, and adapted \peav{}~L leads vocal-event classification.
These results connect SLS's fine-grained supervision with useful discrimination beyond speech.

\begin{table*}[t]
    \centering
    \begin{adjustbox}{max width=\linewidth}
    \small
    \begin{threeparttable}
        \begin{tabular}{
            l
            @{}rr|
            rr|rr|
            rr|
            rr|
            rr
            }
            \toprule
            & 
            \multicolumn{2}{@{}c|}{\multirow{2}{*}{\shortstack[c]{~\\ Model \\ Parameters}}} &
            \multicolumn{4}{c|}{\ccc ParaSpeechCaps} &
            \multicolumn{2}{c|}{\ccc Coco-Nut} &
            \multicolumn{2}{c|}{\ccc AudioCaps} &
            \multicolumn{2}{c}{\ccc MusicCaps}
            \\
            & & &
            \multicolumn{2}{c|}{\ccc Caption} & 
            \multicolumn{2}{c|}{\ccc Audio} & 
            \multicolumn{2}{c|}{\ccc Caption} & 
            \multicolumn{2}{c|}{\ccc Caption} & 
            \multicolumn{2}{c}{\ccc Caption}
            \\

            Model & 
            {\small Audio} & 
            {\small Text} & 
            \ccc {\scriptsize PairAcc} & \ccc {\scriptsize StrictSep} &
            \ccc {\scriptsize PairAcc} & \ccc {\scriptsize StrictSep} &
            \ccc {\scriptsize PairAcc} & \ccc {\scriptsize StrictSep} &
            \ccc {\scriptsize PairAcc} & \ccc {\scriptsize StrictSep} &
            \ccc {\scriptsize PairAcc} & \ccc {\scriptsize StrictSep}
            \\
            \midrule
            \textit{Random Guess} & 
                -- & -- &
                50.0 & 0.4 & 50.0 & 0.4 & 50.0 & 0.4 & 50.0 & 0.4 & 50.0 & 0.4
                \\
            \midrule
            \multicolumn{3}{l|}{\textit{Audio-text Models}} &
                & & & & 
                & &
                & &
                &
                \\
            
            ~MS-CLAP\textsuperscript{23'} &
                0.03B & 0.1B &
                41.9 & 0.0 & 54.3 & 6.5 & 57.3 & 1.4 & 97.9 & 82.5 & 69.1 & 4.8
                \\
            ~LAION-CLAP &
                0.03B & 0.1B &
                47.6 & 0.5 & 51.9 & 2.2 & 59.6 & 2.6 & 97.6 & 78.5 & 56.3 & 2.2
                \\
            ~Human-CLAP & 
                0.03B & 0.1B &
                45.1 & 0.0 & 49.5 & 2.8 & 60.0 & 1.0 & 99.1 & 92.7 & 52.7 & 2.1
                \\
            ~MGA-CLAP &
                0.03B & 0.1B &
                57.6 & 0.6 & 49.4 & 4.1 & 64.3 & 3.6 & \textbf{99.9} & \underline{98.5} & 64.3 & 1.8
                \\
            ~GLAP &
                0.09B & 0.8B &
                71.3 & 2.0 & 53.1 & 1.9 & 59.8 & 1.4 & 99.5 & 95.0 & 67.0 & 4.4
                \\
            ~ParaCLAP &
                0.2B & 0.1B &
                40.2 & 0.0 & 47.5 & 3.5 & 53.0 & 0.7 & 48.4 & 2.1 & 53.8 & 1.6
                \\
            ~ParaSpeechCLAP & 
                0.3B & 0.3B &
                63.4 & 2.2 & \textbf{81.5} & 44.7 & 56.9 & 0.7 & 63.7 & 7.9 & 43.6 & 0.3
                \\
            ~CLSP &
                0.6B & 0.1B &
                64.7 & 1.0 & \textbf{81.5} & \underline{48.3} & 73.1 & 7.4 & 62.4 & 14.5 & 47.3 & 0.7
                \\
            ~VoiceCLAP L & 
                0.6B & 7B &
                70.4 & 4.1 & 65.0 & 13.1 & 76.8 & 11.9 & 99.6 & 95.9 & 52.0 & 2.5
                \\
            ~AuroLA 3B &
                0.6B & 3B &
                72.2 & 2.8 & 66.3 & 13.9 & 74.8 & 7.8 & \underline{99.8} & 97.4 & 73.9 & 10.3
                \\
            ~AuroLA 7B & 
                0.6B & 7B &
                69.1 & 2.7 & 67.7 & 13.7 & 75.6 & 10.2 & 99.7 & 96.9 & 73.6 & 10.9
                \\
            ~OEA Nemotron-3B &
                0.6B & 3B &
                66.7 & 3.0 & 56.6 & 6.0 & 69.4 & 5.2 & 99.6 & 97.2 & 54.8 & 2.0
                \\
            ~OEA Qwen-3B &
                0.6B & 3B &
                64.8 & 0.7 & 56.6 & 4.1 & 70.6 & 6.7 & 99.7 & 97.2 & 51.9 & 1.9
                \\
            ~OEA Qwen-7B &
                0.6B & 7B &
                66.4 & 2.1 & 57.1 & 3.7 & 71.1 & 7.6 & 99.7 & 96.8 & 52.8 & 1.5
                \\
            ~LCO 3B &
                0.6B & 3B &
                54.5 & 0.7 & 55.9 & 2.4 & 67.2 & 7.6 & 99.7 & 96.6 & 62.5 & 6.0
                \\
            ~LCO 7B &
                0.6B & 7B &
                59.7 & 1.4 & 56.0 & 1.4 & 67.9 & 5.4 & \underline{99.8} & \underline{97.9} & 59.1 & 5.3
                \\
            
            ~\vclaps & 
                0.09B & 0.02B &
                70.8 & 3.2 & 60.1 & 8.4 & 57.4 & 2.6 & 69.5 & 11.5 & 40.5 & 1.0
                \\[-1pt]
            \rowcolor{TableCellColor4!20}
            ~~+ \textbf{SLS} & 
                0.09B & 0.02B &
                96.8 & 71.4 & 79.4 & 37.5 & 71.3 & 13.3 & 90.0 & 46.3 & 94.7 & 46.9
                \\[1pt]

            ~M2D-CLAP\textsuperscript{25'} & 
                0.09B & 0.1B &
                56.4 & 0.2 & 55.8 & 5.2 & 62.1 & 2.6 & \textbf{99.9} & 97.8 & 60.9 & 3.7
                \\[-1pt]
            \rowcolor{TableCellColor4!20}
            ~~+ \textbf{SLS} &
                0.09B & 0.1B &
                96.5 & 70.1 & 80.5 & 43.7 & 78.3 & 18.3 & 96.3 & 71.7 & 97.5 & \underline{70.3}
                \\[1pt]
            
            ~\peav{}~S & 
                0.09B & 0.3B &
                65.1 & 1.9 & 64.8 & 11.2 & 71.2 & 7.6 & 99.8 & 96.4 & 59.7 & 3.2
                \\[-1pt]
            \rowcolor{TableCellColor4!20}
            ~~+ \textbf{SLS} &
                0.09B & 0.3B &
                \underline{97.3} & \underline{72.3} & \textbf{81.5} & \underline{46.8} & 75.9 & 13.8 & 99.7 & 96.5 & 97.3 & 69.9
                \\[1pt]
                
            ~\peav{}~B & 
                0.2B & 0.3B &
                67.0 & 2.1 & 62.0 & 9.4 & 75.2 & 6.6 & 99.7 & 95.5 & 60.2 & 3.1
                \\[-1pt]
            \rowcolor{TableCellColor4!20}
            ~~+ \textbf{SLS} &
                0.2B & 0.3B &
                \underline{97.3} & \underline{72.8} & 79.1 & 46.1 & 75.2 & 11.9 & 99.6 & 95.8 & \underline{97.6} & \underline{72.5}
                \\[1pt]
                
            ~\peav{}~L & 
                1.1B & 0.3B &
                61.5 & 1.1 & 65.2 & 10.0 & 68.8 & 6.6 & 99.6 & 94.9 & 57.8 & 2.3
                \\[-1pt]
            \rowcolor{TableCellColor4!20}
            ~~+ \textbf{SLS} &
                1.1B & 0.3B &
                \underline{97.7} & \underline{76.6} & 77.7 & 44.9 & 69.8 & 10.9 & 99.1 & 90.9 & \underline{97.8} & \underline{73.9}
                \\[1pt]
            
            \midrule
            \multicolumn{3}{l|}{\textit{Audio LLMs}} &
                & & & & 
                & &
                & &
                &
                \\
            ~AF-Next & 
                0.6B & 7B &
                69.5 & 6.7 & 52.4 & 0.5 & 78.8 & 19.9 & 95.1 & 70.2 & 77.4 & 18.0
                \\
            ~Kimi-Audio &
                0.6B & 7B &
                79.6 & 16.5 & 60.3 & 4.4 & \underline{85.6} & \underline{31.1} & 94.8 & 67.5 & 82.9 & 23.0
                \\
            ~Qwen3-Omni & 
                0.6B & 30B &
                85.1 & 27.5 & 61.7 & 7.0 & \underline{93.7} & \underline{61.9} & 97.9 & 88.6 & 90.2 & 44.0
                \\
            ~Gemini 3.7 Flash & 
                -- & -- &
                \textbf{99.8} & \textbf{98.6} & 77.9 & \textbf{57.5} & \textbf{99.8} & \textbf{96.9} & 99.7 & \textbf{99.2} & \textbf{99.9} & \textbf{99.3}
                \\
            \bottomrule
        \end{tabular}
    \end{threeparttable}
    \end{adjustbox}
    \caption{
        Full ranking results.
        Caption ranking ranks captions for a recording, and audio ranking ranks recordings for a caption.
        Each row highlighted in \hld{blue}~(``+ SLS'') adapts the preceding pretrained backbone.
        \textbf{Bold} and \underline{underline} denote the highest and second/third best scores in each column, respectively.
    }
    \label{tab:full-ranking}
\end{table*}

\subsection{Ranking}
\label{sec:app-full-results-ranking}

Table~\ref{tab:full-ranking} reports ten-candidate ranking with five positive candidates and five negatives, using PairAcc and strict separation~(StrictSep).
StrictSep is the proportion of queries for which every positive candidate outranks every negative candidate.
The per-query indicator is
\begin{equation}
    \begin{split}
        \text{StrictSep}(\vq) & = 
        \mathbbm{1} \biggl[ 
            \underset{\vp \in \mathcal{P}(\vq)}{\min} \mathrm{sim}(\vq, \vp) \\
        &\qquad >
            \underset{\vn \in \mathcal{N}(\vq)}{\max} \mathrm{sim}(\vq, \vn)
        \biggr].
    \end{split}
    \label{eq:strict-separation}
\end{equation}
A tie between accurate and inaccurate candidates fails StrictSep.
PairAcc measures individual pair orders, while StrictSep measures complete candidate-set separation, making the metrics complementary even at high pairwise accuracy.

As shown in Table~\ref{tab:full-ranking}, all five SLS models exceed the unadapted audio-text models, AF-Next, and Qwen3-Omni on ParaSpeechCaps caption ranking in both metrics.
Adapted \peav{}~L is the strongest caption ranker, while adapted \peav{}~S has the highest audio ranking PairAcc among SLS variants.
For audio ranking, adapted \peav{}~S ties CLSP and ParaSpeechCLAP at the displayed PairAcc precision.
The consistent caption-ranking gains show that SLS improves the separation of accurate descriptions from targeted contradictions.

Coco-Nut evaluates Japanese recordings with English consensus captions derived from Japanese listener descriptions, outside the English training setting.
All five SLS models improve StrictSep over the corresponding pretrained backbones, and adapted M2D-CLAP has the highest PairAcc among audio-text models.
Furthermore, all five SLS adaptations lead the unadapted audio-text models on MusicCaps ranking in both metrics.
AudioCaps is relatively easy for many models, consistent with AudioCaps' short, event-focused descriptions and direct contrasts.

\paragraph{Caption generator.}
Gemini models generate both the training captions and the ranking candidates~(Appendix~\ref{sec:app-eval-ranking-tasks}).
To examine this shared source, we regenerate the ten-candidate ParaSpeechCaps caption-ranking candidates with GPT-6 Luna using the same template, averaging each adapted model over seeds 0, 1, and 2.
SLS caption PairAcc decreases by less than two points relative to the original candidates, reaching 95.5\%, 94.9\%, and 95.9\% for VoiceCLAP~S, M2D-CLAP, and \peav{}~S, while the pretrained models stay between 57.0\% and 66.2\%.
With the regenerated candidates, SLS has higher StrictSep than structured-caption SigLIP for VoiceCLAP~S and M2D-CLAP, and the two tie for \peav{}~S at the displayed precision.
This check is descriptive because the candidate content changes along with the generator.
As a result, the check cannot rule out textual cues, and the tests in Appendix~\ref{sec:app-full-results-random} do not apply to it.

\subsection{Ranking Ground Truth Against Negatives}
\label{sec:app-full-results-negative-ranking}

\begin{table*}[t]
    \centering
    \begin{adjustbox}{max width=\linewidth}
    \small
    \begin{threeparttable}
        \setlength{\tabcolsep}{3pt}
        \begin{tabular}{
            l
            @{}rr|
            rr|rr|
            rr|
            rr|
            rr
            }
            \toprule
            & 
            \multicolumn{2}{@{}c|}{\multirow{2}{*}{\shortstack[c]{~\\ Model \\ Parameters}}} &
            \multicolumn{4}{c|}{\ccf ParaSpeechCaps} &
            \multicolumn{2}{c|}{\ccf Coco-Nut} &
            \multicolumn{2}{c|}{\ccf AudioCaps} &
            \multicolumn{2}{c}{\ccf MusicCaps}
            \\
            & & &
            \multicolumn{2}{c|}{\ccf Caption} & 
            \multicolumn{2}{c|}{\ccf Audio} & 
            \multicolumn{2}{c|}{\ccf Caption} & 
            \multicolumn{2}{c|}{\ccf Caption} & 
            \multicolumn{2}{c}{\ccf Caption}
            \\

            Model & 
            {\small Audio} & 
            {\small Text} & 
            \ccf {\scriptsize \shortstack{Mean \\ Rank $\downarrow$}} & \ccf {\scriptsize \shortstack{Acc@1 $\uparrow$}} &
            \ccf {\scriptsize \shortstack{Mean \\ Rank $\downarrow$}} & \ccf {\scriptsize \shortstack{Acc@1 $\uparrow$}} &
            \ccf {\scriptsize \shortstack{Mean \\ Rank $\downarrow$}} & \ccf {\scriptsize \shortstack{Acc@1 $\uparrow$}} &
            \ccf {\scriptsize \shortstack{Mean \\ Rank $\downarrow$}} & \ccf {\scriptsize \shortstack{Acc@1 $\uparrow$}} &
            \ccf {\scriptsize \shortstack{Mean \\ Rank $\downarrow$}} & \ccf {\scriptsize \shortstack{Acc@1 $\uparrow$}}
            \\
            \midrule
            \textit{Random Guess} & 
                -- & -- &
                3.50 & 16.7 & 3.50 & 16.7 & 3.50 & 16.7 & 3.50 & 16.7 & 3.50 & 16.7
                \\
            \midrule
            \multicolumn{3}{l|}{\textit{Audio-text Models}} &
                & & & & 
                & &
                & &
                &
                \\
            
            ~MS-CLAP\textsuperscript{23'} &
                0.03B & 0.1B &
                3.05 & 6.7 & 3.29 & 24.6 & 2.96 & 21.6 & 1.31 & 84.1 & 2.33 & 25.2
                \\
            ~LAION-CLAP &
                0.03B & 0.1B &
                3.03 & 6.6 & 3.39 & 21.5 & 2.97 & 23.4 & 1.33 & 82.7 & 2.67 & 19.3
                \\
            ~Human-CLAP & 
                0.03B & 0.1B &
                3.14 & 6.5 & 3.57 & 18.1 & 2.82 & 19.0 & 1.06 & 96.2 & 2.63 & 18.7
                \\
            ~MGA-CLAP &
                0.03B & 0.1B &
                2.83 & 5.6 & 3.53 & 17.9 & 2.70 & 23.9 & \textbf{1.01} & \underline{99.5} & 2.54 & 11.2
                \\
            ~GLAP &
                0.09B & 0.8B &
                3.15 & 6.2 & 3.30 & 24.8 & 3.54 & 12.1 & 1.05 & 96.5 & 2.35 & 26.0
                \\
            ~ParaCLAP &
                0.2B & 0.1B &
                3.35 & 4.4 & 3.62 & 19.4 & 3.10 & 20.8 & 3.39 & 19.1 & 3.42 & 9.7
                \\
            ~ParaSpeechCLAP & 
                0.3B & 0.3B &
                1.85 & 42.1 & \textbf{1.90} & \underline{67.9} & 3.07 & 13.3 & 3.04 & 25.6 & 3.32 & 7.6
                \\
            ~CLSP &
                0.6B & 0.1B &
                2.06 & 36.3 & \underline{1.92} & \underline{67.3} & 2.39 & 32.0 & 2.88 & 31.4 & 3.00 & 12.9
                \\
            ~VoiceCLAP L & 
                0.6B & 7B &
                2.42 & 16.1 & 2.80 & 36.9 & 2.09 & 41.7 & 1.04 & 97.9 & 2.32 & 26.2
                \\
            ~AuroLA 3B &
                0.6B & 3B &
                2.50 & 13.2 & 2.69 & 36.1 & 2.63 & 23.5 & \textbf{1.01} & 99.3 & 2.12 & 31.7
                \\
            ~AuroLA 7B & 
                0.6B & 7B &
                2.53 & 13.3 & 2.55 & 40.1 & 2.39 & 30.1 & \textbf{1.01} & 99.2 & 2.04 & 35.1
                \\
            ~OEA Nemotron-3B &
                0.6B & 3B &
                2.41 & 26.2 & 3.13 & 26.6 & 2.48 & 28.2 & 1.02 & 98.9 & 2.58 & 19.7
                \\
            ~OEA Qwen-3B &
                0.6B & 3B &
                2.58 & 12.9 & 3.18 & 23.2 & 2.36 & 30.6 & 1.02 & 98.7 & 2.61 & 20.3
                \\
            ~OEA Qwen-7B &
                0.6B & 7B &
                2.52 & 14.1 & 3.14 & 25.3 & 2.43 & 23.4 & 1.02 & 98.7 & 2.51 & 22.6
                \\
            ~LCO 3B &
                0.6B & 3B &
                3.08 & 6.7 & 3.25 & 20.5 & 2.48 & 30.1 & 1.03 & 97.8 & 2.20 & 30.3
                \\
            ~LCO 7B &
                0.6B & 7B &
                2.98 & 7.1 & 3.18 & 21.9 & 2.51 & 27.2 & 1.02 & 98.7 & 2.17 & 32.9
                \\
            
            ~\vclaps & 
                0.09B & 0.02B &
                2.84 & 10.2 & 2.98 & 29.5 & 2.81 & 29.1 & 2.96 & 29.9 & 3.22 & 10.8
                \\[-1pt]
            \rowcolor{TableCellColor4!20}
            ~~+ \textbf{SLS} & 
                0.09B & 0.02B &
                1.33 & 73.1 & 1.97 & 62.9 & 2.75 & 26.6 & 1.10 & 92.8 & 1.80 & 48.4
                \\[1pt]

            ~M2D-CLAP\textsuperscript{25'} & 
                0.09B & 0.1B &
                3.38 & 2.9 & 3.27 & 21.2 & 2.81 & 21.5 & \textbf{1.01} & \underline{99.6} & 2.38 & 24.4
                \\[-1pt]
            \rowcolor{TableCellColor4!20}
            ~~+ \textbf{SLS} &
                0.09B & 0.1B &
                1.34 & 71.8 & 1.98 & 62.1 & 2.36 & 31.5 & \textbf{1.01} & \underline{99.5} & 1.35 & 71.1
                \\[1pt]
            
            ~\peav{}~S & 
                0.09B & 0.3B &
                2.80 & 14.5 & 2.75 & 34.7 & 2.38 & 29.4 & 1.02 & 98.2 & 2.22 & 30.8
                \\[-1pt]
            \rowcolor{TableCellColor4!20}
            ~~+ \textbf{SLS} &
                0.09B & 0.3B &
                1.31 & 73.7 & \textbf{1.90} & 64.1 & 2.53 & 27.2 & \textbf{1.01} & \underline{99.5} & 1.33 & 73.4
                \\[1pt]
                
            ~\peav{}~B & 
                0.2B & 0.3B &
                2.88 & 11.6 & 2.88 & 32.3 & 2.18 & 36.2 & 1.02 & 98.4 & 2.21 & 29.9
                \\[-1pt]
            \rowcolor{TableCellColor4!20}
            ~~+ \textbf{SLS} &
                0.2B & 0.3B &
                \underline{1.30} & 73.1 & 2.02 & 63.0 & 2.50 & 31.8 & \textbf{1.01} & 99.3 & \underline{1.31} & 75.4
                \\[1pt]
                
            ~\peav{}~L & 
                1.1B & 0.3B &
                2.82 & 12.2 & 2.72 & 36.6 & 2.47 & 28.2 & 1.02 & 98.2 & 2.21 & 31.1
                \\[-1pt]
            \rowcolor{TableCellColor4!20}
            ~~+ \textbf{SLS} &
                1.1B & 0.3B &
                \underline{1.26} & \underline{77.2} & 2.05 & 61.9 & 2.74 & 25.8 & \textbf{1.01} & \underline{99.5} & \underline{1.29} & \underline{76.8}
                \\[1pt]
            
            \midrule
            \multicolumn{3}{l|}{\textit{Audio LLMs}} &
                & & & & 
                & &
                & &
                &
                \\
            ~AF-Next & 
                0.6B & 7B &
                1.87 & 50.4 & 3.29 & 20.2 & \underline{1.50} & \underline{70.8} & 1.39 & 88.8 & 1.84 & 53.3
                \\
            ~Kimi-Audio &
                0.6B & 7B &
                1.70 & 57.0 & 3.00 & 32.7 & 1.51 & 67.3 & 1.26 & 86.5 & 1.79 & 56.5
                \\
            ~Qwen3-Omni & 
                0.6B & 30B &
                1.55 & \underline{77.3} & 2.86 & 38.5 & \underline{1.13} & \underline{92.7} & 1.17 & 95.9 & 1.38 & \underline{82.4}
                \\
            ~Gemini 3.7 Flash & 
                -- & -- &
                \textbf{1.01} & \textbf{99.5} & 2.06 & \textbf{68.1} & \textbf{1.00} & \textbf{99.7} & \textbf{1.01} & \textbf{99.8} & \textbf{1.00} & \textbf{99.9}
                \\
            \bottomrule
        \end{tabular}
    \end{threeparttable}
    \end{adjustbox}
    \caption{
        Ground-truth ranking after removing four accurate candidates from each existing ten-candidate ranking.
        Caption ranking ranks the original caption against five inaccurate captions for a query recording.
        Audio ranking ranks the recording originally paired with the query caption against five recordings with contrasting speaking-style tags.
        Each row highlighted in \hld{blue}~(``+ SLS'') adapts the preceding pretrained backbone.
        \textbf{Bold} and \underline{underline} denote the highest and second/third best scores in each column, respectively.
    }
    \label{tab:full-negative-ranking}
\end{table*}

\begin{table*}[t]
    \centering
    \begin{adjustbox}{max width=\linewidth}
    \small
    \begin{threeparttable}
        \setlength{\tabcolsep}{2pt}
        \begin{tabular}{
            l
            @{}rr|
            rrr|
            rrr|
            rrr|
            rrr
            }
            \toprule
            & 
            \multicolumn{2}{@{}c|}{\shortstack{~\\ Model \\ Parameters}} &
            \multicolumn{3}{c|}{\cce \shortstack{Speaking Rate}} &
            \multicolumn{3}{c|}{\cce Emotion} &
            \multicolumn{3}{c|}{\cce \shortstack{Vocal Delivery}} &
            \multicolumn{3}{c}{\cce \shortstack{~\\ Animated vs. \\ Calm/Sleepy}}
            \\
            Model & 
            {\small Audio} & 
            {\small Text} & 
            \cce {\scriptsize $A \rightarrow T$} &
            \cce {\scriptsize$T \rightarrow A$} &
            \cce {\scriptsize$A \leftrightarrow T$} &
            \cce {\scriptsize $A \rightarrow T$} &
            \cce {\scriptsize$T \rightarrow A$} &
            \cce {\scriptsize$A \leftrightarrow T$} &
            \cce {\scriptsize $A \rightarrow T$} &
            \cce {\scriptsize$T \rightarrow A$} &
            \cce {\scriptsize$A \leftrightarrow T$} &
            \cce {\scriptsize $A \rightarrow T$} &
            \cce {\scriptsize$T \rightarrow A$} &
            \cce {\scriptsize$A \leftrightarrow T$}
            \\
            \midrule
            \textit{Random Guess} & 
                -- & -- &
                25.0 & 25.0 & 16.7 & 25.0 & 25.0 & 16.7 & 25.0 & 25.0 & 16.7 & 25.0 & 25.0 & 16.7
                \\
            \midrule
            \multicolumn{3}{l|}{\textit{Audio-text Models}} &
                & & & & 
                & &
                & &
                &
                \\
            
            ~MS-CLAP\textsuperscript{23'} &
                0.03B & 0.1B &
                2.8 & 8.5 & 0.9 & 36.2 & 53.2 & 29.8 & \textbf{100.0} & \textbf{100.0} & \textbf{100.0} & 79.6 & 73.5 & 65.3
                \\
            ~LAION-CLAP &
                0.03B & 0.1B &
                30.2 & 20.8 & 9.4 & 8.5 & 29.8 & 6.4 & 84.5 & 94.8 & 81.0 & 69.4 & 40.8 & 30.6
                \\
            ~Human-CLAP & 
                0.03B & 0.1B &
                26.4 & 18.9 & 10.4 & 23.4 & 21.3 & 8.5 & 62.1 & 91.4 & 53.4 & 75.5 & 59.2 & 51.0
                \\
            ~MGA-CLAP &
                0.03B & 0.1B &
                34.9 & 18.9 & 9.4 & 6.4 & 40.4 & 4.3 & 75.9 & \textbf{100.0} & 75.9 & 34.7 & 55.1 & 24.5
                \\
            ~GLAP &
                0.09B & 0.8B &
                27.4 & 6.6 & 5.7 & 21.3 & 17.0 & 8.5 & 74.1 & 20.7 & 19.0 & 14.3 & 24.5 & 6.1
                \\
            ~ParaCLAP &
                0.2B & 0.1B &
                11.3 & 3.8 & 0.9 & 57.4 & 59.6 & 48.9 & 20.7 & 12.1 & 6.9 & 28.6 & 65.3 & 24.5
                \\
            ~ParaSpeechCLAP & 
                0.3B & 0.3B &
                \textbf{93.4} & \underline{90.6} & \textbf{84.9} & \underline{85.1} & \underline{89.4} & \textbf{85.1} & 98.3 & 94.8 & 94.8 & \textbf{95.9} & 95.9 & \textbf{93.9}
                \\
            ~CLSP &
                0.6B & 0.1B &
                \underline{86.8} & 89.6 & \underline{80.2} & \textbf{87.2} & \textbf{97.9} & \textbf{85.1} & 98.3 & 98.3 & 96.6 & \textbf{95.9} & \underline{98.0} & \textbf{93.9}
                \\
            ~VoiceCLAP L & 
                0.6B & 7B &
                33.0 & 54.7 & 29.2 & 63.8 & 83.0 & 57.4 & 98.3 & \textbf{100.0} & 98.3 & 85.7 & 93.9 & 81.6
                \\
            ~AuroLA 3B &
                0.6B & 3B &
                40.6 & 34.0 & 23.6 & 74.5 & 76.6 & 63.8 & 98.3 & 98.3 & 98.3 & 81.6 & 65.3 & 57.1
                \\
            ~AuroLA 7B & 
                0.6B & 7B &
                41.5 & 42.5 & 27.4 & 76.6 & 83.0 & 70.2 & \textbf{100.0} & \textbf{100.0} & \textbf{100.0} & 85.7 & 79.6 & 69.4
                \\
            ~OEA Nemotron-3B &
                0.6B & 3B &
                22.6 & 26.4 & 16.0 & 48.9 & 61.7 & 29.8 & 98.3 & \textbf{100.0} & 98.3 & 28.6 & 24.5 & 12.2
                \\
            ~OEA Qwen-3B &
                0.6B & 3B &
                11.3 & 18.9 & 2.8 & 57.4 & 72.3 & 46.8 & 98.3 & \textbf{100.0} & 98.3 & 79.6 & 26.5 & 18.4
                \\
            ~OEA Qwen-7B &
                0.6B & 7B &
                21.7 & 17.9 & 6.6 & 51.1 & 78.7 & 42.6 & 98.3 & \textbf{100.0} & 98.3 & 91.8 & 65.3 & 61.2
                \\
            ~LCO 3B &
                0.6B & 3B &
                29.2 & 11.3 & 6.6 & 59.6 & 46.8 & 44.7 & 70.7 & 67.2 & 58.6 & 32.7 & 26.5 & 14.3
                \\
            ~LCO 7B &
                0.6B & 7B &
                26.4 & 15.1 & 10.4 & 61.7 & 51.1 & 44.7 & 79.3 & 67.2 & 58.6 & 32.7 & 20.4 & 12.2
                \\
            
            ~\vclaps & 
                0.09B & 0.02B &
                28.3 & 67.9 & 27.4 & 46.8 & 40.4 & 29.8 & 79.3 & 84.5 & 70.7 & 59.2 & 71.4 & 55.1
                \\[-1pt]
            \rowcolor{TableCellColor4!20}
            ~~+ \textbf{SLS} & 
                0.09B & 0.02B &
                70.8 & 85.8 & 69.8 & 80.9 & \underline{89.4} & 78.7 & \textbf{100.0} & \textbf{100.0} & \textbf{100.0} & \underline{93.9} & \textbf{100.0} & \textbf{93.9}
                \\[1pt]

            ~M2D-CLAP\textsuperscript{25'} & 
                0.09B & 0.1B &
                3.8 & 31.1 & 2.8 & 14.9 & 25.5 & 4.3 & \textbf{100.0} & 93.1 & 93.1 & 51.0 & 44.9 & 22.4
                \\[-1pt]
            \rowcolor{TableCellColor4!20}
            ~~+ \textbf{SLS} &
                0.09B & 0.1B &
                76.4 & \underline{90.6} & 74.5 & 76.6 & 83.0 & 72.3 & 98.3 & 98.3 & 98.3 & 73.5 & \underline{98.0} & 73.5
                \\[1pt]
            
            ~\peav{}~S & 
                0.09B & 0.3B &
                72.6 & 85.8 & 67.9 & 48.9 & 48.9 & 34.0 & 98.3 & 96.6 & 96.6 & 44.9 & 65.3 & 34.7
                \\[-1pt]
            \rowcolor{TableCellColor4!20}
            ~~+ \textbf{SLS} &
                0.09B & 0.3B &
                76.4 & 85.8 & 73.6 & 83.0 & \underline{89.4} & 78.7 & \textbf{100.0} & \textbf{100.0} & \textbf{100.0} & 75.5 & \underline{98.0} & 75.5
                \\[1pt]
                
            ~\peav{}~B & 
                0.2B & 0.3B &
                68.9 & 82.1 & 64.2 & 59.6 & 61.7 & 48.9 & \textbf{100.0} & 98.3 & 98.3 & 65.3 & 63.3 & 51.0
                \\[-1pt]
            \rowcolor{TableCellColor4!20}
            ~~+ \textbf{SLS} &
                0.2B & 0.3B &
                \underline{78.3} & 87.7 & 75.5 & 80.9 & 87.2 & 78.7 & \textbf{100.0} & \textbf{100.0} & \textbf{100.0} & 91.8 & \underline{98.0} & 89.8
                \\[1pt]
                
            ~\peav{}~L & 
                1.1B & 0.3B &
                40.6 & 82.1 & 37.7 & 66.0 & 61.7 & 55.3 & \textbf{100.0} & \textbf{100.0} & \textbf{100.0} & 83.7 & 61.2 & 53.1
                \\[-1pt]
            \rowcolor{TableCellColor4!20}
            ~~+ \textbf{SLS} &
                1.1B & 0.3B &
                77.4 & \textbf{94.3} & \underline{76.4} & \underline{85.1} & \underline{93.6} & \textbf{85.1} & \textbf{100.0} & \textbf{100.0} & \textbf{100.0} & 73.5 & \underline{98.0} & 73.5
                \\[1pt]
            
            \bottomrule
        \end{tabular}
    \end{threeparttable}
    \end{adjustbox}
    \caption{
        Speaking-style contrast accuracy on manually reviewed same-speaker pairs from ParaSpeechCaps.
        Each sample contains two recordings and their two matched captions.
        $A\rightarrow T$ requires both recordings to prefer their matched captions, and $T\rightarrow A$ requires both captions to prefer their matched recordings.
        $A\leftrightarrow T$ requires both conditions.
        Each row highlighted in \hld{blue}~(``+ SLS'') adapts the preceding pretrained backbone.
        \textbf{Bold} and \underline{underline} denote the highest and second/third best scores in each column, respectively.
    }
    \label{tab:full-contrast}
\end{table*}

\begin{table*}[t]
    \centering
    \begin{adjustbox}{max width=\linewidth}
    \small
    \begin{threeparttable}
        \setlength{\tabcolsep}{3pt}
        \begin{tabular}{
            l
            rr>{\columncolor{TableCellColor1!40}}r
            rrrr>{\columncolor{TableCellColor2!60}}r
            rr>{\columncolor{TableCellColor3!40}}r
            }
            \toprule
            & 
            \multicolumn{3}{c}{\cca \shortstack[c]{~\\ Retrieval \\ (Recall@5)}} & 
            \multicolumn{5}{c}{\ccb \shortstack[c]{Classification \\ (Macro F1)}} & 
            \multicolumn{3}{c}{\ccc \shortstack[c]{Ranking \\[-2pt] (PairAcc)}} 
            \\
            Model & 
            \cca \rotatehead{\small Audio$\rightarrow$Text} & 
            \cca \rotatehead{\small Text$\rightarrow$Audio} & 
            \cca \rotatehead{\small Average} & 
            \ccb \rotatehead{\small \shortstack[l]{Speaking\\[-1pt] Style}} & 
            \ccb \rotatehead{\small \shortstack[l]{Recording \\[-1pt] Conditions}} & 
            \ccb \rotatehead{\small Conversation} & 
            \ccb \rotatehead{\small Content} & 
            \ccb \rotatehead{\small Average} & 
            \ccc \rotatehead{\small Caption} & 
            \ccc \rotatehead{\small Audio} & 
            \ccc \rotatehead{\small Average}
            \\
            \midrule
            
            ~~\vclaps & 
                6.4 & 4.9 & 5.7 & 
                35.8 & 20.8 & 34.7 & 3.4 & 23.7 & 
                70.8 & 60.1 & 65.5
                \\[-1pt]
            ~~~~+ \textbf{SLS} (seed = 0) & 
                55.5 & 58.4 & 57.0 & 
                49.6 & 64.3 & 56.2 & 79.2 & 62.3 & 
                96.8 & 79.4 & 88.1
                \\[-1pt]
            ~~~~+ \textbf{SLS} (seed = 1) & 
                54.5 & 57.6 & 56.1 & 
                48.3 & 60.7 & 58.6 & 80.5 & 62.0 & 
                96.7 & 79.5 & 88.1
                \\[-1pt]
            ~~~~+ \textbf{SLS} (seed = 2) & 
                53.5 & 57.3 & 55.4 & 
                48.6 & 64.1 & 57.6 & 80.7 & 62.7 & 
                96.9 & 79.0 & 88.0
                \\[-1pt]
            ~~~~+ \textbf{SLS} (average) & 
                54.5\cimargin{1.0} & 57.8\cimargin{0.6} & 56.2\cimargin{0.8} &
                48.8\cimargin{0.7} & 63.0\cimargin{2.0} & 57.5\cimargin{1.2} & 80.1\cimargin{0.8} & 62.3\cimargin{0.4} &
                96.8\cimargin{0.1} & 79.3\cimargin{0.3} & 88.1\cimargin{0.1}
                \\
            \midrule

            ~~M2D-CLAP\textsuperscript{25'} & 
                3.6 & 3.3 & 3.5 & 
                33.1 & 45.9 & 35.4 & 3.1 & 29.4 & 
                56.4 & 55.8 & 56.1
                \\[-1pt]
            ~~~~+ \textbf{SLS} (seed = 0) &
                61.3 & 62.9 & 62.1 & 
                45.2 & 67.4 & 61.3 & 86.3 & 65.0 & 
                96.5 & 80.5 & 88.5
                \\[-1pt]
            ~~~~+ \textbf{SLS} (seed = 1) &
                58.2 & 60.9 & 59.6 & 
                45.3 & 64.0 & 60.5 & 86.2 & 64.0 & 
                96.7 & 79.2 & 88.0
                \\[-1pt]
            ~~~~+ \textbf{SLS} (seed = 2) &
                62.2 & 60.9 & 61.6 & 
                46.5 & 60.4 & 63.5 & 87.1 & 64.4 & 
                96.4 & 79.6 & 88.0
                \\[-1pt]
            ~~~~+ \textbf{SLS} (average) &
                60.6\cimargin{2.1} & 61.6\cimargin{1.2} & 61.1\cimargin{1.3} &
                45.7\cimargin{0.7} & 63.9\cimargin{3.5} & 61.8\cimargin{1.6} & 86.5\cimargin{0.5} & 64.5\cimargin{0.5} &
                96.5\cimargin{0.2} & 79.8\cimargin{0.7} & 88.2\cimargin{0.3}
                \\
            \midrule
            
            ~~\peav{}~S & 
                15.5 & 16.0 & 15.8 & 
                46.8 & 51.5 & 44.5 & 46.5 & 47.3 & 
                65.1 & 64.8 & 65.0
                \\[-1pt]
            ~~~~+ \textbf{SLS} (seed = 0) &
                73.6 & 74.0 & 73.8 & 
                52.7 & 86.2 & 65.1 & 91.9 & 74.0 & 
                97.3 & 81.5 & 89.4
                \\[-1pt]
            ~~~~+ \textbf{SLS} (seed = 1) &
                71.8 & 74.2 & 73.0 & 
                54.1 & 81.0 & 65.4 & 92.1 & 73.1 & 
                97.4 & 81.6 & 89.5
                \\[-1pt]
            ~~~~+ \textbf{SLS} (seed = 2) &
                72.0 & 73.3 & 72.7 & 
                52.7 & 84.1 & 64.8 & 91.5 & 73.2 & 
                97.3 & 82.0 & 89.7
                \\[-1pt]
            ~~~~+ \textbf{SLS} (average) &
                72.5\cimargin{1.0} & 73.8\cimargin{0.5} & 73.2\cimargin{0.6} &
                53.2\cimargin{0.8} & 83.8\cimargin{2.6} & 65.1\cimargin{0.3} & 91.8\cimargin{0.3} & 73.4\cimargin{0.5} &
                97.3\cimargin{0.1} & 81.7\cimargin{0.3} & 89.5\cimargin{0.2}
                \\
            \bottomrule
        \end{tabular}
    \end{threeparttable}
    \end{adjustbox}
    \caption{
        SLS performance across fine-tuning seeds 0, 1, and 2.
        Average rows report the mean $\pm$ sample standard deviation across the three seeds.
        Retrieval and ranking averages summarize the two ParaSpeechCaps directions, and the classification average gives equal weight to the four speech families.
        Retrieval, classification, and ranking use Recall@5, macro F1, and PairAcc, respectively.
        Other experiments use seed 0 unless stated otherwise.
    }
    \label{tab:random-seed}
\end{table*}

\paragraph{Protocol.}
We test whether a model ranks the original caption or the paired recording above five negatives.
For audio-to-text ranking, we compare each query recording with the original caption and five inaccurate captions.
For text-to-audio ranking, we compare each query caption with its original paired recording and five recordings with contrasting speaking-style tags, selected as described in Appendix~\ref{sec:app-eval-ranking-tasks}.
We remove the other four accurate candidates from each existing ranking before calculating the metrics.
Audio-LLM results reuse the existing ten-candidate responses, keeping the order of the six remaining candidates in each ranked list.

\paragraph{Metrics.}
Let $\vq$ be a query recording or caption, $g(\vq)$ its original paired caption or recording, and $\mathcal{N}(\vq)$ the set of five negatives.
When the model assigns similarity scores to the candidates, the ground-truth rank is
\begin{equation}
    \begin{split}
        & r(\vq) \\
        &\quad = 
        1 \\
        &\qquad + \sum_{\vn \in \mathcal{N}(\vq)}
        \biggl(
        \mathbbm{1} \left[ \mathrm{sim}( \vq, \vn) > \mathrm{sim}( \vq, g(\vq)) \right] \\
        &\qquad\qquad +\frac{1}{2} \mathbbm{1} \left[ \mathrm{sim}( \vq, \vn) = \mathrm{sim}( \vq, g(\vq)) \right]
        \biggr).
    \end{split}
\end{equation}
Candidates with equal scores receive the average of their occupied positions, so two candidates tied for first each receive rank 1.5.
When a model returns a ranked list, $r(\vq)$ is the position of the original caption or paired recording among the six candidates.
Mean Rank averages $r(\vq)$ across the queries included in the evaluation, giving each query equal weight, and ranges from 1~(best) to 6~(worst).
Top-1 accuracy~(Acc@1) is the percentage of those queries for which the ground truth ranks above all five negatives.
Ties for first place count as incorrect.
Uniform random ordering has an expected Mean Rank of 3.5 and Acc@1 of 16.7\%.
Mean Rank measures average position, while Acc@1 counts how often the original caption or paired recording is the only first-place candidate.

\paragraph{Results.}
As shown in Table~\ref{tab:full-negative-ranking}, all five SLS-adapted models lower Mean Rank and increase Acc@1 in both ParaSpeechCaps directions relative to the pretrained models.
These gains show that SLS improves ranking of the original caption against descriptions with changed attributes, even when the other accurate descriptions are excluded from scoring.
For audio ranking, adapted \peav{}~S offers the lowest Mean Rank and highest Acc@1 among the SLS models and matches ParaSpeechCLAP's Mean Rank of 1.90 at the reported precision.
Additionally, ParaSpeechCLAP and CLSP perform well at selecting the original paired recording, while all five SLS models exceed AF-Next, Kimi-Audio, and Qwen3-Omni in both audio-ranking metrics.

On MusicCaps, all five adaptations lower Mean Rank and increase Acc@1 relative to the pretrained models and outperform every unadapted audio-text model on both metrics.
Furthermore, M2D-CLAP improves both metrics on Coco-Nut, showing better ranking of English descriptions of Japanese speech.
The results extend the comparison of original captions and inaccurate captions to speech, sound, and music.

\subsection{Manually Reviewed Speaking-style Contrasts}
\label{sec:app-full-results-contrast}

\paragraph{Construction.}
Supporting a focused diagnostic of speaking-style contrasts, we construct a paired speaking-style evaluation from the ParaSpeechCaps holdout set.
Candidate pairs contain two recordings from the same speaker with contrasting target tags, allowing at most one additional tag difference.
We compare the recordings' speaking-style tags without using tags that describe the recording environment.
Each audio receives a short caption describing the target attribute that differs between the two recordings, with parallel wording across the two captions.
For instance, two recordings from the same speaker with ``calm'' and ``scared'' emotion tags, respectively, are paired with captions ``The speaker sounds calm.'' and ``The speaker sounds scared.''
Manual review retains 260 of 300 candidate pairs, comprising 106 speaking-rate, 47 emotion, 58 vocal-delivery~(normal vs. whispered), and 49 animated versus calm/sleepy contrasts.

\paragraph{Metrics.}
Following the paired evaluation in CompA~\citep{ghosh2024compa}, we measure audio-to-text, text-to-audio, and joint accuracy.
For matched audio-text pairs $(\va_1, \vt_1)$ and $(\va_2, \vt_2)$, the per-sample correctness indicators are
\begin{equation}
    \begin{aligned}
        c_{A\rightarrow T}
        & = \mathbbm{1}\!\left[ 
            \mathrm{sim}(\va_1, \vt_1) > \mathrm{sim}(\va_1, \vt_2)\ \right. \\
        &\qquad \left. \land\ \mathrm{sim}(\va_2, \vt_2) > \mathrm{sim}(\va_2, \vt_1)
            \right], \\
        c_{T\rightarrow A}
        &= \mathbbm{1}\!\left[
            \mathrm{sim}(\va_1, \vt_1) > \mathrm{sim}(\va_2, \vt_1)\ \right. \\
        &\qquad \left. \land\ \mathrm{sim}(\va_2, \vt_2) > \mathrm{sim}(\va_1, \vt_2)
            \right], \\
        c_{A\leftrightarrow T}
        &= c_{A\rightarrow T}\,c_{T\rightarrow A}.
    \end{aligned}
\end{equation}
All required comparisons are strict, so a tie fails the corresponding criterion.
We average each indicator over the pairs within each category and report percentages.
Independent similarities drawn from a common continuous distribution yield random accuracies of 25\% in each direction and approximately 16.7\% jointly.

\paragraph{Results.}
Table~\ref{tab:full-contrast} shows that all five SLS adaptations improve joint accuracy over the corresponding pretrained models on speaking rate, emotion, and animated versus calm/sleepy speech.
For instance, M2D-CLAP speaking-rate joint accuracy rises from 2.8\% to 74.5\%, and adapted \peav{}~S improves animated versus calm/sleepy joint accuracy from 34.7\% to 75.5\%.
These gains support improved audio-dependent discrimination of the reviewed style contrasts after SLS adaptation.

ParaSpeechCLAP and CLSP achieve higher speaking-rate joint accuracy than all SLS variants.
Adapted \peav{}~L matches both specialists on emotion, and adapted VoiceCLAP S matches both on animated versus calm/sleepy speech.
Vocal delivery offers limited separation among strong models, with several pretrained and adapted models reaching 100\% joint accuracy.
The relative strengths of SLS-adapted models and specialist baselines vary across attributes.

\subsection{Random Seeds}
\label{sec:app-full-results-random}

Table~\ref{tab:random-seed} shows that every tested seed improves retrieval, all four speech classification-family averages, and both ranking directions over the corresponding pretrained backbone.
The average rows report means and sample standard deviations across seeds 0, 1, and 2, and seed 0 is used by default elsewhere.

\begin{table}[t]
    \centering
    \begin{adjustbox}{max width=\linewidth}
    \small
    \begin{threeparttable}
        \setlength{\tabcolsep}{3pt}
        \begin{tabular}{
            l
            rrrrr
            }
            \toprule
            & 
            \ccb {\shortstack[r]{Macro \\ F1}} &
            \ccc {\shortstack[r]{Mean \\ PairAcc}} &
            \ccc {\shortstack[r]{~\\ Caption \\ StrictSep}} &
            \ccc {\shortstack[r]{Audio \\ StrictSep}} &
            \cca {\shortstack[r]{Mean \\ Recall@5}}
            \\
            \midrule
            \vclaps{} &
                \textbf{+1.48} & +0.16 & \textbf{+4.09} & +0.84 & $-$1.64
                \\
            M2D-CLAP &
                \textbf{+4.08} & \textbf{+0.78} & \textbf{+3.32} & \textbf{+3.97} & \textbf{+2.97}
                \\
            \peav{}~S &
                \textbf{+1.75} & +0.43 & +0.50 & \textbf{+2.83} & \textbf{$-$2.45}
                \\
            \bottomrule
        \end{tabular}
    \end{threeparttable}
    \end{adjustbox}
    \caption{
        Full SLS minus structured-caption SigLIP, averaged over three paired seeds, in percentage points.
        Mean PairAcc and Mean Recall@5 average the two ParaSpeechCaps directions.
        \textbf{Bold} marks Holm-adjusted $p<0.05$, including significant decreases.
    }
    \label{tab:seed-matched-contrast}
    \vspace{-6pt}
\end{table}

\paragraph{Comparison with structured-caption SigLIP.}
To test the gains beyond the structured captions, we also train structured-caption SigLIP~(row~4 in Table~\ref{tab:main-ablation}) with seeds 0, 1, and 2.
Table~\ref{tab:seed-matched-contrast} reports the mean difference between full SLS and this control over the paired seeds.
For each endpoint, a two-sided permutation test with 9,999 draws groups evaluation items by source recording, speaker, or conversation and swaps the method labels of all seeds within a group together.
Holm correction is applied separately to the nine primary comparisons~(classification, mean PairAcc, and retrieval for each backbone) and to the twelve direction-specific ranking comparisons.
Classification improves significantly on all three backbones, and StrictSep improves significantly in four of the six comparisons.
Mean PairAcc improves significantly only for M2D-CLAP, while retrieval significantly increases for M2D-CLAP and decreases for \peav{}~S.
These tests concern the differences between the trained models on the evaluation data and do not imply that every future training run improves.
Because Table~\ref{tab:main-ablation} reports seed 0 only, its rounded differences need not match these three-seed averages.

\appfloatbarrier
\section{Ablation Studies}
\label{sec:app-ablation}

\begin{table*}[t]
    \centering
    \small
    \begin{adjustbox}{max width=0.8\linewidth}
    \begin{threeparttable}
        \begin{tabular}{
            l
            llcc
            rrrr}
            \toprule
            & 
            \multicolumn{2}{c}{Mining Similarity Metric} & & &
            \multicolumn{4}{c}{VoiceCLAP S} \\
            & 
            Anchor & 
            Candidate &
            $N_A^-$ &
            $\lambda$ &
            \cca {Retrieval} & 
            \ccb {Classification} & 
            \ccc {\shortstack[r]{~\\ Caption \\[-2pt] Ranking}} &
            \ccc {\shortstack[r]{Audio \\ Ranking}}
            \\
            \midrule
            \multicolumn{4}{l}{\textit{No SupCon Loss}} \\
            (1) & \multicolumn{4}{l}{Pretrained} &
                5.7 & 23.7 & 70.8 & 60.1
                \\
            (2) & \multicolumn{4}{l}{SigLIP with Structured Captions} &
                57.4 & 61.0 & 96.8 & 78.9
                \\[1pt]
                
            \midrule
            \multicolumn{4}{l}{\textit{Text $\rightarrow$ Text Mining}} \\
            (3) & 
                $\mathcal{T}_i^+$ & 
                $\mathcal{T}_j^+$ &
                \ccdl 8 &
                \ccdl 1 &
                56.7 & 63.9 & 97.1 & 79.8
                \\
            (4) & 
                $\mathcal{T}_i^+$ & 
                $\mathcal{T}_j^-$ &
                \ccdl 8 &
                \ccdl 1 &
                43.2 & 62.4 & 97.7 & 77.8
                \\
            (5) & 
                $\mathcal{T}_i^-$ & 
                $\mathcal{T}_j^+$ &
                \ccdl 8 &
                \ccdl 1 &
                56.0 & 64.3 & 97.1 & 78.8
                \\
            (6) & 
                $\mathcal{T}_i^-$ & 
                $\mathcal{T}_j^-$ &
                \ccdl 8 &
                \ccdl 1 &
                55.9 & 63.9 & 97.0 & 79.6
                \\[1pt]
            
            \midrule
            \multicolumn{3}{l}{\textit{Text $\rightarrow$ Audio Mining}} \\
            (7) & 
                $\mathcal{T}_i^+$ & 
                $\va_j$ &
                \ccdl 8 &
                \ccdl 1 &
                56.5 & 62.0 & 96.7 & 79.8
                \\
            
            \rowcolor{TableCellColor4!30} 
            (8) & 
                $\mathcal{T}_i^-$ & 
                $\va_j$ &
                8 &
                1 &
                57.0 & 62.3 & 96.8 & 79.4
                \\[1pt]
            
            \midrule
            \multicolumn{3}{l}{\textit{Audio $\rightarrow$ Text Mining}} \\
            (9) & 
                $\va_i$ & 
                $\mathcal{T}_j^+$ &
                \ccdl 8 &
                \ccdl 1 &
                53.9 & 63.3 & 97.1 & 79.7
                \\
            (10) & 
                $\va_i$ & 
                $\mathcal{T}_j^-$ &
                \ccdl 8 &
                \ccdl 1 &
                20.0 & 63.5 & 98.2 & 61.8
                \\[1pt]
            
            \midrule
            \multicolumn{3}{l}{\textit{Audio $\rightarrow$ Audio Mining}} \\
            (11) & 
                $\va_i$ & 
                $\va_j$ &
                \ccdl 8 &
                \ccdl 1 &
                55.1 & 62.2 & 96.6 & 78.7
                \\[1pt]

            \midrule
            \multicolumn{3}{l}{\textit{Number of Mined Audio}} \\
            (12) &
                \ccdl $\mathcal{T}_i^-$ & 
                \ccdl $\va_j$ &
                1 &
                \ccdl 1 &
                44.3 & 62.9 & 98.3 & 73.3
                \\
            (13) &
                \ccdl $\mathcal{T}_i^-$ & 
                \ccdl $\va_j$ &
                2 &
                \ccdl 1 &
                51.2 & 63.5 & 97.7 & 76.7
                \\
            (14) &
                \ccdl $\mathcal{T}_i^-$ & 
                \ccdl $\va_j$ &
                4 &
                \ccdl 1 &
                55.8 & 63.5 & 97.1 & 78.7
                \\
            \rowcolor{TableCellColor4!30} 
            (15) & 
                $\mathcal{T}_i^-$ & 
                $\va_j$ &
                8 &
                1 &
                57.0 & 62.3 & 96.8 & 79.4
                \\
            (16) &
                \ccdl $\mathcal{T}_i^-$ & 
                \ccdl $\va_j$ &
                16 &
                \ccdl 1 &
                57.4 & 63.0 & 96.6 & 79.2
                \\[1pt]
            
            \midrule
            \multicolumn{3}{l}{\textit{SupCon Loss Weight}} \\
            (17) &
                \ccdl $\mathcal{T}_i^-$ & 
                \ccdl $\va_j$ &
                \ccdl 8 &
                0.2 &
                57.4 & 61.7 & 96.8 & 79.5
                \\
            (18) &
                \ccdl $\mathcal{T}_i^-$ & 
                \ccdl $\va_j$ &
                \ccdl 8 &
                0.5 &
                56.7 & 62.1 & 96.9 & 79.1
                \\
            \rowcolor{TableCellColor4!30} 
            (19) & 
                $\mathcal{T}_i^-$ & 
                $\va_j$ &
                8 &
                1 &
                57.0 & 62.3 & 96.8 & 79.4
                \\
            (20) &
                \ccdl $\mathcal{T}_i^-$ & 
                \ccdl $\va_j$ &
                \ccdl 8 &
                2 &
                58.2 & 62.8 & 96.8 & 79.3
                \\[1pt]

            \bottomrule
        \end{tabular}
    \end{threeparttable}
    \end{adjustbox}
    \vspace{-6pt}
    \caption{
        Audio-negative mining and supervision settings for \vclaps{}.
        Anchor and candidate columns specify the representations used to score eligible audio recordings.
        $N_A^-$ is the maximum number of mined recordings per anchor, and $\lambda$ weights local SupCon relative to SigLIP in Eq.~\ref{eq:loss-sls}.
        Retrieval, classification, and ranking use Recall@5, macro F1, and PairAcc.
        Cells highlighted in \hld{blue} mark default settings.
        Repeated default rows provide references for each comparison block.
    }
    \label{tab:loss-ablation-hard-neg-audio}
    \vspace{-6pt}
\end{table*}

\begin{table*}[t]
    \centering
    \begin{adjustbox}{max width=\linewidth}
    \small
    \begin{threeparttable}
        \setlength{\tabcolsep}{3.6pt}
        \begin{tabular}{
                l p{7.2cm} p{7.2cm}
            }
            \toprule
            Rank & \peav{}~S & SLS-\peav{}~S \\
            \midrule
            \multicolumn{3}{p{15cm}}{\textbf{Anchor's ground truth caption:}
            A \hlg{male} speaker with a \hlg{deep}, \hlg{low-pitched} voice delivers \hlg{measured} and \hlg{flowing} speech in an \hlg{American} accent, recorded against a backdrop of a rather \hlg{noisy} environment. The silky texture of his voice adds to the clarity of his speech despite the surrounding disturbances.
            } \\
            \midrule
            
            1 & 
            A \hlg{\hlg{male}} speaker with a \hlg{low-pitched}, \hlg{American} accent delivers \hlg{measured}, deliberate speech in a \hlr{very noisy} environment, giving his voice a \hlg{deep}, \hlr{resonant} quality.
            &
            A \hlg{male} speaker with a \hlr{guttural}, \hlr{husky} voice and a \hlg{measured} speaking speed delivers his words in a \hlr{raspy} tone, recorded in a \hlr{very noisy} \hlg{American} environment with a \hlg{low pitch}.
            \\
            
            2 & 
            A \hlr{German-accented} \hlg{male} speaker from the \hlr{middle-aged age} group is talking.
            &
            A \hlg{male} speaker's \hlg{deep}, \hlg{low-pitched} voice is heard, speaking at a \hlg{measured} speed in a \hlr{very noisy} \hlg{American} environment. The volume of his speech is \hlr{loud}.
            \\
            
            3 & 
            A \hlg{male} speaker with a \hlg{deep} voice and a \hlr{French} accent delivers his speech at a \hlg{measured} pace in a \hlg{noisy} environment. His tone is \hlr{hesitant}, and his voice has a \hlg{low-pitched}, \hlg{deep} quality.
            & 
            A \hlg{male} speaker with a \hlg{low-pitched}, \hlg{American} accent delivers \hlg{measured}, deliberate speech in a \hlr{very noisy} environment, giving his voice a \hlg{deep}, \hlr{resonant} quality.
            \\
            
            4 & 
            \hlr{A person asks to increase the heat in the washroom.}
            &
            A \hlr{British} \hlg{male} speaks in a \hlr{monotonous}, \hlg{measured} tone with a \hlg{low-pitched} voice, displaying \hlr{hesitancy} in his speech. The recording takes place in a \hlr{very noisy} environment, making it challenging to discern every word clearly. Despite the background disturbance, the speech maintains a \hlg{flowing} rhythm.
            \\
            
            5 & 
            A \hlg{male} speaker's \hlg{deep}, \hlg{low-pitched} voice is heard, speaking at a \hlg{measured} speed in a \hlr{very noisy} \hlg{American} environment. The volume of his speech is \hlr{loud}.
            & 
            A \hlg{male} speaker with an \hlg{American} accent delivers a speech at a \hlg{measured} speed, characterized by a \hlg{flowing} rhythm. The recording takes place in a \hlg{noisy} environment, yet his voice remains prominent due to its \hlr{booming}, \hlr{medium-pitched} tone.
            \\
            
            6 & 
            A \hlg{man} speaks in authoritative English, delivering his words \hlr{quickly} in a \hlg{deep}, \hlg{low-pitched} voice against a backdrop of a \hlr{very noisy} environment. The \hlg{flowing} nature of his speech remains clear and expressive despite the \hlr{fast pace} and disruptive noise.
            & 
            A \hlr{British} \hlg{male} speaks with a \hlg{deep}, \hlg{measured} pace in a \hlr{very noisy} environment. His voice is \hlg{low-pitched} and \hlg{flowing}.
            \\
            
            7 & 
            \hlr{This recording has speech from one speaker. The conversation contains exactly one speaking turn. A recording with non-overlapping speech.}
            & 
            A \hlg{male} \hlg{American} speaker's crisp, \hlr{medium-pitched} voice flows steadily despite the \hlr{very noisy} environment, delivering his words at a \hlg{measured} speed.
            \\
            
            8 & 
            A \hlg{male} speaker with an \hlg{American} accent delivers authoritative, \hlr{fast-paced} speech in a \hlg{noisy} environment. His voice is \hlr{husky}, \hlr{booming}, and \hlr{raspy} with a \hlr{medium-pitched}, \hlg{deep} tone.
            & 
            A \hlg{male} speaker with a \hlr{guttural} \hlg{American} accent delivers \hlg{deep}, \hlg{flowing}, and slightly \hlr{slurred} speech in a \hlr{slightly clean} environment. His \hlr{slow} speed and \hlg{low-pitched} voice add to the speech's deliberate and rhythmic quality.
            \\
            \bottomrule
        \end{tabular}
    \end{threeparttable}
    \end{adjustbox}
    \caption{
        Example of in-batch audio-negative mining with pretrained \peav{}~S and SLS-adapted \peav{}~S, using the mining rule in Eq.~\ref{eq:mined-audio-candidates}.
        Candidate recordings are ordered by mean similarity to the anchor's inaccurate captions, with associated reference descriptions shown.
        Words highlighted in \hlg{green} and \hlr{red} mark attributes that match and contrast with the anchor description, respectively.
    }
    \label{tab:hard-negative-audio-mining-demo}
\end{table*}

\begin{figure*}[t]
    \centering
    \begin{subfigure}[b]{0.32\linewidth}
        \centering
        \includegraphics[width=\linewidth]{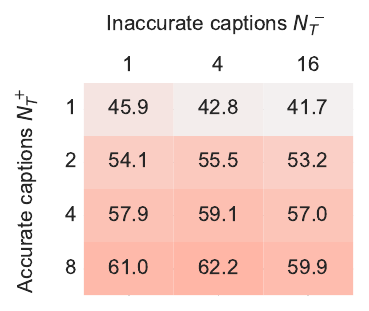}
        \caption{Retrieval}
        \label{fig:pos-neg-heatmap-retrieval}
    \end{subfigure}
    \hfill
    \begin{subfigure}[b]{0.32\linewidth}
        \centering
        \includegraphics[width=\linewidth]{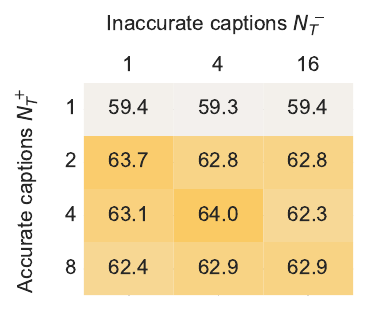}
        \caption{Classification}
        \label{fig:pos-neg-heatmap-classification}
    \end{subfigure}
    \hfill
    \begin{subfigure}[b]{0.32\linewidth}
        \centering
        \includegraphics[width=\linewidth]{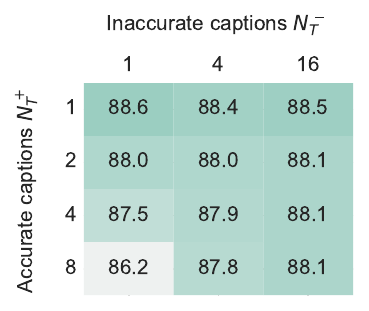}
        \caption{Ranking}
        \label{fig:pos-neg-heatmap-ranking}
    \end{subfigure}    
    \vspace{-4pt}
    \caption{
        Effect of the limits on accurate captions $N_T^+$ and inaccurate captions $N_T^-$ for \vclaps{}.
        Retrieval averages Recall@5 over both ParaSpeechCaps directions.
        Classification averages macro F1 over the four speech families.
        Ranking averages PairAcc over both audio-text directions.
        All scores are on a 0 to 100 scale.
        The default uses $N_T^+ = 4$ and $N_T^- = 16$.
    }
    \label{fig:pos-neg-heatmap}
    \vspace{-4pt}
\end{figure*}

We examine how audio-negative mining, caption composition, batch size, and training duration affect SLS.
These studies extend the comparisons in Section~\ref{sec:exp-ablation} and characterize the training recipe under different supervision and compute settings.

\subsection{In-batch Audio-negative Mining}
\label{sec:app-ablation-mining}

Table~\ref{tab:loss-ablation-hard-neg-audio} compares four ways to score eligible in-batch audio candidates.
Audio-to-audio~(A2A) compares the anchor and candidate recordings.
Audio-to-text~(A2T) compares the anchor recording with the candidate's captions.
Text-to-audio~(T2A) compares the anchor's captions with candidate recordings, and text-to-text~(T2T) compares their caption sets.
These relations identify the representations used to score candidate recordings for mining.
In Eq.~\ref{eq:mined-audio-candidates-general}, $\mathcal{X}$ is the anchor audio singleton $\{\va_i\}$ or caption set $\mathcal{T}_i^+$ or $\mathcal{T}_i^-$, and $\mathcal{Y}$ is the candidate singleton $\{\va_j\}$ or caption set $\mathcal{T}_j^+$ or $\mathcal{T}_j^-$.
\begin{equation}
    \begin{split}
        \mathcal{M}_i &= \biggl\{
        \va_j : j \in
        \underset{j\in\mathcal{E}_i}
        {\operatorname{arg\,top\text{-}}N_A^-}
        \\
        &\qquad
        \frac{1}{\left|  \mathcal{X} \right| \left|  \mathcal{Y}_j \right|} 
        \sum_{\vx \in \mathcal{X}}
        \sum_{\vy \in \mathcal{Y}_j}
        \mathrm{sg}(\vx)^{\transp} \mathrm{sg}(\vy)
        \biggr\},
    \end{split}
    \label{eq:mined-audio-candidates-general}
\end{equation}
The default SLS adaptation uses $\mathcal{X}=\mathcal{T}_i^-$ and $\mathcal{Y}_j = \{\va_j\}$, directly connecting targeted inaccurate captions to audio selection.

Rows (2) to (11) show strong classification and ranking under several mining choices, with row (2) providing the structured-caption SigLIP control.
T2T mining gives particularly strong classification, while the default rule balances strong retrieval with high performance in both ranking directions~(row 8).
Audio-to-inaccurate-caption mining emphasizes caption ranking, but yields lower retrieval and audio ranking~(row~10).
In rows (12) to (15), increasing mined recordings from one to eight improves retrieval and audio ranking while maintaining high caption-ranking accuracy.
$N_A^- = 16$ offers similar performance, supporting a compact set of informative audio contrasts.
Rows (17) to (20) show modest sensitivity across the tested SupCon weights, supporting the recipe's stability across practical supervision settings.

Table~\ref{tab:hard-negative-audio-mining-demo} illustrates audio-negative mining with pretrained and SLS-adapted \peav{}~S through the candidates' reference descriptions.
After SLS adaptation, the selected descriptions share several anchor attributes while differing in texture, pitch, accent, and delivery.

\paragraph{Human audit of mined negatives.}
Two annotators independently audit the miner of a fixed SLS-adapted \peav{}~S checkpoint in reconstructed training batches of 80 recordings.
We sample 24 anchors that have a full, an edited, and a partial caption from the same caption family, and select one mined recording from ranks 1--2, 3--5, and 6--8 for each anchor, giving 72 anchor-candidate pairs.
Both annotators hear an audible contradiction in all 24 edited captions and agree that 23 of them change exactly one attribute.
When the full source caption must also be accurate, both annotators pass 19 of the 24 anchors.
For the mined recordings, we weight the three rank groups by 2/8, 3/8, and 3/8 and average the two annotators.
On average, 99.2\% of mined recordings are incompatible with the full caption, 78.9\% have a similar audible background, and 35.9\% match the edited target value.
Neither annotator judges any mined recording to share the anchor's speaker.
These listening judgments concern training batches, unlike the manually selected same-speaker evaluation pairs in Appendix~\ref{sec:app-full-results-contrast}.

Partial-caption compatibility averages 2.9\% over the two annotators.
However, each of the four positive judgments is rejected by the other annotator, and only 3 of the 24 audited partial captions were also sampled as positives in the corresponding batch.
Therefore, this rate is not a false-negative rate of the training loss.

\begin{table*}[t]
    \centering
    \small
    \begin{adjustbox}{max width=0.7\linewidth}
    \begin{threeparttable}
        \begin{tabular}{
            l
            rr
            rrrr}
            \toprule
            & & & \multicolumn{4}{c}{VoiceCLAP S} \\
            & 
            \shortstack{Batch \\ Size $B$} & \shortstack{Training \\ Steps} & 
            \cca {Retrieval} & 
            \ccb {Classification} & 
            \ccc {\shortstack[r]{~\\ Caption \\[-2pt] Ranking}} &
            \ccc {\shortstack[r]{Audio \\ Ranking}}
            \\
            \midrule
            (1) & 20 & \ccdl 8,000 &
                35.8 & 51.0 & 97.4 & 76.5
                \\
            (2) & 40 & \ccdl 8,000 &
                47.1 & 59.0 & 97.1 & 77.9
                \\
            \rowcolor{TableCellColor4!30} 
            (3) & 80 & 8,000 &
                57.0 & 62.3 & 96.8 & 79.4
                \\
            \midrule
            (4) & \ccdl 80 & 1,000 &
                28.3 & 53.6 & 96.7 & 74.9
                \\
            (5) & \ccdl 80 & 2,000 &
                38.4 & 57.6 & 97.1 & 76.5
                \\
            (6) & \ccdl 80 & 4,000 &
                48.2 & 60.7 & 97.2 & 78.0
                \\
            \rowcolor{TableCellColor4!30} 
            (7) & 80 & 8,000 &
                57.0 & 62.3 & 96.8 & 79.4
                \\
            (8) & \ccdl 80 & 16,000 &
                63.6 & 64.5 & 96.3 & 79.1
                \\
            \bottomrule
        \end{tabular}
    \end{threeparttable}
    \end{adjustbox}
    \vspace{-6pt}
    \caption{
        Effect of global batch size and training duration on \vclaps{} with SLS.
        Rows (1) to (3) vary batch size at 8,000 steps, and rows (4) to (8) vary training steps at batch size 80.
        Retrieval, classification, and caption/audio ranking use Recall@5, macro F1, and PairAcc on a 0 to 100 scale.
        Cells highlighted in \hld{blue} mark default settings.
    }
    \label{tab:scaling-ablation}
    \vspace{-6pt}
\end{table*}

\begin{figure*}[t!]
    \centering
    \begin{subfigure}[b]{\linewidth}
         \centering
         \includegraphics[clip, trim=0 7.5cm 0 0.2cm, width=0.9\linewidth]{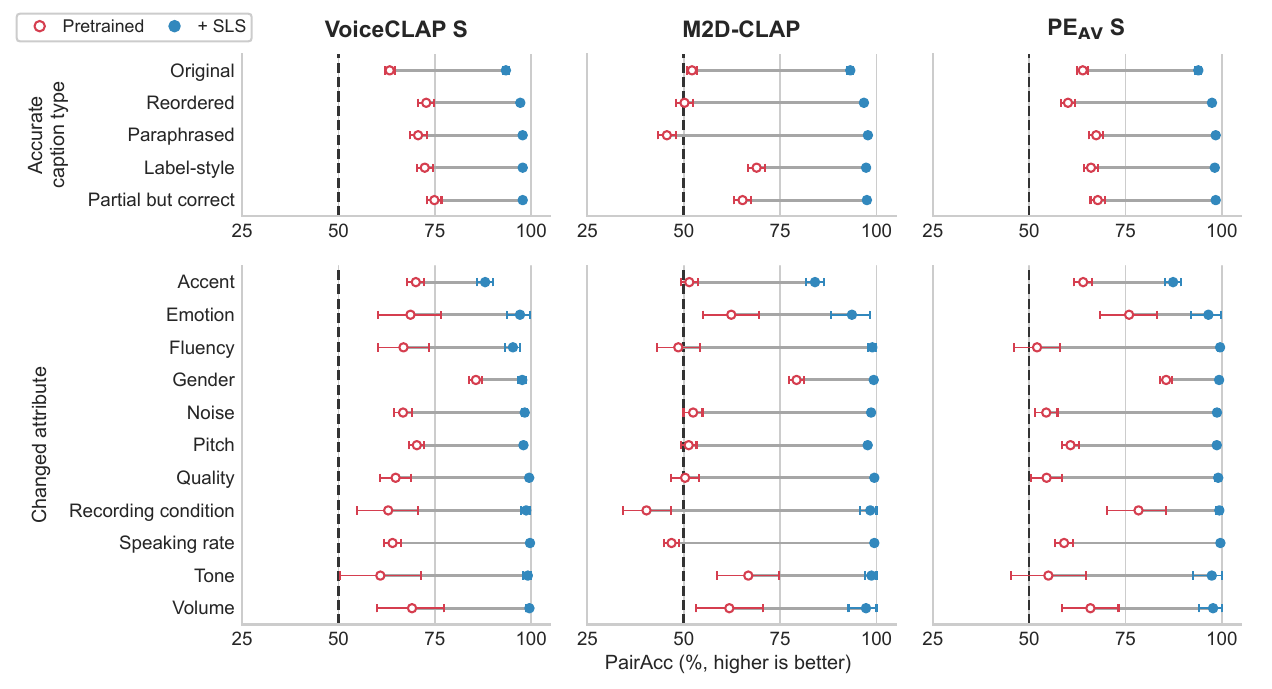}
         \vspace{-5pt}
         \caption{Accurate caption type.}
         \label{fig:caption-pairacc-positive}
     \end{subfigure}
    \\
     \begin{subfigure}[b]{\linewidth}
         \centering
         \includegraphics[clip, trim=0 0.2cm 0 4.2cm, width=0.9\linewidth]{figures/caption_pairacc_by_backbone.pdf}
         \vspace{-6pt}
         \caption{Changed attribute in inaccurate captions.}
         \label{fig:caption-pairacc-negative}
     \end{subfigure}
     \vspace{-18pt}
    \caption{
        Caption discrimination before and after SLS adaptation on ParaSpeechCaps.
        (a) compares each accurate caption type against all inaccurate captions.
        (b) compares each changed-attribute group against all accurate captions.
        Error bars show pointwise 95\% query-bootstrap intervals.
        Dashed lines indicate chance performance~(50\%).
    }
    \label{fig:caption-pairacc}
    \vspace{-4pt}
\end{figure*}

\subsection{Structured Caption Composition}
\label{sec:app-ablation-structured-caption}

Figure~\ref{fig:pos-neg-heatmap} depicts the SLS-adapted VoiceCLAP~S performance under different $N_T^+$ and $N_T^-$.
First, more accurate captions consistently improve retrieval, while classification benefits most from moving beyond one positive.
Additional inaccurate captions support ranking when accurate pools are larger.
Note that the default was selected using the broader speech, sound, and music validation sets.

\subsection{Batch Size Scaling}
\label{sec:app-ablation-batch-size}

At 8,000 training steps, increasing batch size from 20 to 40 to 80 improves retrieval, classification, and audio ranking in Table~\ref{tab:scaling-ablation}, while caption ranking stays high.
Larger batches provide more in-batch examples for correspondence learning and audio-negative selection.
The gains suggest further scaling potential, but available compute limits the current default batch size to 80.

\subsection{Training Steps Scaling}
\label{sec:app-ablation-training-steps}

Table~\ref{tab:scaling-ablation} shows that retrieval and classification continue improving through 16,000 steps.
Caption ranking is already strong at 1,000 steps, while audio ranking peaks at 8,000 steps.
The different trajectories indicate rapid acquisition of local caption discrimination alongside continuing broader-task gains.
We set 8,000 steps as the default, combining strong multi-task performance with a shorter training budget.


\section{Caption Ranking Study}
\label{sec:app-caption-ranking}

\begin{table*}[t]
    \centering
    \small
    \begin{adjustbox}{max width=\linewidth}
    \begin{threeparttable}
        \setlength{\tabcolsep}{2pt}
        \begin{tabular}{
                l m{12cm} cc
            }
            \toprule
            & & \multicolumn{2}{c}{Score (Rank)} \\
            Type & Caption & \peav{}~S & \textbf{SLS} \\
            \midrule

            \ccpos Paraphrase & 
            A woman from Australia projects her smooth, clear voice at a steady pace, remaining articulate even when background noise is present. &
            \ccrnke 1.566 (5)  & \ccrnka 4.110 (1)
            \\
            \midrule

            \ccpos Partial Positive & 
            A female speaker with a medium-pitched, silky voice delivers her words with measured speed in a noisy environment. &
            \ccrnkj 1.019 (10) &  \ccrnkb 3.829 (2) 
            \\
            \midrule

            \ccpos Label Style & 
            speaker=female; accent=australian; pitch=medium-pitched; quality=silky/crisp; speed=measured; volume=loud; background=noisy. & 
            \ccrnkf 1.343 (6)  & \ccrnkc 3.749 (3)
            \\
            \midrule
            
            \ccpos Reordering & 
            A loud female speaker with an Australian accent talks at a measured speed in a noisy environment, her voice medium-pitched, silky, and crisp. & 
            \ccrnkh 1.201 (8) &  \ccrnkd 3.687 (4)
            \\
            \midrule
            
            \ccpos Ground Truth & 
            A female speaker with a medium-pitched, silky, and crisp voice delivers her words with measured speed and enunciation, despite speaking in a noisy environment. Her Australian accent adds distinctiveness to her loud and expressive speech. &
            \ccrnkc 1.667 (3) & \ccrnke 2.710 (5)
            \\
            \midrule

            \ccneg Inaccurate & 
            A female speaker with a \hlr{high-pitched}, silky, and crisp voice delivers her words with measured speed and enunciation, despite speaking in a noisy environment. Her Australian accent adds distinctiveness to her loud and expressive speech. &
            \ccrnkg 1.313 (7) & \ccrnkf 0.363 (6)
            \\
            \midrule
            
            \ccneg Inaccurate & 
            A female speaker with a medium-pitched, silky, and crisp voice delivers her words with measured speed and enunciation, despite speaking in a \hlr{clean} environment. Her Australian accent adds distinctiveness to her loud and expressive speech. & 
            \ccrnka 1.796 (1) & \ccrnkg --0.637 (7)
            \\
            \midrule
            
            \ccneg Inaccurate & 
            A female speaker with a medium-pitched, silky, and crisp voice delivers her words with \hlr{rapid} speed and enunciation, despite speaking in a noisy environment. Her Australian accent adds distinctiveness to her loud and expressive speech. &
            \ccrnkb 1.767 (2) & \ccrnkh --0.823 (8)
            \\
            \midrule
            
            \ccneg Inaccurate & 
            A female speaker with a medium-pitched, \hlr{rough}, and crisp voice delivers her words with measured speed and enunciation, despite speaking in a noisy environment. Her Australian accent adds distinctiveness to her loud and expressive speech. &
            \ccrnkd 1.631 (4) & \ccrnki --3.400 (9)
            \\
            \midrule

            \ccneg Inaccurate & 
            A \hlr{male} speaker with a medium-pitched, silky, and crisp voice delivers her words with measured speed and enunciation, despite speaking in a noisy environment. Her Australian accent adds distinctiveness to her loud and expressive speech. & 
            \ccrnki 1.130 (9) & \ccrnkj --5.155 (10)
            \\
            \bottomrule
        \end{tabular}
    \end{threeparttable}
    \end{adjustbox}
    \vspace{-6pt}
    \caption{
        Successful ParaSpeechCaps caption ranking with pretrained \peav{}~S and SLS-adapted \peav{}~S.
        Entries show raw audio-text dot-product scores and ranks within the same ten candidates, with rank 1 being the highest.
    }
    \label{tab:ranking-demo}
    \vspace{-5pt}
\end{table*}

\begin{table*}[t]
    \centering
    \small
    \begin{adjustbox}{max width=\linewidth}
    \begin{threeparttable}
        \setlength{\tabcolsep}{2pt}
        \begin{tabular}{l m{12cm} cc}
        \toprule
        & & \multicolumn{2}{c}{Score (Rank)} \\
        Type & Caption & \peav{}~S & \textbf{SLS} \\
        \midrule
    
        \ccneg Inaccurate &
        A female speaker with an \hlr{American} accent delivers authoritative, enunciated words in a punctuated and measured speed, despite the presence of a very noisy environment. Her voice is characterized by a high-pitched tone. &
        \ccrnke 1.304 (5) & \ccrnka 1.599 (1)
        \\
        \midrule
    
        \ccpos Partial Positive &
        A female speaker with a British accent delivers authoritative, enunciated words in a punctuated and measured speed. &
        \ccrnka 1.675 (1) & \ccrnkb 1.290 (2)
        \\
        \midrule
    
        \ccpos Paraphrase &
        A woman from Britain speaks with clear, commanding diction and a high-frequency voice, keeping a steady, rhythmic pace even though there is significant background noise. &
        \ccrnkf 1.276 (6) & \ccrnkc 0.805 (3)
        \\
        \midrule
    
        \ccpos Label-style &
        speaker=female; accent=british; voice=high-pitched; style=authoritative; rate=measured; noise=very noisy. &
        \ccrnkc 1.489 (3) & \ccrnkd --0.014 (4)
        \\
        \midrule
    
        \ccpos Reordering &
        Delivering authoritative, enunciated words, a British female speaker uses a high-pitched tone at a punctuated and measured speed within a very noisy environment. &
        \ccrnki 1.015 (9) & \ccrnke --0.191 (5)
        \\
        \midrule
    
        \ccneg Inaccurate &
        A female speaker with a British accent delivers authoritative, enunciated words in a punctuated and measured speed, despite the presence of a very noisy environment. Her voice is characterized by a \hlr{low-pitched} tone. &
        \ccrnkb 1.624 (2) & \ccrnkf --2.489 (6)
        \\
        \midrule
    
        \ccpos Ground Truth &
        A female speaker with a British accent delivers authoritative, enunciated words in a punctuated and measured speed, despite the presence of a very noisy environment. Her voice is characterized by a high-pitched tone. &
        \ccrnkg 1.271 (7) & \ccrnkg --2.734 (7)
        \\
        \midrule
    
        \ccneg Inaccurate &
        A female speaker with a British accent delivers authoritative, enunciated words in a punctuated and measured speed, despite the presence of a \hlr{clear} environment. Her voice is characterized by a high-pitched tone. &
        \ccrnkh 1.227 (8) & \ccrnkh --5.243 (8)
        \\
        \midrule
    
        \ccneg Inaccurate &
        A female speaker with a British accent delivers authoritative, enunciated words in a punctuated and \hlr{rapid} speed, despite the presence of a very noisy environment. Her voice is characterized by a high-pitched tone. &
        \ccrnkd 1.346 (4) & \ccrnki --5.563 (9)
        \\
        \midrule
    
        \ccneg Inaccurate &
        A \hlr{male} speaker with a British accent delivers authoritative, enunciated words in a punctuated and measured speed, despite the presence of a very noisy environment. Her voice is characterized by a high-pitched tone. &
        \ccrnkj 0.729 (10) & \ccrnkj --7.266 (10)
        \\
        \bottomrule
    \end{tabular}
    \end{threeparttable}
    \end{adjustbox}
    \vspace{-6pt}
    \caption{
        ParaSpeechCaps caption-ranking example with incomplete separation after SLS adaptation.
        Entries show raw audio-text dot-product scores and ranks for pretrained \peav{}~S and SLS-adapted \peav{}~S.
    }
    \label{tab:failure-demo}
\end{table*}

This section analyzes how pretrained and SLS-adapted audio-text models rank accurate and inaccurate captions.
Figure~\ref{fig:caption-pairacc} reports caption-ranking accuracy by the type of accurate description and the attribute changed in an inaccurate caption.

\paragraph{Accurate descriptions.}
Figure~\ref{fig:caption-pairacc-positive} shows stronger separation of accurate descriptions from inaccurate ones after SLS adaptation across original, reordered, paraphrased, label-style, and partial captions.
The gains show improved ranking of valid descriptions despite differences in wording, format, and descriptive detail.

\paragraph{Attribute contrasts.}
Figure~\ref{fig:caption-pairacc-negative} groups inaccurate captions by the changed attribute.
SLS increases PairAcc across all three backbones, consistently improving the capability to distinguish accurate descriptions from targeted attribute edits.
The two analyses show improvements across different forms of valid descriptions and different attributes changed in inaccurate captions.
~\\
~\\

\clearpage

\appfloatbarrier
\section{Instruction-conditioned TTS Evaluation}
\label{sec:app-tts-eval}

\begin{table*}[t]
    \centering
    \begin{adjustbox}{max width=\linewidth}
    \small
    \begin{threeparttable}
        \setlength{\tabcolsep}{3pt}
    \begin{tabular}{llcccc}
        \toprule
        &  & \multicolumn{4}{c}{\ittseval{}~(English Subset)} \\
        \cmidrule{3-6}
        TTS System & Type & APS $[0, 1]$ & DSD $[1, 5]$ & RP $[1, 5]$ & Overall $[0, 1]$ \\
        \midrule
        Reference & Real Audio &
            0.694\cimargin{0.045} & 3.55\cimargin{0.25} & 3.33\cimargin{0.23} & 0.638\cimargin{0.031}
            \\
        Gemini 3.1 Flash TTS Preview & Proprietary &
            \textbf{0.752}\cimargin{0.045} & \textbf{3.66}\cimargin{0.25} & \textbf{3.75}\cimargin{0.25} & \textbf{0.701}\cimargin{0.032}
            \\
        Gemini 3.1 Flash TTS Preview (no instruction) & Proprietary &
            0.538\cimargin{0.037} & 2.54\cimargin{0.26} & 2.54\cimargin{0.31} & 0.436\cimargin{0.035}
            \\
        Hume Octave v1 & Proprietary &
            0.532\cimargin{0.045} & 2.44\cimargin{0.25} & 2.62\cimargin{0.26} & 0.432\cimargin{0.033}
            \\
        Qwen3-TTS VoiceDesign 1.7B & Open-weight &
            0.664\cimargin{0.046} & 2.90\cimargin{0.21} & 2.74\cimargin{0.31} & 0.524\cimargin{0.034}
            \\
        MOSS-VoiceGenerator & Open-weight &
            0.454\cimargin{0.045} & 2.58\cimargin{0.27} & 2.49\cimargin{0.27} & 0.407\cimargin{0.035}
            \\
        \bottomrule
    \end{tabular}
    \end{threeparttable}
    \end{adjustbox}
    \vspace{-4pt}
    \caption{
        Mean human instruction-adherence ratings and participant-level 95\% confidence intervals for six audio conditions on the 20-utterance English \ittseval{} subset.
        ``Overall'' averages across the three instruction types, with DSD and RP rescaled to $[0, 1]$ before aggregation.
        \textbf{Bold} indicates the highest mean.
    }
    \label{tab:tts-human-scores}
\end{table*}

\begin{figure*}[t]
    \centering
    \setlength{\fboxrule}{1pt}
    \setlength{\fboxsep}{0pt}
    \begin{subfigure}[b]{0.49\linewidth}
        \centering
        \fbox{\includegraphics[width=\dimexpr\linewidth-2\fboxrule\relax]{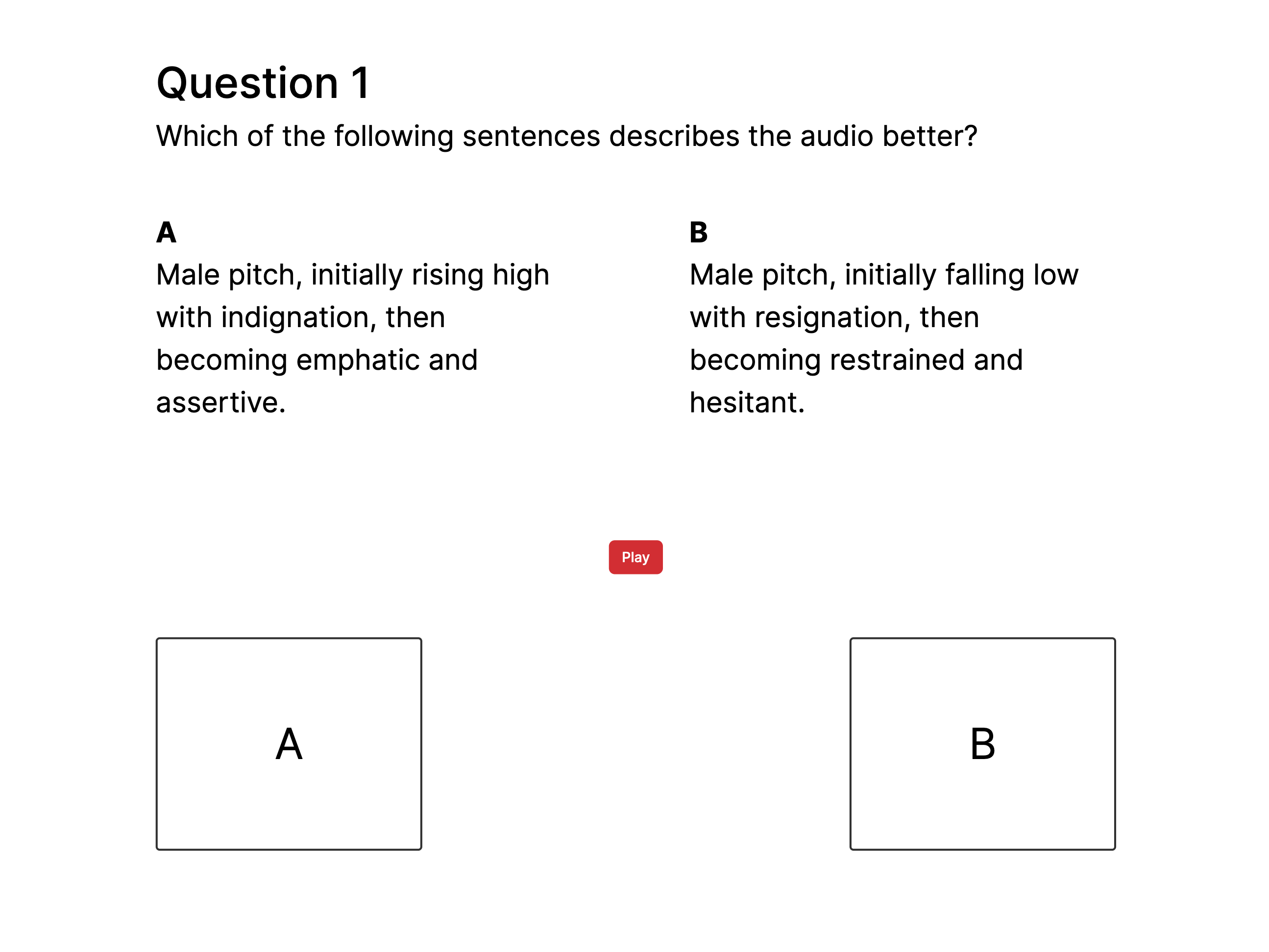}}
        \caption{Screening question example.}
        \label{fig:survey-example-screening}
    \end{subfigure}
    \\[5pt]
    \begin{subfigure}[b]{0.49\linewidth}
        \centering
        \fbox{\includegraphics[width=\dimexpr\linewidth-2\fboxrule\relax]{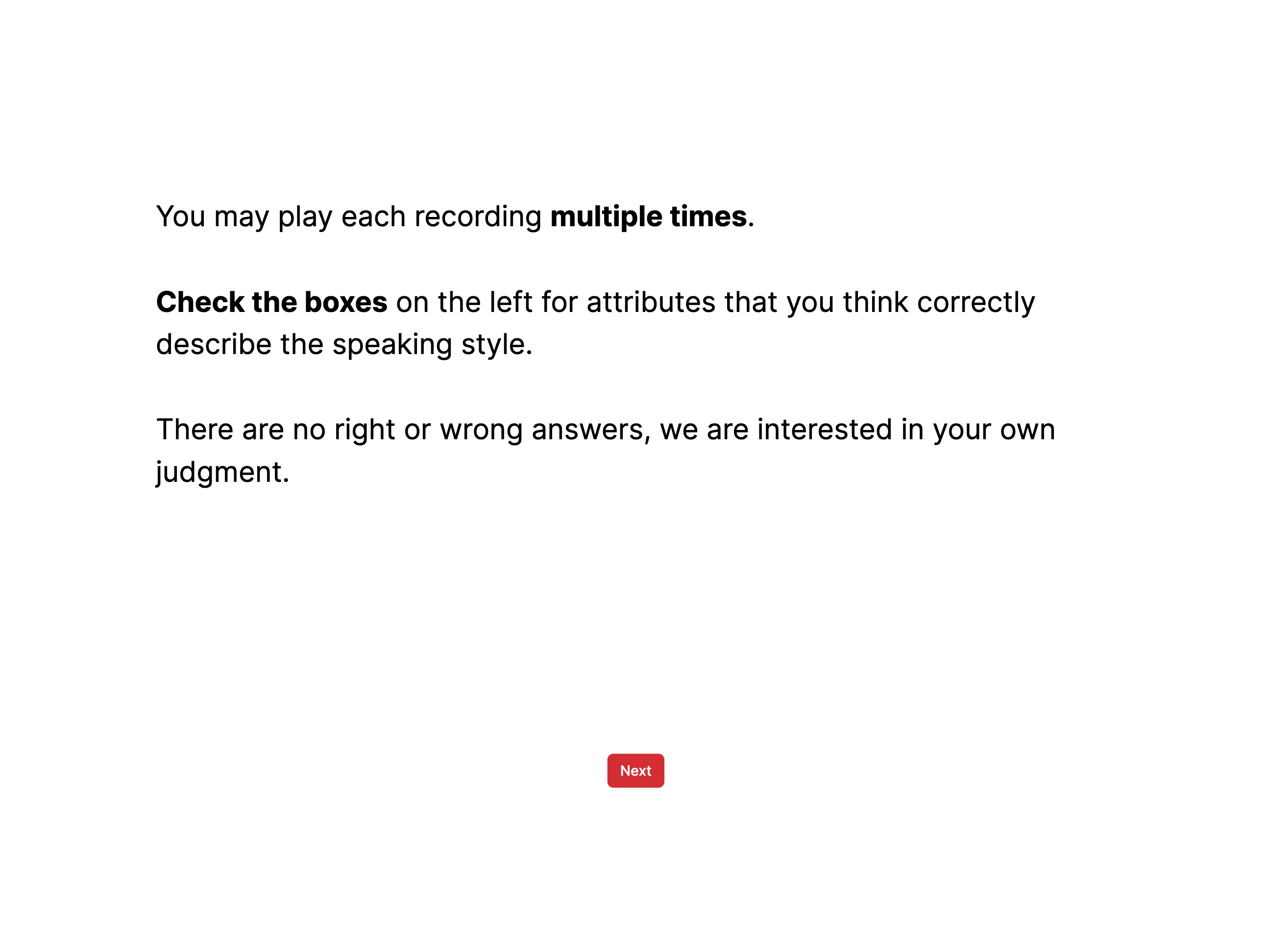}}
        \caption{APS-style instruction.}
        \label{fig:survey-example-aps-instruction}
    \end{subfigure}
    \hfill
    \begin{subfigure}[b]{0.49\linewidth}
        \centering
        \fbox{\includegraphics[width=\dimexpr\linewidth-2\fboxrule\relax]{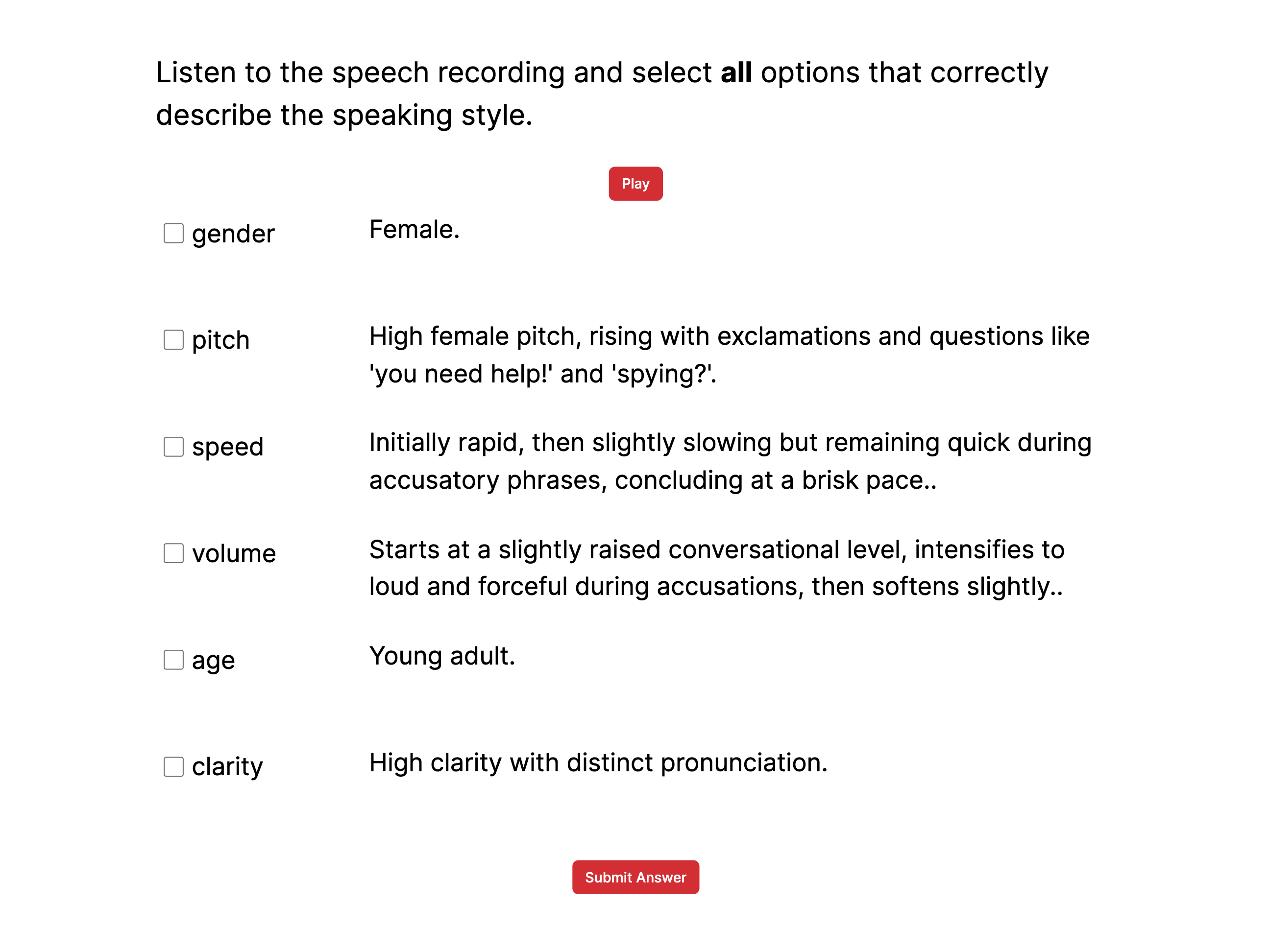}}
        \caption{APS-style example.}
        \label{fig:survey-example-aps}
    \end{subfigure}
    \\[5pt]
    \begin{subfigure}[b]{0.49\linewidth}
        \centering
        \fbox{\includegraphics[width=\dimexpr\linewidth-2\fboxrule\relax]{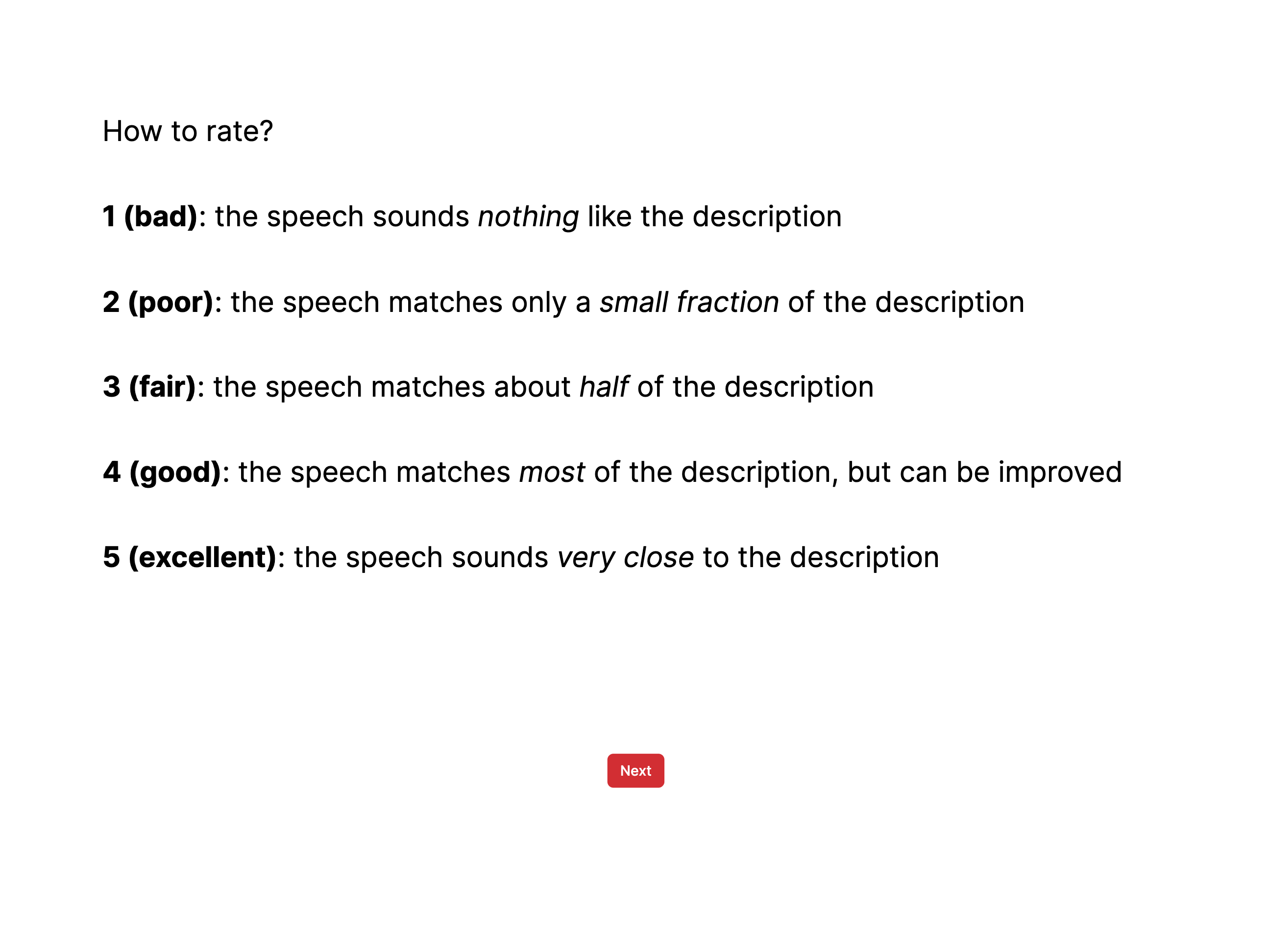}}
        \caption{DSD/RP-style instruction.}
        \label{fig:survey-example-dsd-rp-instruction}
    \end{subfigure}
    \hfill
    \begin{subfigure}[b]{0.49\linewidth}
        \centering
        \fbox{\includegraphics[width=\dimexpr\linewidth-2\fboxrule\relax]{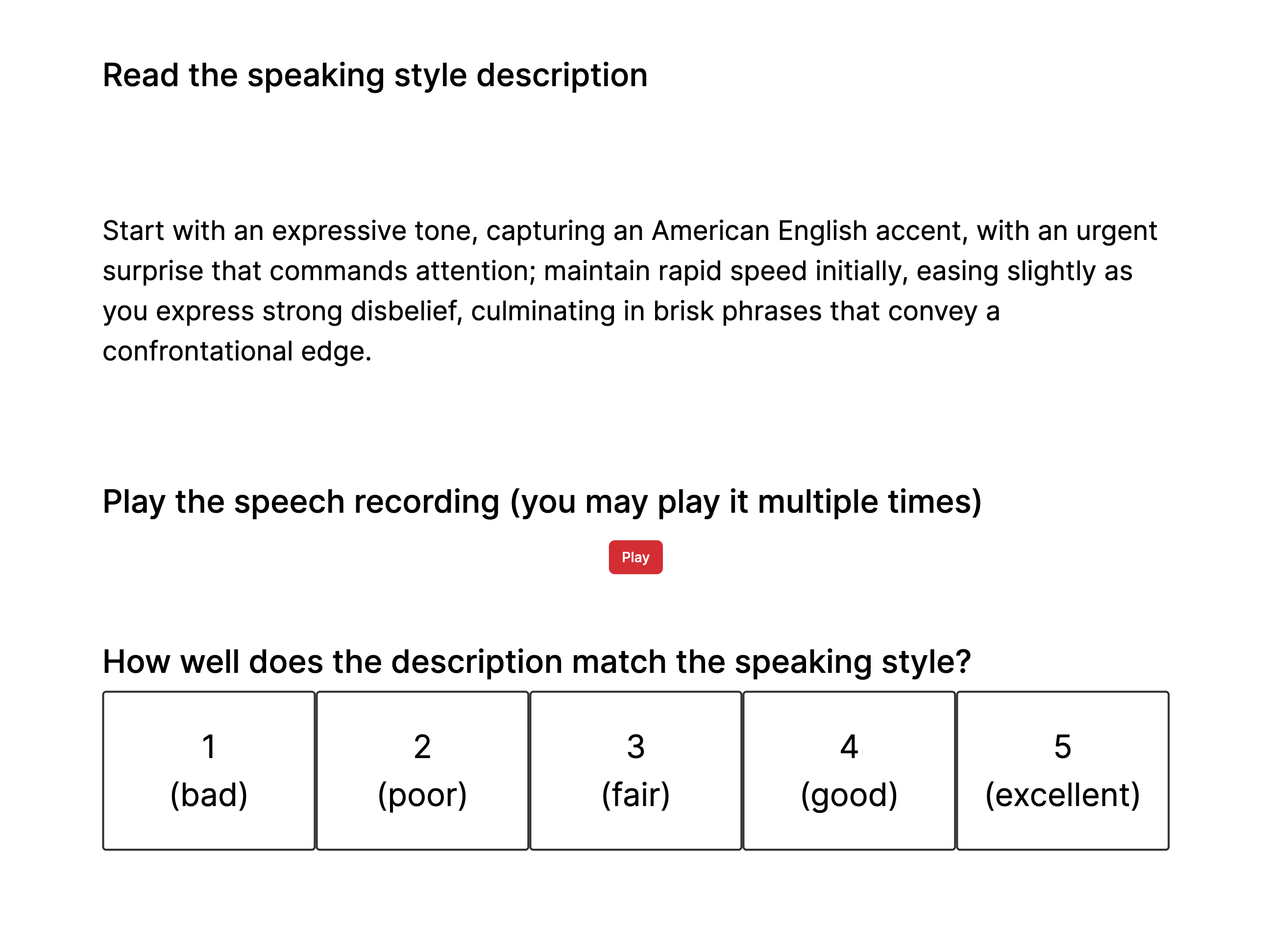}}
        \caption{DSD/RP-style example.}
        \label{fig:survey-example-dsd-rp}
    \end{subfigure}
    \caption{
        Example pages of the human evaluation survey.
        (a) depicts an example two-option question during the screening session.
        (b) and (c) respectively demonstrate the APS-style instruction and listening test pages.
        Each APS-style evaluation is split into two pages, so (c) only lists six attributes.
        (d) and (e) respectively demonstrate the DSD/RP-style instruction and listening test pages.
    }
    \label{fig:survey-example}
\end{figure*}

\begin{figure*}[t]
    \centering
    \setlength{\fboxrule}{1pt}
    \setlength{\fboxsep}{0pt}
    \fbox{\includegraphics[trim={0 8.7cm 0 0}, clip, width=0.95\linewidth]{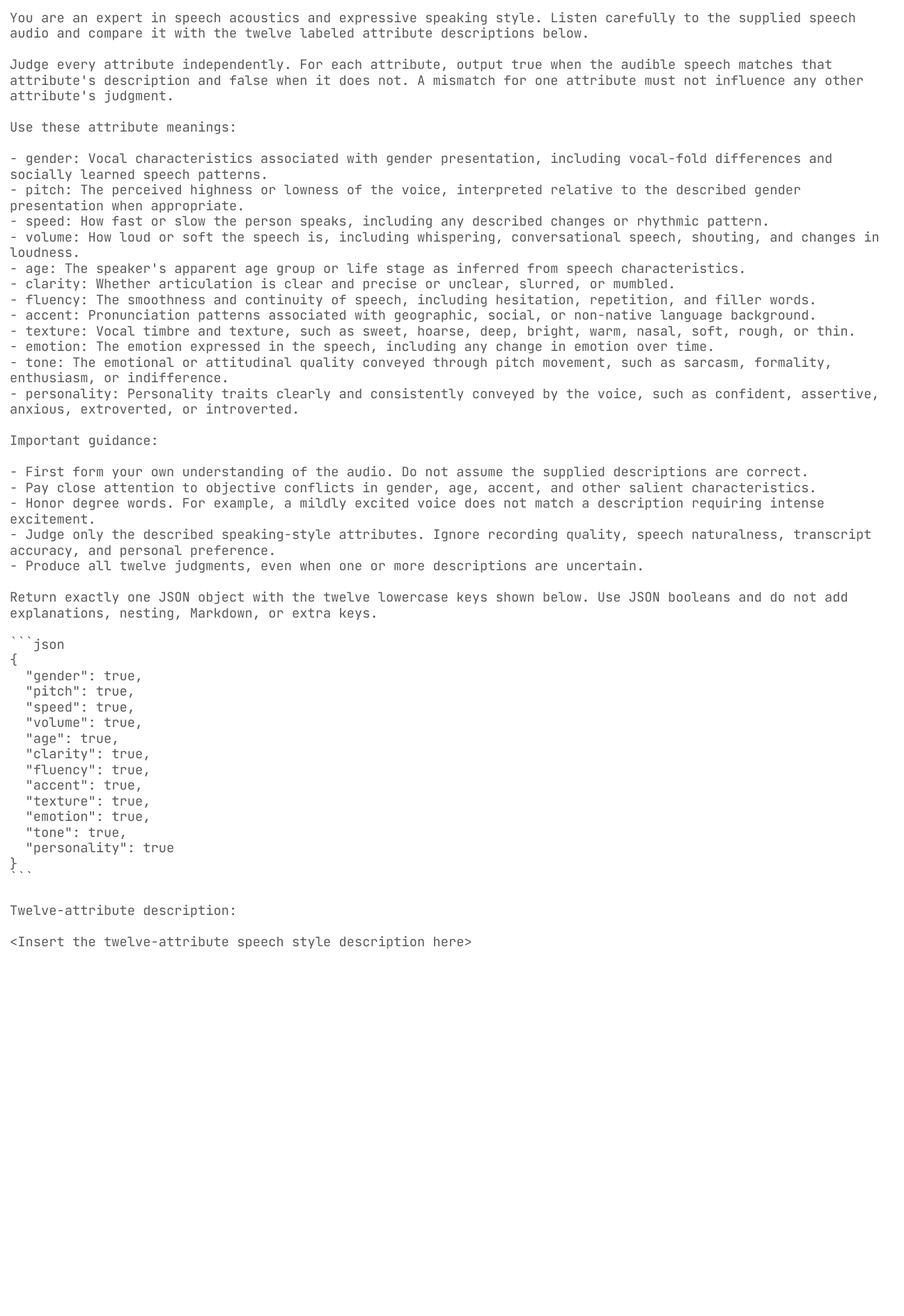}}
    \caption{
        Audio-LLM prompt for APS instruction-adherence scoring.
        Judges return 12 independent attribute-level Boolean judgments.
    }
    \label{fig:llm-prompt-tts-aps}
\end{figure*}

\begin{table*}[t]
    \centering
    \begin{adjustbox}{max width=\linewidth}
    \small
    \begin{threeparttable}
    \begin{tabular}{
            l
            rrrr
        }
        \toprule
        Automatic Judgment & 
        APS & DSD & RP & Macro Avg
        \\
        \midrule
        \multicolumn{2}{l}{\textit{Audio-text Models}} \\

        ~M2D-CLAP & 
            0.154\cimargin{0.207} &
            0.044\cimargin{0.177} &
            0.090\cimargin{0.207} &
            0.096\cimargin{0.139}
            \\[-1pt]
        ~~~+ SigLIP with Structured Captions & 
            0.527\cimargin{0.122} & 
            \textbf{0.369}\cimargin{0.105} & 
            0.286\cimargin{0.171} & 
            \relimprove{0.298$^{**}$} 0.394\cimargin{0.082}
            \\[-1pt]
        ~~~+ \textbf{SLS} & 
            0.391\cimargin{0.138} & 
            0.352\cimargin{0.122} & 
            0.300\cimargin{0.116} & 
            \relimprove{0.252$^{**}$} 0.348\cimargin{0.081}
            \\[1pt]
        
        ~VoiceCLAP S & 
            \textbf{0.597}\cimargin{0.145} & 
            0.095\cimargin{0.188} & 
            \textbf{0.396}\cimargin{0.132} & 
            0.363\cimargin{0.115}
            \\[-1pt]
        ~~~+ SigLIP with Structured Captions & 
            0.561\cimargin{0.117} & 
            0.331\cimargin{0.159} & 
            0.270\cimargin{0.173} & 
            \relimprove{0.024} 0.387\cimargin{0.105}
            \\[-1pt]
        ~~~+ \textbf{SLS} & 
            0.574\cimargin{0.128} & 
            0.339\cimargin{0.126} & 
            0.306\cimargin{0.142} & 
            \relimprove{0.043} 0.406\cimargin{0.084}
            \\[1pt]

        ~\peav{}~S & 
            0.555\cimargin{0.110} & 
            0.042\cimargin{0.144} & 
            $-$0.017\cimargin{0.149} & 
            0.193\cimargin{0.094}
            \\[-1pt]
        ~~~+ SigLIP with Structured Captions & 
            0.481\cimargin{0.129} & 
            0.204\cimargin{0.150} & 
            0.352\cimargin{0.106} & 
            \relimprove{0.152} 0.346\cimargin{0.080}
            \\[-1pt]
        ~~~+ \textbf{SLS} & 
            0.574\cimargin{0.102} & 
            0.279\cimargin{0.114} & 
            0.385\cimargin{0.124} & 
            \relimprove{0.220$^{**}$} \textbf{0.413}\cimargin{0.065}
            \\[1pt]
        
        ~ParaSpeechCLAP & 
            0.389\cimargin{0.116} & 
            0.184\cimargin{0.168} & 
            0.257\cimargin{0.161} & 
            0.277\cimargin{0.087}
            \\
        
        ~CLSP &
            0.574\cimargin{0.103} & 
            0.163\cimargin{0.201} & 
            0.259\cimargin{0.153} & 
            0.332\cimargin{0.108}
            \\

        \midrule
        \multicolumn{2}{l}{\textit{Audio LLMs}} \\
        ~AF-Next &
            0.126\cimargin{0.126} & 
            0.085\cimargin{0.092} & 
            0.181\cimargin{0.198} & 
            0.131\cimargin{0.085}
            \\
        ~Qwen3-Omni &
            0.326\cimargin{0.210} & 
            0.016\cimargin{0.025} & 
            0.164\cimargin{0.220} & 
            0.168\cimargin{0.103}
            \\
        ~Kimi-Audio & 
            0.209\cimargin{0.194} & 
            0.147\cimargin{0.142} & 
            0.301\cimargin{0.164} & 
            0.219\cimargin{0.115}
            \\
        ~Gemini 3.7 Flash &
            0.541\cimargin{0.148} & 
            \textbf{0.427}\cimargin{0.173} & 
            0.374\cimargin{0.135} & 
            0.447\cimargin{0.099}
            \\
        ~Gemini 3.1 Pro Preview & 
            \textbf{0.542}\cimargin{0.147} & 
            0.415\cimargin{0.142} & 
            \textbf{0.433}\cimargin{0.123} & 
            \textbf{0.464}\cimargin{0.094}
            \\
        \bottomrule
    \end{tabular}
    \end{threeparttable}
    \end{adjustbox}
    \vspace{-4pt}
    \caption{
        Pearson correlations between automatic adherence scores and mean listener ratings for each instruction type.
        Macro Avg averages APS, DSD, and RP correlations equally.
        Displayed $\pm$ margins give the maximum distance from the estimate to either bound of the 95\% utterance-clustered bootstrap interval.
        $\textcolor{ImproveGreen}{\blacktriangle}$ denotes macro gains over the corresponding pretrained model, and $^{**}$ denotes Holm-adjusted $p<0.01$ for this comparison only.
        \textbf{Bold} indicates the highest correlation in each column and evaluator type.
    }
    \label{tab:tts-human-alignment-pearson}
\end{table*}

\begin{figure*}[t]
    \centering
    \setlength{\fboxrule}{1pt}
    \setlength{\fboxsep}{0pt}
    \fbox{\includegraphics[trim={0 20.3cm 0 0}, clip, width=\dimexpr\linewidth-2\fboxrule\relax]{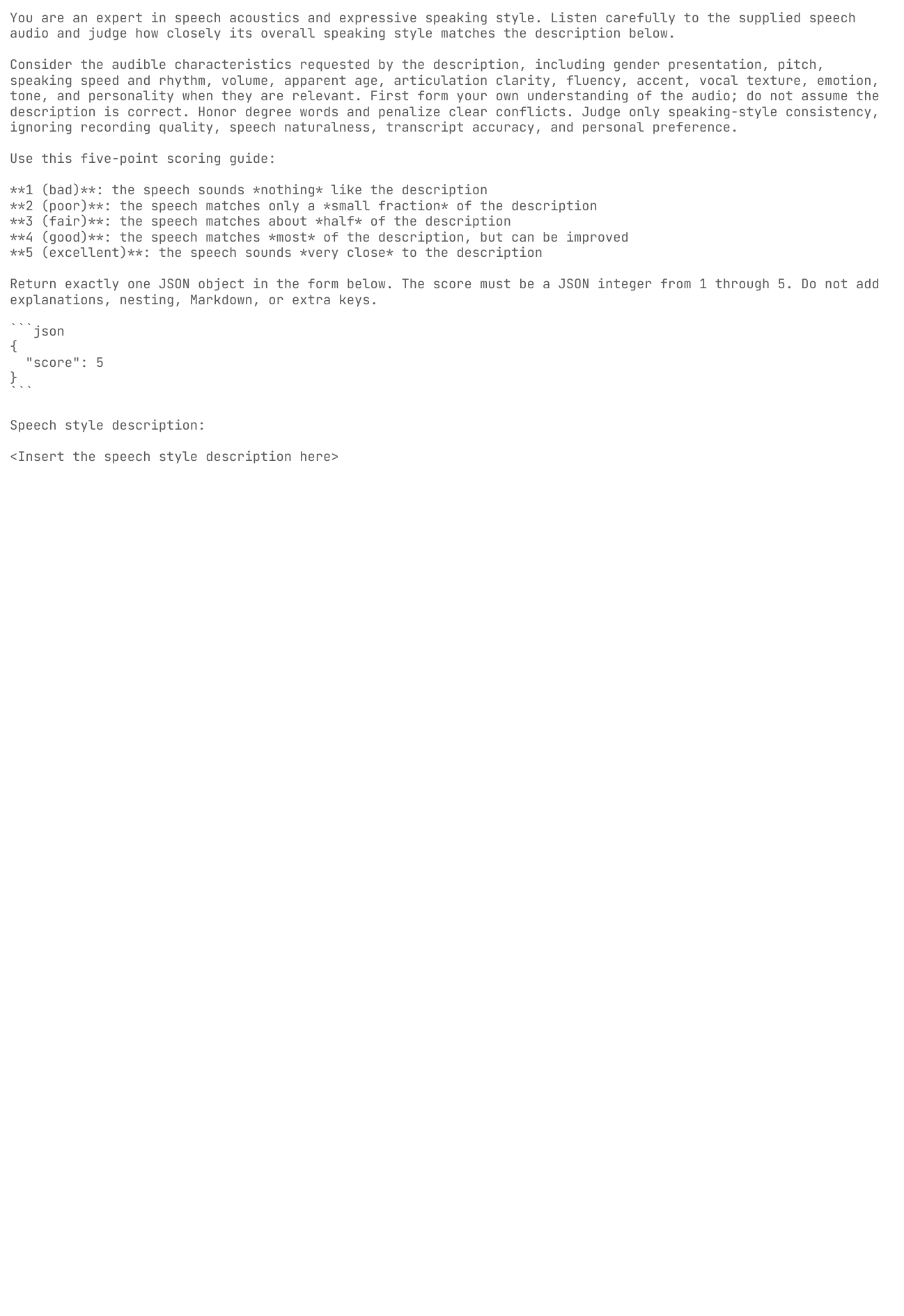}}
    \caption{
        Audio-LLM prompt for DSD and RP instruction-adherence scoring.
        Judges return a single integer rating from 1 to 5 for overall speaking-style consistency with the instruction.
    }
    \label{fig:llm-prompt-tts-dsd-rp}
\end{figure*}

\subsection{Data and TTS Models}
\label{sec:app-tts-eval-data-model}
We select 20 utterances from the 1,000-utterance English subset of \ittseval{}.
Selection requires complete synthesis and judge coverage, reference durations of 5 to 12 seconds, and adult speakers.
We balance female/male and American/British tags while maintaining diversity in emotion, personality, texture, and tone.
The six audio conditions in Table~\ref{tab:tts-human-scores} are reference audio, 
Gemini 3.1 Flash TTS Preview with and without instructions,\footnote{\url{https://deepmind.google/models/model-cards/gemini-3-1-flash-audio/}} 
Hume Octave v1,\footnote{\url{https://www.hume.ai/octave}} 
Qwen3-TTS VoiceDesign~1.7B~\citep{hu2026qwen3tts},\footnote{\url{https://hf.co/Qwen/Qwen3-TTS-12Hz-1.7B-VoiceDesign}} 
and MOSS-VoiceGenerator~\citep{huang2026mossvg}.\footnote{\url{https://hf.co/OpenMOSS-Team/MOSS-VoiceGenerator}}
Across APS, DSD, and RP, the six audio conditions yield 360 evaluated combinations of utterance, audio condition, and instruction type.
Instructed systems receive the transcript and corresponding instruction, while Gemini without instructions receives only the transcript.
Following \ittseval{}, an APS instruction is a single caption listing all 12 attributes, and audio-text evaluators encode this full caption as one text input.
All files are loudness-normalized to $-23$ LUFS for consistent playback.
All automatic evaluators, including audio-text models and audio LLMs, receive the same loudness-normalized audio as human listeners.

\subsection{Human Evaluation and Statistical Analysis}
\label{sec:app-tts-human-setup}

We recruit 150 English-speaking listeners from the USA and the UK through Prolific at \$12 USD per hour and administer the survey with Gorilla.\footnote{\url{https://www.prolific.com}}\footnote{\url{https://gorilla.sc}}
After brief training, listeners answer three screening questions, each asking which of two speaking-style descriptions better matches a recording~(Figure~\ref{fig:survey-example-screening}).
Those answering at least two correctly enter the main survey. The others are screened out and compensated with \$0.14 USD, following the recommendation from Prolific.

Each listener evaluates one instruction type and two utterances across all six conditions, yielding 12 ratings per participant.
The six audio conditions are presented in an order randomized for each listener.
APS, DSD, and RP have 49, 50, and 51 listeners, respectively, yielding 1,800 ratings and 3 to 6 ratings per example.
All completed submissions were retained.

Attribute-level matching questions support assessment of the 12 explicit APS attributes: gender, pitch, speed, volume, age, clarity, fluency, accent, texture, emotion, tone, and personality.
Listeners judge whether each attribute describes the recording~(Figures~\ref{fig:survey-example-aps-instruction} and~\ref{fig:survey-example-aps}).
DSD and RP examples are shown in Figures~\ref{fig:survey-example-dsd-rp-instruction} and~\ref{fig:survey-example-dsd-rp}.
Note that ``volume'' in APS reflects attributes like ``shouting'' and ``soft-spoken delivery,'' which can be perceived even after loudness normalization.

APS scores are the fraction of 12 attributes marked as matching on $[0,1]$.
DSD and RP use five-point adherence ratings similar to the 5-point Likert scale on $[1,5]$.
The Overall score in Table~\ref{tab:tts-human-scores} averages instruction types after rescaling DSD and RP to $[0,1]$.

\paragraph{Statistical analysis.}
We report participant-level, $t$-based 95\% confidence intervals for human ratings~(Table~\ref{tab:tts-human-scores}), and utterance-clustered bootstrap 95\% confidence intervals for correlations~(Tables~\ref{tab:tts-human-alignment-spearman} and~\ref{tab:tts-human-alignment-pearson}).
We assess macro correlation gains over pretrained models using two-sided paired utterance-clustered bootstrap-$t$ tests, with Holm correction across the six adaptation vs. pretrained comparisons separately for each correlation metric.

\paragraph{Comparison with structured-caption SigLIP.}
We also directly compare each SLS evaluator with SigLIP trained on the same structured captions, using the same paired bootstrap-$t$ test with source utterances as clusters.
Holm correction covers only these three macro Spearman comparisons.
In the order of Table~\ref{tab:tts-human-alignment-spearman}, the adjusted $p$-values are 0.556 for M2D-CLAP, 0.402 for VoiceCLAP~S, and 0.239 for \peav{}~S, so none of the differences is significant.
For M2D-CLAP, the decrease comes mainly from APS and is partly offset by a higher RP correlation.
A non-significant difference does not establish that the two evaluators are equivalent.

\subsection{Human Evaluation Results}
\label{sec:app-tts-human-results}

Table~\ref{tab:tts-human-scores} shows that instructed Gemini 3.1 Flash TTS Preview receives the highest mean adherence ratings.
The instructed Gemini system exceeds both the reference audio and Gemini without instructions in mean Overall adherence.
The Gemini within-model comparison demonstrates the benefit of instruction conditioning, with higher mean adherence ratings across all instruction types.
Moreover, Qwen3-TTS VoiceDesign~1.7B is the strongest evaluated open-weight system across all instruction types and Overall.

Notably, the Gemini TTS model's tendency to consistently outperform reference audio with instructions, also reported by \citet{huang2025instructttseval}, requires careful inspection.
\ittseval{} uses Gemini~2.5 Pro Preview to derive acoustic descriptions from reference recordings as APS instructions, then uses GPT-4o to generate DSD and RP instructions from those descriptions, potentially introducing misalignment between the real audio and text descriptions/instructions.
Thus, TTS models may generate speech conditioned on counterfactual instructions that incorrectly describe reference recordings.
I.e., correctly following the instructions does not imply synthesizing speech that is close to the reference audio.
These reasons offer a possible explanation for why Gemini TTS has higher instruction-adherence scores, as shown in Table~\ref{tab:tts-human-scores}.

Furthermore, Gemini TTS without instruction scores similarly to Hume Octave v1.
When listening to the actual synthesized audio, we found that Gemini TTS can sometimes infer the emotion from the transcript.
For instance, the model synthesizes ``oh my gosh'' with a more exaggerated tone to express surprise.
Nevertheless, instruction-conditioned Gemini TTS and Qwen3-TTS surpass the Gemini TTS without instructions, offering valuable data points for collecting human ratings of TTS instruction adherence.

\subsection{Audio-LLM-as-a-Judge}
\label{sec:app-tts-eval-llm}

We use AF-Next, Qwen3-Omni, Kimi-Audio, Gemini~3.7 Flash, and Gemini~3.1 Pro Preview to judge TTS instruction adherence.
Each model receives speech audio and the corresponding instruction through English prompts~(Figures~\ref{fig:llm-prompt-tts-aps} and~\ref{fig:llm-prompt-tts-dsd-rp}).
The prompts ask audio LLMs to judge how closely an audio's overall speaking style matches the description.
Similar to human listeners, we ask the audio LLMs to ignore recording quality and transcript accuracy.

For APS~(Figure~\ref{fig:llm-prompt-tts-aps}), the instruction specifies the same 12 attributes described in Appendix~\ref{sec:app-tts-human-setup}.
Judges return one Boolean judgment per attribute and assess each attribute independently.
The APS adherence score is the fraction of attributes marked true, yielding a value in $[0,1]$ consistent with the human-rating definition.
For DSD and RP~(Figure~\ref{fig:llm-prompt-tts-dsd-rp}), judges assess overall speaking-style consistency with the provided description and return a single integer score from 1 to 5.

\section{Extended Related Work}
\label{sec:app-related}

\begin{table*}[t]
    \centering
    \scriptsize
    \begin{adjustbox}{max width=\linewidth}
    \begin{threeparttable}
        \setlength{\tabcolsep}{2pt}
        \begin{tabular}{
                >{\raggedright\arraybackslash}p{0.17\linewidth}
                >{\raggedright\arraybackslash}p{0.22\linewidth}
                >{\raggedright\arraybackslash}p{0.17\linewidth}
                >{\raggedright\arraybackslash}p{0.20\linewidth}
                >{\raggedright\arraybackslash}p{0.23\linewidth}
            }
            \toprule
            Approach
            & Relation construction
            & Supervision
            & Candidate mining / selection
            & Evaluation scope \\
            \midrule
            CLSP\newline\citep{yang2026clsp}
            & global and fine-grained positive captions & multi-positive contrastive learning & scheduled positive-caption pairs & speech retrieval, attribute classification, and speech-text similarity against human ratings
            \\[3pt]
            \midrule
            
            SPAM\newline\citep{cho2026spam}
            & style-key positives & bidirectional multi-positive SupCon; acoustic-attribute regression & positives grouped by shared style key & TTS style adherence, prompt ordering, human alignment \\[3pt]
            \midrule
            
            ParaSpeechCLAP\newline\citep{diwan2026paraspeechclap}
            & intrinsic/situational captions and tags & bidirectional InfoNCE; variant-specific classification & paired-caption batches & speech retrieval, attributes, TTS selection~(best-of-$N$) \\[3pt]
            \midrule

            SSE\newline\citep{zhang2025sse}
            & generated style descriptions and paralinguistic-label similarities
            & KL alignment to attribute-weighted soft targets
            & label-derived within-batch relations
            & label-matched speech–text retrieval; intra- and inter-corpus evaluation \\[3pt]
            \midrule
            
            AuroLA\newline\citep{xu2026aurola}
            & multi-granular captions and tag positives & contrastive learning with hard-negative weighting & tag-based positive grouping & audio-text retrieval \\[3pt]
            \midrule
            
            Counterfactual audio\newline\citep{vosoughi2024counterfactual}
            & generated factual/counterfactual caption pairs & contrastive and counterfactual alignment; angular triplet loss & caption edits supply difficult alternatives & audio concepts and caption discrimination \\[3pt]
            \midrule
            
            CompA\newline\citep{ghosh2024compa}
            & composition-aware caption edits and constructed audio & contrastive and modular composition losses & composition-aware hard negatives & event composition and attribute binding \\[3pt]
            \midrule
            
            EmotionRank\newline CLAP\newline\citep{chandra2025emotionrankclap}
            & valence-arousal labels & Rank-N-Contrast & label-derived relative orderings & graded emotion distinctions \\[3pt]
            \midrule
            
            RA-CLAP\newline\citep{sun2025raclap}
            & teacher similarities & soft relation distillation & teacher-derived batch relations & emotional speaking-style retrieval \\[3pt]
            \midrule
            
            RankCLIP\newline\citep{zhang2025rankclip}
            & batch similarities & listwise consistency & within-/cross-modal batch rankings & image-text representation evaluation \\[3pt]
            \midrule
            
            Omni-Embed-Audio\newline\citep{yoo2026oea}
            & user-intent queries and exclusion-based negatives & retrieval adaptation & reformulated and negative queries at evaluation & audio retrieval beyond caption-style queries \\[3pt]
            \midrule
            
            \textbf{SLS}
            & accurate captions and targeted contradictions & SigLIP + bidirectional SupCon & caption-conditioned in-batch audio negatives & retrieval, classification~(speech), ranking; TTS adherence transfer \\
            \bottomrule
        \end{tabular}
    \end{threeparttable}
    \end{adjustbox}
    \vspace{-6pt}
    \caption{
        Comparison of caption relations, supervision, candidate selection, and evaluation scope.
        SLS combines explicit accurate and inaccurate captions with inaccurate-caption-conditioned audio mining and bidirectional local supervision across existing backbones.
        Positive grouping, training-time mining, and inference-time selection serve distinct roles.
        SLS mines audio during training and uses tag-defined candidates for audio-ranking evaluation.
    }
    \label{tab:related-comparison}
\end{table*}

\subsection{Closest Training Paradigms}
\label{sec:app-related-comparison}

Table~\ref{tab:related-comparison} compares caption relations, supervision, candidate selection, and evaluation scope across the closest training paradigms, including CLSP and AuroLA.
CLSP combines global and fine-grained positive captions through multi-positive speech-text learning~\citep{yang2026clsp}.
SPAM uses style-defined positives and bidirectional supervised contrastive learning~\citep{cho2026spam}, while ParaSpeechCLAP learns rich stylistic speech-text correspondence~\citep{diwan2026paraspeechclap}.
AuroLA combines multi-granular captions with tag-defined positive grouping and hard-negative weighting~\citep{xu2026aurola}.

Counterfactual audio learning and CompA establish the value of edited descriptions for acoustic and compositional distinctions~\citep{vosoughi2024counterfactual,ghosh2024compa}.
RA-CLAP uses teacher-derived relations~\citep{sun2025raclap}, while EmotionRankCLAP uses valence-arousal orderings~\citep{chandra2025emotionrankclap}.
SSE uses attribute-weighted paralinguistic label similarities as soft alignment targets~\citep{zhang2025sse}.

BACL uses a learned curriculum sampler and token-level local attention to address subtle mismatches~\citep{ye2025aligning}.
LCO provides complementary context through language-centric contrastive refinement of generative multimodal representations~\citep{xiao2025lco}.
RankCLIP promotes consistency among batch-level rankings in image-text learning~\citep{zhang2025rankclip}.
SLS adds explicit accurate and inaccurate relations, including valid partial descriptions, and uses inaccurate captions to select audio negatives.
SPAM, RA-CLAP, SSE, and CompA serve as methodological references because model checkpoints were unavailable during our evaluation.

\subsection{Audio Understanding Evaluation and Benchmarking}
\label{sec:app-related-audio-understanding}

ParaCLAP, ParaSpeechCLAP, and Vox-Profile emphasize paralinguistic representations and speaker traits~\citep{jing2024paraclap,diwan2026paraspeechclap,feng2025voxprofile}, while FMSU-Bench covers multiple dimensions of speech understanding~\citep{li2026fmsu}.
We evaluate SLS on four speech classification families and ranking tasks.
Moreover, we evaluate matching on manually reviewed recording pairs from the same speaker with contrasting styles.
These tasks test whether correct descriptions and recordings rank above alternatives with contrasting attributes.

\paragraph{Complementary audio scope.}
T-CLAP's event-order tests, MGA-CLAP's temporal alignment, and FineLAP's clip- and frame-level supervision complement SLS's caption-defined relations~\citep{yuan2024tclap,li2024mgaclap,li2026finelap}.
OEA broadens retrieval evaluation through user-intent reformulations and exclusion-based queries~\citep{yoo2026oea}.
These evaluation queries serve a different purpose from SLS's training-time audio mining.

\subsection{Audio Large Language Models}
\label{sec:app-related-audio-llms}

Recent instruction-following benchmarks include \ittseval{}, MINT-Bench, AnyAudio-Judge, and VStyle~\citep{huang2025instructttseval,chen2026mintbench,li2026anyaudio,zhan2026vstyle}.
ParaPairAudioBench evaluates audio-LLM judges with pairwise, human-referenced paralinguistic decisions~\citep{jeon2026parapair}.
JASTIN and SpeechLLM-as-Judges provide learned evaluator baselines with instruction-conditioned or explanation-based outputs~\citep{zhang2026jastin,wang2026speechllm}.
Our evaluation places audio-text models and audio LLMs under common classification and ranking tasks and compares their adherence scores with listener judgments.

\paragraph{Differences and use cases of audio-text models vs.~audio LLMs.}
Audio-text models encode recordings and descriptions into reusable embeddings, supporting retrieval, classification, and ranking through similarity scores and precomputed candidate representations.
Audio LLMs provide a generative interface for instruction following and open-ended responses.
Comparisons across these interfaces show where compact SLS-adapted encoders are useful for matching and discrimination tasks, alongside the broader capabilities of audio LLMs.

\subsection{Instruction-conditioned TTS Evaluation}
\label{sec:app-related-instruction-tts}

\citet{lin2026you} study human perception of instruction-guided expressive synthesized speech, motivating perceptually grounded evaluation of expressive control.
\ittseval{} evaluates synthesized speech and validates a Gemini judge using matched and randomly mismatched reference-audio instructions with binary human judgments~\citep{huang2025instructttseval}.
Our study evaluates graded adherence on synthesized and reference speech, comparing audio-text models and audio-LLM judges against listener means.
SPAM's instruction-based supervision and Human-CLAP's human relevance judgments offer complementary learned evaluation approaches~\citep{cho2026spam,takano2025humanclap}.

\end{document}